\documentclass[pdflatex,sn-basic]{sn-jnl}

\usepackage{graphicx}%
\usepackage{multirow}%
\usepackage{amsmath,amssymb,amsfonts}%
\usepackage{amsthm}%
\usepackage{mathrsfs}%
\usepackage[title]{appendix}%
\usepackage[dvipsnames]{xcolor}
\usepackage{textcomp}%
\usepackage{manyfoot}%
\usepackage{tabularx,booktabs}
\usepackage{algorithm}%
\usepackage{algorithmicx}%
\usepackage{algpseudocode}%
\usepackage{listings}%
\usepackage{dsfont}
\usepackage{needspace}
\usepackage{float}

\usepackage{tikz}
\usepackage{longtable}
\usepackage{array}
\usepackage{placeins}
\usepackage{subcaption}
\usepackage{pdflscape}
\usepackage{xr-hyper} 
\usepackage{setspace}
\usepackage{adjustbox}

\usetikzlibrary{automata,arrows,calc,positioning,graphs,quotes,patterns}
\tikzset{
  bnnode/.style={circle, draw=black!80, fill=black!5, thick,
                 minimum size=0.9cm, inner sep=1pt, font=\scriptsize},
  bntarget/.style={circle, fill=violet!10, draw=violet!95, thick,
                    minimum size=0.9cm, inner sep=1pt, font=\scriptsize},
  lbl/.style={font=\small, fill=white, inner sep=1.5pt, text=black},
  bnnodeL/.style={bnnode, minimum size=1.1cm, font=\footnotesize},
  bntargetL/.style={bntarget, minimum size=1.1cm, font=\footnotesize}
}

\theoremstyle{thmstyleone}%
\theoremstyle{thmstyletwo}%

\theoremstyle{thmstylethree}%

\definecolor{revblue}{RGB}{0,70,190}

\newif\ifshowdeleted
\showdeletedfalse
\ifdefined\showdel\showdeletedtrue\fi
\newcommand{\del}[1]{\ifshowdeleted{\color{BrickRed}\footnotesize[Deleted: #1]}\fi}

\newif\ifblind
\blindfalse 
\ifblind
 \newcommand{\rodri}[1]{}
\newcommand{\dani}[1]{}
\else
  
\author*[1,3]{\fnm{Daniela Agostina} \sur{Gonzalez}}\email{daniela.gonzalez@unc.edu.ar}

\author[2,3]{\fnm{Rodrigo} \sur{Garc\'ia Arancibia}}\email{rgarcia@fce.unl.edu.ar}

\author[1]{\fnm{Ricardo Luis} \sur{Descalzi}}\email{ricardo.descalzi@unc.edu.ar}

\affil*[1]{\orgdiv{Facultad de Ciencias Econ\'omicas}, \orgname{Universidad Nacional de C\'ordoba}, \orgaddress{\city{Córdoba}, \postcode{5000}, \state{Córdoba}, \country{Argentina}}}

\affil[2]{\orgdiv{Instituto de Econom\'ia Aplicada Litoral (IECAL-FCE)}, \orgname{Universidad Nacional del Litoral}, \orgaddress{\city{Sante Fe}, \postcode{3000}, \state{Santa Fe}, \country{Argentina}}}

\affil[3]{\orgdiv{Consejo Nacional de Investigaciones Cient\'ificas y T\'ecnicas}, \orgname{CONICET}, \orgaddress{\country{Argentina}}}

\newcommand{\rodri}{\textcolor{blue}}
\newcommand{\dani}[1]{{\color{Plum}#1}}
\fi

\begin{document}

\title[Money, Deficits and Inflation in Argentina: Evidence from Bayesian Networks]{Money, Deficits and Inflation in Argentina: Evidence from Bayesian Networks}

\abstract{Inflation remains one of the main macroeconomic problems in many emerging economies. Argentina is a paradigmatic case, with persistently high inflation over the past two decades and an unresolved debate on its causes. Two views dominate this debate: one regards inflation as an essentially monetary phenomenon, while the other places its origin in fiscal deficits and their monetary financing. This paper proposes a new framework to contrast competing theories of inflation using Bayesian networks. Each theory is represented as a directed acyclic graph that encodes the relationships it postulates and is confronted with the structure learned from the data, without imposing a functional form or a causal ordering a priori. To adapt this framework to macroeconomic time series, we develop extensions for inference under serial dependence and for lagged variables, and introduce a directional arc strength measure that assesses how stable the orientation of each link is. We apply the framework to monthly data over 2003--2024. The data support the fiscal monetization channel and a role for real money balances through inflation expectations, whereas the direct money--inflation link is directionally fragile and external channels act as consequences rather than drivers of inflation. Once lags are included, inertia emerges as the most robust feature of price dynamics. These results suggest that ending the monetary financing of deficits is necessary but not sufficient for disinflation, which also requires anchoring expectations and breaking inflation inertia.}




\maketitle

\section{Introduction}\label{intro}

Inflation remains one of the most persistent macroeconomic problems in
emerging economies \citep{gupta2017south,kantur2022dissecting}. Argentina is a paradigmatic case: over the last decades it has experienced chronic high inflation, punctuated by stabilization programs that achieved temporary success but failed to anchor prices in a lasting way \citep{kiguel1990inflation}. The problem has persisted under governments of very different orientations, and the experience of chronic inflation has shaped how households form expectations and protect their savings, in ways that may themselves feed back into inflation \citep{perelman2024living}.

The diagnosis of Argentine inflation is far from settled
\citep{zack2017aproximacion, delavega2024}. Competing theories attribute
inflation to different causes, such as excess money growth, fiscal
imbalances, distributive conflict or structural constraints, and each implies
a different policy prescription. Among them, monetary and fiscal explanations
have dominated both the academic literature and policy design
\citep{delavega2024}. The first regards inflation as an essentially monetary
phenomenon, a view supported by the close money--prices relationship observed
under high inflation \citep{basco2009moneyprices}. The second places its
origin in fiscal deficits and their monetary financing
\citep{kiguel1995seigniorage, gadea2012long, Buera2022}. The two views are
closely related, since the fiscal channel operates through money creation,
but they differ in where they locate the ultimate cause of inflation and,
hence, in the anchor they prescribe: control of monetary aggregates or fiscal
consolidation. The distinction has gained practical relevance in recent
years, as Argentina's latest stabilization program has combined a fiscal
anchor with the end of monetary financing of the Treasury
\citep{imf2025expost, imf2025request, Piqueras2026}. Since the choice of
policy depends on which diagnosis is adopted, discriminating between these
explanations is not only of academic interest but also central to
policy-making.

Empirical work has addressed this question in two ways. Some studies assess
each theory separately, while others nest variables from several theories in
a single system, typically a VAR or VEC model
\citep{delavega2024,grana2020causas,zack2017aproximacion,GarciaCicco2022}.
In both cases, however, the structure linking the variables is imposed a
priori: the functional form is assumed to be linear, and contemporaneous
relationships are identified through a recursive ordering chosen by the
researcher. Conclusions can be sensitive to this choice. In
\citet{delavega2024}, for instance, the variable that gains the most
explanatory power over inflation shifts from the interest rate to the
exchange rate depending on the assumed ordering. This makes it difficult to
compare theories that differ not only in the variables they consider
relevant but also in how these variables are linked: which variable affects
which, and through which channels.

{This paper proposes an approach to contrast competing theories of inflation within a single framework, in which the links between variables are learned from the data rather than imposed. Each theory is represented as a directed acyclic graph (DAG) that encodes the relationships it postulates and is estimated as a discrete Bayesian network
\citep{pearl2009causality,koller2009probabilistic}, a model that does not
impose linearity on those relationships. Confronting the theoretical networks
with structures learned from the data then allows us to identify the
postulated dependencies that are supported by the evidence, those that are
not, and the new ones that emerge. To adapt this framework to monthly macroeconomic time series, we develop three extensions: a moving-block bootstrap for inference under serial dependence, a voting procedure to select the learned structure, and a two-stage algorithm that incorporates lagged variables while respecting temporal order. In addition, we propose a measure of directional arc strength that assesses how stable the orientation of each arc is across resamples and model configurations. This measure makes explicit the directional uncertainty that a recursive identification scheme resolves by assumption. Theoretical and learned structures are also compared through out-of-sample structural adequacy, using expanding and rolling windows. We apply the framework to Argentina over 2003--2024, focusing on two monetary and two fiscal representations of inflation approaches.}

Three main findings emerge from the estimated and learned networks. First,
the money--inflation link is directionally fragile: in the monetary
specifications, contemporaneous money growth and inflation are associated,
but the orientation of this link is not stable, and with lags its presence
across resamples is intermittent. The link acquires a stable orientation
only when money growth is embedded in a fiscal chain. Second, the mechanisms
that receive robust support run through fiscal financing and expectations.
In the fiscal dominance model, the data support the monetization channel,
from public spending to money growth and inflation, but not the external
debt channel. In the high-inflation model, real money balances affect
inflation only through inflation expectations. Third, real and external
variables appear downstream of inflation: there is no direct exchange-rate
pass-through once expectations are accounted for, and the links between
inflation and both the real exchange rate and economic activity are robustly
oriented from inflation. Out-of-sample metrics support these results.
Learned structures outperform their theoretical counterparts in almost all
metrics and contemporaneous specifications, with the high-inflation network
performing best. Once lagged variables are included, performance improves
substantially and differences across models largely vanish, as inflation
inertia emerges as the most robust feature of price dynamics.

The rest of the paper is organized as follows. Section~\ref{sec:litreview}
reviews the related literature. Section \ref{sec:theory_graphs} represents
the theories as DAGs. Section~\ref{sec:methodology} presents the methodology. Section~\ref{sec:empirical} describes the data and the estimable networks. 
Section~\ref{sec:results} reports the results, and
Section~\ref{sec:conclusions} concludes.


\section{Empirical evidence on monetary and fiscal theories: A literature review}\label{sec:litreview}

The monetary tradition dates back to the quantitative theory of money (QTM) \citep{Fisher1911}, according to which, given a stable velocity of circulation, changes in the money supply are proportionally reflected in the price level. Modern formulations relax the assumption of neutrality by incorporating output growth and the determinants of money demand, such as real income and the opportunity cost of holding liquid balances, so that inflation arises from an imbalance between the supply and demand for money.

Empirical evidence on the QTM also lines up with a central finding: the relationship between money growth and inflation is strong and roughly proportional in high-inflation contexts, but weakens in low-inflation environments. \citet{grauwe2005inflation} show that the positive association between money and inflation in large samples of countries is explained almost entirely by the presence of high-inflation economies, while it is weak or nonexistent for countries with inflation below 10\% per year. Similar results are reported by \citet{Gertler2018}, based on 46 economies in the postwar period, they document that the long-term link between money supply growth and inflation has weakened over time, being stronger in environments of high inflation and less liberalized financial systems. In particular, they find that this link is stronger in emerging economies than in advanced economies.  In the same direction, \citet{Jung2025}, using 150 years of data for 18 industrialized countries, finds that the strength of the money-inflation link has varied depending on the monetary regime. This finding is reliable in high-inflation regimes and unreliable in low-inflation ones. In fact, for developed countries with low inflation, evidence reported in \citep{Edvinsson2024} shows that the predictive power of money growth over inflation varies over time and depends on the regime: the in-sample evidence supports causality, but the out-of-sample evidence is weak. Nevertheless, the authors observe a robust positive contemporary relationship between money growth and inflation, suggesting that, even in the absence of stable dynamic effects, money maintains a link to prices at the contemporary level. This temporary instability in the relationship has been documented by \citet{sargent2011}, who show that the coefficients of the long-run regression between money and inflation are not structural but rather vary with the parameters of the monetary policy rule, which explains their breaks over time.

The fiscal approach attributes the origin of inflation to public finances. In its fiscal dominance version \citep{sargent1981some}, a government that runs persistent deficits ends up financing them through money creation, so that inflation is ultimately a fiscally driven phenomenon channeled through seigniorage. That is, inflation understood as a tax on real money holdings. An alternative perspective, the \textit{Fiscal Theory of the Price Level} (FTPL) \citep{sims1994simple,woodford1995price,leeper1991equilibria}, disregards money creation as a transmission mechanism: under a non-Ricardian regime, the accumulation of public debt not backed by future surpluses is perceived as net wealth by the private sector, stimulating aggregate demand and raising the price level until the real value of the government’s solvency is restored.
 
The empirical evidence on the fiscal channel shows a pattern remarkably similar to that of the monetary channel. \citet{Cato2005}, in a sample of 107 countries between 1960 and 2001, finds a strong positive association between deficits and inflation that is limited to high-inflation and developing economies, but absent in advanced, low-inflation economies. \citet{fischer2002modern} use a panel of economies experiencing episodes of high inflation and conclude that the expected relationship between the fiscal deficit and inflation is not always detected in the data, being significant for countries with high inflation but not for those with low inflation. Whereas the link that does emerge clearly is the one connecting the deficit to seigniorage and seigniorage to inflation, again with greater strength in high-inflation regimes. This suggests that the deficit affects prices through its monetary financing rather than directly. The evidence on the FTPL in emerging economies is more heterogeneous and sensitive to the specification of the monetary regime. Studies on Latin America suggest that the effect of debt on prices and the presence of fiscal dominance are only observed under certain regimes \citep{urquhart2022public}.

Both theoretical approaches agree on a point that is central to this study: monetary and fiscal channels exhibit their greatest explanatory power precisely in contexts of high inflation, while their validity diminishes in low-inflation regimes. This pattern is doubly relevant to the case of Argentina, an economy with chronic high inflation where one would expect both mechanisms to operate with intensity. Empirical research on the determinants of inflation in Argentina has been dominated by time-series models, particularly cointegration and vector error correction models. \citet{zack2017aproximacion} estimate VEC models for the period 2004–2016 and find that inertia and the exchange rate are the most relevant factors in explaining inflation. \citet{delavega2024} extend this analysis through 2022, incorporating external variables such as international commodity prices, and find, in addition to the dominant role of inertia, that the interest rate has little ability to directly reduce inflation, and may even accelerate it, and that economic activity has little explanatory power regarding the inflationary process. \citet{grana2020causas}, using quarterly data for 2003–2019, finds that unit labor costs and the exchange rate are determinants of the price level in the long run, while in the short run, money supply and inertia play a role. Using an alternative methodology based on factor analysis, \citet{lopezgalvan2021} analyzes inflation in Argentina between 2013 and 2019. The author finds that factors related to expectations, prices, interest rates, along with monetary and exchange rate growth, are the main drivers of inflationary dynamics. Of particular interest is the finding that the factor linked to debt growth does not have a significant effect on inflation, and that GDP and wages do not make significant contributions.
On the fiscal mater, the Argentine experience has been analyzed by \citet{GracielaKaminsky2009}, who document recurring patterns of deficit-driven inflation during the country’s successive crises, and by \citet{Buera2022}, who examine the fiscal roots of Argentine inflation over nearly six decades. These studies emphasize that, in the case of Argentina, the fiscal component has historically been a key determinant of inflationary dynamics, which reinforces the importance of explicitly comparing fiscal and monetary mechanisms in an economy with chronic high inflation.

Taken together, the evidence for Argentina does not agree on a single set of determinants: depending on the period, the frequency and the methodology, the main drivers identified range from inertia and the exchange rate to money supply, labor costs, expectations and the fiscal deficit. Moreover, like the international literature reviewed above, these studies rely on specifications that impose assumptions on the structure of the relationships, such as the variables included in each equation, a
functional form or a recursive ordering for identification (e.g., Cholesky
decompositions). This paper follows the line of research on the Argentine
case but adopts a methodologically distinct approach: rather than imposing
an a priori ordering or the primacy of any channel, it learns the dependence structure from the data and evaluates the robustness of the direction of each relationship, so that the mechanisms postulated by competing theories can be compared without favoring any of them in advance.

\section{Theoretical inflation models as causal networks}\label{sec:theory_graphs}

Each theory of inflation is represented by a directed acyclic graph (DAG): a set of nodes $V = {X_1, \dots, X_p}$, where each node is a concept or variable that the theory considers relevant and a set of directed edges where $X_j \rightarrow X_i$ indicates that the theory postulates $X_j$ as a direct cause of $X_i$. The acyclic nature reflects that causal relationships do not allow for cycles. In this instance, the graph is a purely theoretical representation: the nodes denote conceptual objects (not random variables) and the arcs express causal statements derived from the theoretical framework, without any associated probabilistic structure or functional form. This separation between the qualitative causal structure and its quantitative content is central to the framework of \citet{pearl2009causality}: the DAG encodes assumptions about the existence and direction of the relationships, and only acquires probabilistic content when the nodes are instrumented with observable variables and endowed with a joint distribution, at which point it becomes a Bayesian network capable of estimation (Section \ref{sec:met_bn}).

The representation of causal structures using directed graphs has a long history, from the \textit{path analysis} of \citet{wright1934method} to its formalization in contemporary causal theory \citep{pearl2009causality} and its application into economics \citep{spiegler2016bayesian}. The contribution here is to apply this approach to inflation theories, translating each framework into a DAG whose structure encodes its causal assumptions, and then comparing it with the structure learned from the data. The theoretical graph therefore represents what the theory \textit{postulates} and not empirically validated relationships. In line with the literature reviewed in the previous section, where monetary and fiscal factors emerge as the central explanations of Argentine inflation, we restrict our analysis to these two theoretical frameworks.

\subsection{Monetary models}
 
\begin{figure}[H]
 
   \begin{subfigure}{0.5\textwidth}
    \centering
        \begin{tikzpicture}[node distance=1.3cm,
        main/.style={circle, draw=black!80, fill=black!5, thick, minimum size=0.8cm, font=\footnotesize},
        target/.style={circle, fill=teal!10, draw=teal!95, thick, minimum size=0.8cm, font=\footnotesize}, on grid]
        
        \node[main]    (1) {$M$};  
        \node[target, below right=of 1] (2) {$\pi$};
        \node[main, above right=of 2] (3) {$y$};
   
       \path[->] (1) edge node {} (2)
              (3) edge node {} (2);
        
        \end{tikzpicture}
        \caption{Simple Monetary Model (SMM)}
        \label{fig:mon2-teo-dag}
    \end{subfigure}
    \hfill
    \vspace{1cm}
    \centering
    \begin{subfigure}{0.3\textwidth} 
    \hspace{-1.0cm}
        \begin{tikzpicture}[node distance=1.3cm,
        main/.style={circle, draw=black!80, fill=black!5, thick, minimum size=0.8cm, font=\footnotesize},
        target/.style={circle, fill=teal!10, draw=teal!95, thick, minimum size=0.8cm, font=\footnotesize}, on grid]
        \node[main] (3) {MD};
        \node[main] (2) [above left=of 3] {$y$};
        \node[main] (8) [above =of 3] {$\varepsilon$};
        \node[main] (4) [above right=of 3] {$I$};
        \node[target] (6) [below right=of 3] {$\pi$};
        \node[main] (7) [above right=of 6] {$M$};
    
        \path[->] 
            (2) edge (3)
            (4) edge (3)
            (8) edge (3)
            (3) edge (6)
            (7) edge (6);
        \end{tikzpicture}
            \caption{Open-Economy Monetary Model (OEM)}
            \label{fig:mon3-teo-dag}
        \end{subfigure}        
        \caption{Monetary models as DAGs}
        \label{fig:1-monetary}
\end{figure}
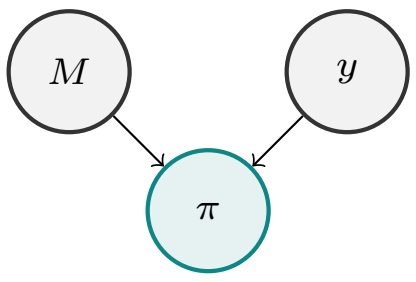
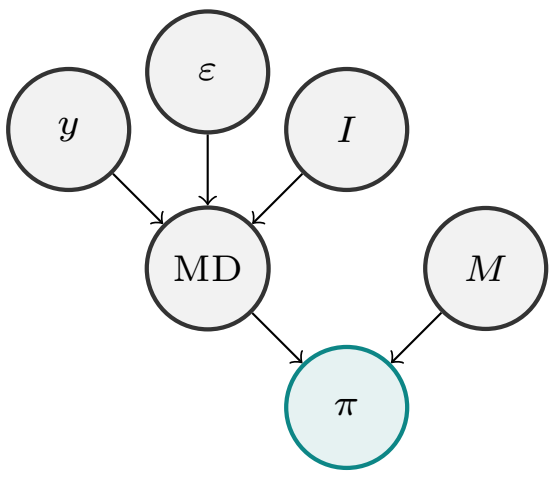

The quantity theory of money (QTM) can be represented in various ways.
Figure~\ref{fig:mon2-teo-dag} illustrates a version without money neutrality:
changes in the money supply ($M$) affect inflation ($\pi$), but real output
($y$) also affects prices, so that inflation dynamics are not determined
exclusively by the monetary aggregate. Both $M$ and $y$ are therefore parents
of $\pi$. This specification, denominated as Simple Monetary Model (SMM), treats output as an additional
determinant of prices without making explicit the channel through which it
operates. The {Open-economy monetary Model (OEM)} is a modern formulation of the quantity theory that provides such a
channel: output matters because it shapes the demand for money. 

Figure~\ref{fig:mon3-teo-dag} presents  this modern view, in which inflation
arises from the discrepancy between the money supply ($M$) and the demand for
money. Real money demand ($MD$) depends on real income ($y$), on the interest rate
($I$), which measures the opportunity cost of holding money, and, in an open
economy, on the real exchange rate ($\varepsilon$).
 
\subsection{Fiscal models}

\begin{figure}[H]       

    \begin{subfigure}{0.45\textwidth} 
     \centering
     \begin{tikzpicture}[node distance=1.5cm,
        main/.style={circle, draw=black!80, fill=black!5, thick, minimum size=0.8cm, font=\footnotesize},
        target/.style={circle, fill=teal!10, draw=teal!95, thick, minimum size=0.8cm, font=\footnotesize}, on grid]
        \node[main] (1) {FD};
        \node[main] (2) [below left of = 1] {$M/P$};
        \node[main] (3) [below right of =1] {$\pi^e$};
        \node[main] (4) [below of = 3] {$e$};
        \node[target] (5) [below left of = 4] {$\pi$};
        \node[main] (6) [below right of = 4] {CS};
        
        \draw[->] (1) -- (2);
        \draw[->] (1) -- (3);
        \draw[->] (3) -- (4);
        \draw[->] (2) -- (5);
        \draw[->] (4) -- (5);
        \draw[->] (4) -- (6);        
    \end{tikzpicture}
        \caption{High Inflation Model (HIM)}
        \label{fig:def2-teo}
    \end{subfigure}    
    \hfill  
     \begin{subfigure}{0.45\textwidth}
     
      \centering
        \begin{tikzpicture}[node distance=1.5cm,
        main/.style={circle, draw=black!80, fill=black!5, thick, minimum size=0.8cm, font=\footnotesize},
        target/.style={circle, fill=teal!10, draw=teal!95, thick, minimum size=0.8cm, font=\footnotesize}, on grid]

        \node[target] (inf) {$\pi$};
        \node[main] (m3) [above right of = inf] {$M$};
        \node[main] (de) [above left of = inf] {$d^*$};
        \node[main] (ga) [above of = de] {$g$};
        \node[main] (re) [above of = m3] {$\tau$};
        
        
        
        
        \draw[->] (ga)--(de);
        \draw[->] (ga)--(m3);
        
        \draw[->] (re)--(de);
        \draw[->] (re)--(m3);
        
        \draw[->] (de)--(inf);
        \draw[->] (m3)--(inf);

        \end{tikzpicture}
        \caption{Fiscal Dominance Model (FDM)}
        \label{fig:def9-teo}
    \end{subfigure}
    \caption{Fiscal models as DAGs.}
    \label{fig:deficitmon}
\end{figure}
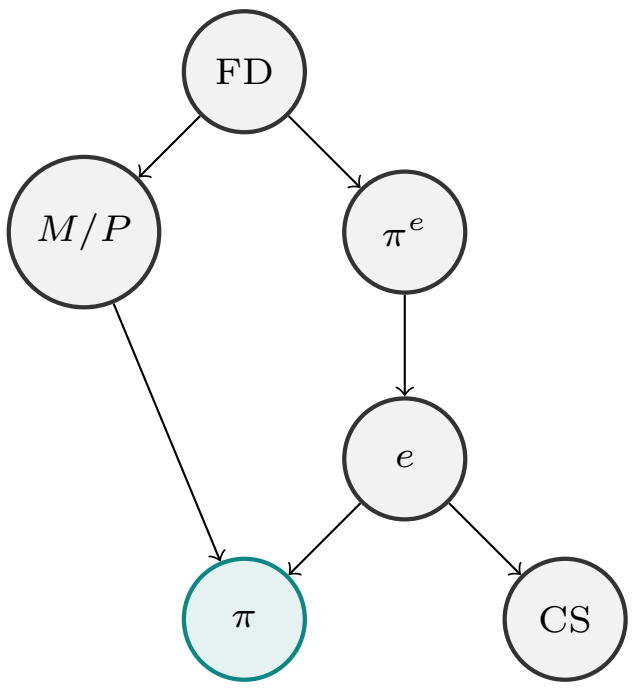
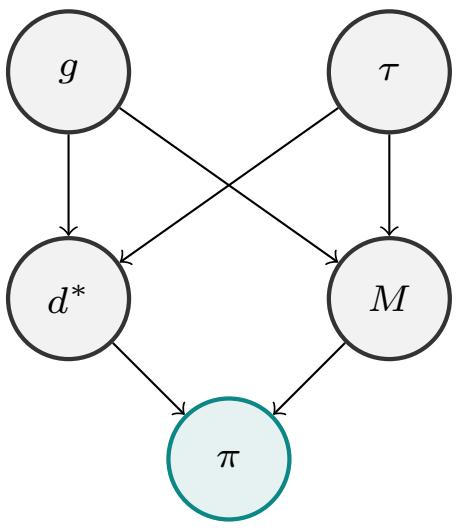

Fiscal theories of inflation are initially represented in two ways. The first corresponds to High Inflation Model (HIM), in which monetary financing of the deficit operates through expectations and currency substitution. The second corresponds to Fiscal Dominance Model (FDM), where the government’s budgetary management determines the financing channel and, through that channel, inflation.
Figure \ref{fig:def2-teo} illustrates the HIM  based on \citet{cagan1956monetary}. The fiscal deficit ($FD$) has two effects: on the one hand, its monetary financing causes a demonetization of the economy, a decline in real balances ($M/P$), which puts direct pressure on prices. On the other hand, it generates expectations of high inflation ($\pi^e$) that are transmitted to inflation through changes in the exchange rate ($e$). By anticipating the loss of value of the currency, economic agents demand foreign currency, which causes devaluation and, simultaneously, the currency substitution ($CS$) characteristic of bi-monetary economies \citep{mongardini2000ratchet,dabus2016high}.  

Figure \ref{fig:def9-teo} illustrates the FDM. Here, the emphasis is on budgetary management: public spending ($g$) and tax revenue ($\tau$) are the primary variables, which the government finances by choosing between two options. The first one, external borrowing ($d^*$) or the second one, a monetary expansion ($M$), both of which have an inflationary effect. This specification allows for the empirical distinction between a liquidity phenomenon, channeled through money supply ($M$), and a solvency or external financing phenomenon, channeled through debt ($d^*$) \citep{AssibeyYeboah2016}. In this framework, inflation results from the combined transmission of both financing channels, whose ultimate source is the government’s fiscal stance.

These graphs should be read as initial configurations: they encode the causal
structure postulated by each theory, which is subsequently estimated and
contrasted with the structure learned from the data
(Section~\ref{sec:results}).

\section{Methodology}\label{sec:methodology}

\subsection{Bayesian networks}\label{sec:met_bn}

A graph is a pair $G=(V,E)$, where $V=\{X_1,\dots,X_p\}$ is the set of nodes,
each representing a macroeconomic variable, and $E\subseteq V\times V$ is the
set of edges. A graph is \textit{directed} when every edge is an ordered pair
$(X_i,X_j)$, $i\neq j$, denoted $X_i\rightarrow X_j$. In this case, $X_i$ is a
\textit{parent} of $X_j$ and $X_j$ is a \textit{child} of $X_i$. More generally,
if there is a directed path from $X_i$ to $X_j$, then $X_i$ is an
\textit{ancestor} of $X_j$ and $X_j$ is a \textit{descendant} of $X_i$. A
directed cycle is a directed path that starts and ends at the same node, and a
directed graph with no directed cycles is called a \textit{directed acyclic
graph} (DAG).

A Bayesian network is a pair $(G,P)$, where $G$ is a DAG and $P$ is the joint
distribution of $\mathbf{X}=(X_1,\dots,X_p)$, such that each variable is
conditionally independent of its non-descendants given its parents (local
Markov property). Equivalently, the joint distribution factorizes into local
conditional distributions:
\begin{equation}\label{eq-bn}
    P(X_1,\dots,X_p)=\prod_{i=1}^{p} P\big(X_i \mid \text{Pa}(X_i)\big),
\end{equation}
where $\text{Pa}(X_i)\subseteq V\setminus\{X_i\}$ denotes the set of parents of
$X_i$ in $G$. The set of directed edges thus encodes the conditional
dependence structure among the variables.

\subsubsection{Parameter learning and inference}\label{sec:met_parameter}

\paragraph{Bayes parameter estimation}\label{sec:met_bayes_est}

Let $\mathbf{X}_t=(X_{t1},\dots,X_{tp})$, $t=1,\dots,T$, a random variables vector at time $t$, with realizations $\mathbf{x}_t=(x_{t1},\dots,x_{tp})$.
The observed sample is collected in the $T\times p$ matrix
$\mathbb{X}=(x_{ti})$, whose $t$-th row is $\mathbf{x}_t$. Since all variables
are discretized, each $X_i$ takes values in a finite set $\{1,\dots,r_i\}$
($r_i=4$ for inflation and $r_i=3$ for the remaining variables), and its parent
set $\text{Pa}(X_i)$ takes $q_i=\prod_{X_l\in\text{Pa}(X_i)} r_l$
configurations, indexed by $j=1,\dots,q_i$ ($q_i=1$ if $X_i$ has no parents).

Given a DAG $G$ (either imposed by theory or learned from the data), the
parameters of the network are the entries of the conditional probability
tables (CPTs). For node $X_i$, state $k$ and parent configuration $j$, let
\[
\theta_{ijk}=P\big(X_i=k \mid \text{Pa}(X_i)=j\big).
\]
For a fixed parent configuration $j$, the vector
$\boldsymbol{\theta}_{ij}=(\theta_{ij1},\dots,\theta_{ijr_i})$ collects the
probabilities of the $r_i$ states of $X_i$, so its entries are non-negative and
sum to one; it corresponds to one column of the CPT of $X_i$. Stacking these
vectors over all parent configurations gives the full CPT of $X_i$,
$\boldsymbol{\theta}_i=(\boldsymbol{\theta}_{i1},\dots,\boldsymbol{\theta}_{iq_i})$,
and the parameters of the whole network are
$\boldsymbol{\theta}=(\boldsymbol{\theta}_1,\dots,\boldsymbol{\theta}_p)$.
For instance, in the SMM (Figure \ref{fig:mon2-teo-dag}) inflation has $r_i=4$ states and two parents with three states each, so $q_i=9$ parent configurations. Its CPT consists of nine conditional distributions $\boldsymbol\theta_{ij}=(\theta_{ij1},\dots,\theta_{ijr_i})$, $j=1,\dots,9$, each with $r_i-1=3$ free parameters.

Let $n_{ijk}=\sum_{t=1}^{T}\mathds{1}\{x_{ti}=k,\ \text{Pa}_t(X_i)=j\}$ be the
number of observations in which $X_i=k$ and its parents are in configuration
$j$, and $n_{ij}=\sum_{k=1}^{r_i} n_{ijk}$. Treating the observations as conditionally independent given $\boldsymbol{\theta}$ (an assumption; serial dependence is accounted for in the inference through a block bootstrap, see Section~\ref{sec:met_bootstrap}), the factorization in
Equation \ref{eq-bn} implies that the likelihood decomposes into local terms:
\[
P(\mathbb{X}\mid\boldsymbol{\theta})
=\prod_{t=1}^{T}\prod_{i=1}^{p} P\big(x_{ti}\mid \text{Pa}_t(X_i),\boldsymbol{\theta}\big)
=\prod_{i=1}^{p}\prod_{j=1}^{q_i}\prod_{k=1}^{r_i}\theta_{ijk}^{\,n_{ijk}} .
\]
The maximum likelihood estimator is therefore given by the empirical relative
frequencies, $\hat\theta^{\text{ML}}_{ijk}=n_{ijk}/n_{ij}$.

In the Bayesian approach, $\boldsymbol{\theta}$ is treated as a random vector
with prior distribution $P(\boldsymbol{\theta})$, and inference is based on the
posterior distribution
\[
P(\boldsymbol{\theta}\mid\mathbb{X})
=\frac{P(\mathbb{X}\mid\boldsymbol{\theta})\,P(\boldsymbol{\theta})}{P(\mathbb{X})}.
\]
Assuming the vectors $\boldsymbol{\theta}_{ij}$ are a priori independent across
nodes and parent configurations, and assigning each a Dirichlet prior
$\boldsymbol{\theta}_{ij}\sim\text{Dir}(\alpha_{ij1},\dots,\alpha_{ijr_i})$,
conjugacy yields
\[
\boldsymbol{\theta}_{ij}\mid\mathbb{X}\sim
\text{Dir}(\alpha_{ij1}+n_{ij1},\dots,\alpha_{ijr_i}+n_{ijr_i}).
\]
We use a symmetric prior with $\alpha_{ijk}=\alpha/(r_i q_i)$, whose mean is
uniform over the states of $X_i$, with imaginary sample size $\alpha=10$. The
parameters are estimated by the posterior mean,
\[
\hat\theta_{ijk}
=\frac{n_{ijk}+\alpha/(r_iq_i)}{n_{ij}+\alpha/q_i}
=w_{ij}\,\frac{1}{r_i}+(1-w_{ij})\,\frac{n_{ijk}}{n_{ij}},
\qquad w_{ij}=\frac{\alpha/q_i}{n_{ij}+\alpha/q_i},
\]
that is, a weighted average of the uniform distribution and the empirical
frequencies, in which the weight on the data increases with $n_{ij}$. In
particular, parent configurations never observed in the sample ($n_{ij}=0$)
receive a uniform conditional distribution.

\paragraph{Inference via block-bootstrapping}\label{sec:met_bootstrap}

The point estimates described in Section~\ref{sec:met_bayes_est} are obtained by treating the observations as conditionally independent given $\boldsymbol{\theta}$. Since this assumption is unlikely to hold for monthly macroeconomic series, the uncertainty of the estimates is assessed with a moving-block bootstrap \citep{kunsch1989jackknife}, which preserves the serial dependence of the data. The standard bootstrap resamples individual observations, which is valid for independent and identically distributed data but destroys the temporal ordering of a time series. Moving-block bootstrap instead resamples blocks of $b$ consecutive observations. Specifically, $K=\lceil T/b\rceil$ starting points $u_1,\dots,u_K$ are drawn uniformly with replacement from $\{1,\dots,T-b+1\}$, the blocks $(\mathbf{x}_{u_k},\dots,\mathbf{x}_{u_k+b-1})$ are concatenated, and the result is truncated to $T$ rows, yielding a resampled dataset $\mathbb{X}^*$ of the same size as $\mathbb{X}$. We set $b=12$, so that each block covers one year of monthly data. Serial correlation is thus preserved within blocks and broken only at the $K-1$ junctions between them. In the lagged specification, blocks are drawn from the rows of the lagged dataset, so each resampled row retains its own lagged values.

For each of $B=1000$ bootstrap samples $\mathbb{X}^{*(1)},\dots,\mathbb{X}^{*(B)}$, the parameters are re-estimated with the Bayesian estimator of Section~\ref{sec:met_bayes_est}, with the DAG $G$ held fixed. This yields $\hat\theta^{*(m)}_{ijk}$, $m=1,\dots,B$. The standard error of $\hat\theta_{ijk}$ is estimated by the standard deviation (SD) of these replicates,
\[
\widehat{\text{SD}}(\hat\theta_{ijk})
=\Bigg(\frac{1}{B-1}\sum_{m=1}^{B}\big(\hat\theta^{*(m)}_{ijk}
-\bar\theta^{*}_{ijk}\big)^2\Bigg)^{1/2},
\qquad
\bar\theta^{*}_{ijk}=\frac{1}{B}\sum_{m=1}^{B}\hat\theta^{*(m)}_{ijk},
\]
which is reported in parentheses in the CPT tables. These standard deviations are conditional on the structure $G$. Structural uncertainty is assessed separately in Section~\ref{sec:met_cdas}, using the same resampling scheme. The same bootstrap replicates also yield percentile confidence intervals for
each $\theta_{ijk}$, for brevity, the tables report only the standard errors. The full procedure is summarized in Algorithms~\ref{algo-boot} and~\ref{algo-cpt-boot}.

\del{

\paragraph{Confidence intervals for parameter estimation}  

To assess the variability of the 
conditional probability table (CPT) estimates of each node with 
respect to its parent nodes $P(X_i \mid Pa_i)$, confidence intervals 
are estimated via block-bootstrap. For each node and its corresponding parent configuration in the network, we repeatedly estimate the CPTs over block-resampled 
datasets. For each level of the child node given a specific 
configuration of parent states, the empirical distribution of the 
conditional probability is computed across all replications. The 
percentile method is then used to construct $(1-\alpha)\%$ confidence 
intervals, taking the $\alpha/2$ and $1-\alpha/2$ quantiles of the 
distribution. This method accounts for both model uncertainty and 
data dependence, providing more realistic estimates of the variability 
of probabilistic predictions. The procedure can be examined in Algorithm \ref{algo-cpt-boot} in the Appendix.
}



\subsubsection{Structure learning: Contemporaneous models}\label{sec:met_str_sta}

So far, the structure $\mathcal{G}$ has been taken as given, as postulated by theory (Section \ref{sec:theory_graphs}). Structure learning reverses the problem: it searches for the DAG that best describes the dependencies in the data, without imposing which arcs exist or how they are oriented. The learned structure thus provides an empirical benchmark against which each theoretical structure can be compared. Structures are learned with the hill-climbing algorithm, a greedy search that starts from an empty graph and, at each iteration, applies the single arc addition, removal or reversal that most increases the network score (subject to acyclicity) until no such change improves it. During learning, a blacklist $\mathcal{L}$ makes $\pi_t$ a sink node, i.e., it cannot have children, so that the learned structure focuses on the
determinants of inflation.

Since the result of hill-climbing depends on the score that guides the
search, and no single score dominates the others, we propose a \textit{voting procedure} across scores. The structure is learned once with each of the 13 scores ($s$) for discrete Bayesian networks in the scores set ($\mathcal{S}$), which are listed in Table \ref{tab:scores} and defined in the Supplementary Material. We then count how many times each distinct structure is obtained and select the most frequent one, $\mathcal{G}^{*}$. The number of scores that support it is called as its \textit{votes}. A structure with many votes is robust to the choice of score, although not necessarily to sampling variability, which is assessed separately (Section~\ref{sec:met_cdas}).
The procedure is summarized in Algorithm~\ref{algo-sinlags}.

\begin{algorithm}
\caption{Structure learning by voting across scores}\label{algo-sinlags}
\begin{algorithmic}[1]
\Require Sample $\mathbb{X}$; score set $\mathcal{S}$; blacklist $\mathcal{L}$
\Ensure Most frequent structure $\mathcal{G}^{*}$; supporting scores $\mathcal{S}^{*}$
\ForAll{$s \in \mathcal{S}$}
    \State Learn $\mathcal{G}_s$ by hill-climbing on $\mathbb{X}$, using the score $s$
           and the blacklist $\mathcal{L}$
\EndFor
\State Count the frequency of each distinct structure in $\{\mathcal{G}_s\}_{s\in\mathcal{S}}$
\State $\mathcal{G}^{*} \gets$ the most frequent structure
\State $\mathcal{S}^{*} \gets \{s \in \mathcal{S} : \mathcal{G}_s = \mathcal{G}^{*}\}$
       \Comment{votes: $\#\mathcal{S}^{*}$}
\State \Return $\mathcal{G}^{*}$, $\mathcal{S}^{*}$
\end{algorithmic}
\end{algorithm}


If two or more structures receive the same maximum number of votes, the tie
is resolved by selecting the one with the highest structural stability,
measured by bootstrap resampling as described in Appendix (Algorithm~\ref{algo-test}).

\subsubsection{Structure learning: Lagged models}\label{sec:met_str_lag}

A crucial step in modeling dynamic economic systems is the proper
specification of lag structures. Inflation determinants often operate with
delays: monetary and fiscal shocks may take several months to reach prices,
and inflation itself is persistent. A purely contemporaneous network cannot
capture these delayed effects, nor distinguish inflation inertia from the
influence of other variables. Introducing lags also exploits temporal
precedence, since an arc from a past to a present variable has a direction
fixed by time. However, the arbitrary inclusion of all possible lags can
lead to overfitting and a loss of interpretability, since the number of
parameters of the conditional probability tables grows rapidly with the
number of parents of each node. We therefore propose a systematic two-stage procedure: a \textit{local stage}, which selects the most informative lag of each variable, and a \textit{global stage}, which learns the network structure on the selected variables.

The local stage selects the lag structure of each node. To avoid a
substantial increase in model complexity, a single lagged node is admitted
for each variable. Given a multivariate time series
$\mathbf{X}_t=(X_{t1},\dots,X_{tp})$, where $p$ denotes the number of
variables, we construct a dataset that includes the contemporaneous
variables $X_{ti}$ together with their lagged versions $X_{t-\ell,i}$, for
$i=1,\dots,p$ and $\ell=1,\dots,L_{\max}$, with $L_{max}=12$. Since the
construction of the lags requires previous observations, the first $L$
observations are discarded, so that the effective sample starts at
$t=L+1$, and all candidate lags are compared on the same sample. For
each variable $X_i$, the candidate pairs are
$(X_{ti},X_{t-1,i}),(X_{ti},X_{t-2,i}),\dots,(X_{ti},X_{t-L_{\max},i})$.
For each pair, a two-node network is learned by hill-climbing with a
whitelist that imposes the arc $X_{t-\ell,i}\rightarrow X_{ti}$, so that all candidates share the same structure and the comparison reduces to which lag provides the best fit. The lag $\hat\ell_i$ that maximizes the BIC score is selected for variable $X_i$.

In the global stage, the final structure is learned by hill-climbing on the
contemporaneous variables $\{X_{ti}\}_{i=1}^{p}$ and only the selected lagged versions $\{X_{t-\hat\ell_i,i}\}_{i=1}^{p}$. The resulting network contains two types of arcs: \textit{inter-temporal} arcs, which connect variables of different periods, and \textit{intra-temporal} arcs, which connect variables of the same period, whether contemporaneous or with the same lag. To avoid temporally implausible dependencies, inter-temporal arcs are restricted through a blacklist $\mathcal{L}$ that forbids arcs from a variable toward another variable of a higher lag, that is, arcs
$X_{t-\ell,i}\rightarrow X_{t-\ell',j}$ with $\ell<\ell'$, where $\ell=0$
corresponds to contemporaneous variables. For instance, the arc from
$X_{t-3,j}$ toward $X_{t-6,i}$ is forbidden. This guarantees the temporal
coherence of the DAG, since no arc can point from a more recent variable to
an older one, so the direction of every inter-temporal arc is fixed by time. 
Intra-temporal arcs, by contrast, are not restricted, and their orientation
is learned from the data. As in the contemporaneous specification, the
blacklist also makes the contemporaneous inflation $\pi_t$ a sink node, i.e., it cannot have children, so as to focus the structure on the determinants of inflation. In contrast, lagged inflation can have children. Unlike the local stage, no arc is imposed through a whitelist in the global stage, so autoregressive arcs are retained only when supported by the data.

Restricting each variable to a single lag is a deliberate choice for
parsimony. Each additional parent multiplies the number of parent
configurations $q_i$ of a node, and therefore the number of parameters of its conditional probability table. With a few hundred monthly observations,
including several lags per variable would leave many of these configurations unobserved, so that their probabilities would be determined by the prior rather than by the data. Selecting only the most informative lag of each variable keeps the tables estimable while retaining the main temporal dependencies. Splitting the search into a local and a global stage also greatly reduces the number of candidate models.


Consider a model with $p$ nodes and a set of possible lags
$\{1,\dots,L_{\max}\}$, with one lag selected per variable. Given this design choice, every
candidate network has $2p$ nodes, the $p$ contemporaneous variables and one
lag of each, but there are $L_{\max}^{p}$ ways of choosing those lags. A
joint search would have to learn a full structure for each of these
$L_{\max}^{p}$ combinations and compare the resulting scores. The two-stage
procedure replaces this with $p\cdot L_{\max}$ comparisons of two-node
networks, one for each variable and candidate lag, followed by a single
global structure search over the $2p$ selected variables. For instance,
with $p=3$ and $L_{\max}=12$, the joint search would require $12^3=1728$
global structure searches, whereas the two-stage procedure requires 36 small
local comparisons and only one global search.

The procedure is summarized in Algorithm~\ref{algo-lags}. To validate it,
we conduct simulations with synthetic data generated from autoregressive
processes with known lags and dependencies, and verify whether the procedure
recovers the lags and the structure of the data generating process. The
results, reported in the Supplementary
Material, show that it recovers the true lags in most replications and
captures the main dependencies of the data generating process.

Overall, the method combines flexible, node-specific lag selection with
constrained structure learning, providing a tractable way to introduce
temporal dynamics into discrete Bayesian networks for time series. It balances model fit and parsimony while respecting temporal precedence and preserving interpretability, and it guards against two common pitfalls: underfitting, which results from excluding relevant lags, and overfitting, which results from adding unnecessary lags that increase model complexity.

\begin{algorithm}
\caption{Two-stage lagged structure learning}\label{algo-lags}
\begin{algorithmic}[1]
\Require Sample $\mathbb{X}$ with variables $X_1,\dots,X_p$; maximum lag $L_{\max}$;
         score $s$; content blacklist $\mathcal{L}_0$ (arcs leaving $\pi_t$)
\Ensure Selected lags $\hat\ell_1,\dots,\hat\ell_p$; structure $\mathcal{G}^{*}$
\Statex	\textit{Local stage: lag selection}
\For{$i = 1$ to $p$}
    \State Build $\mathbb{X}_i$ with $X_{ti}$ and its lags $X_{t-\ell,i}$, $\ell=1,\dots,L_{\max}$,
           discarding the first $L_{\max}$ observations
    \For{$\ell = 1$ to $L_{\max}$}
        \State Learn $\mathcal{G}_{i\ell}$ by hill-climbing on $(X_{ti},X_{t-\ell,i})$,
               imposing the arc $X_{t-\ell,i}\rightarrow X_{ti}$
    \EndFor
    \State $\hat\ell_i \gets \arg\max_{\ell}\, s(\mathcal{G}_{i\ell},\mathbb{X}_i)$
\EndFor
\Statex \textit{Global stage: structure learning}
\State Build $\hat{\mathbb{X}}$ with the variables $\{X_{ti}\}_{i=1}^{p}$ and $\{X_{t-\hat\ell_i,i}\}_{i=1}^{p}$
\State Build the blacklist $\mathcal{L}$: the arcs in $\mathcal{L}_0$ and all arcs
       $X_{t-\ell,i}\rightarrow X_{t-\ell',j}$ with $\ell<\ell'$ ($\ell=0$ for contemporaneous variables)
\State Learn $\mathcal{G}^{*}$ by hill-climbing on $\hat{\mathbb{X}}$, using the score $s$ and the blacklist $\mathcal{L}$
\State \Return $\hat\ell_1,\dots,\hat\ell_p$; $\mathcal{G}^{*}$
\end{algorithmic}
\end{algorithm}


\subsection{Validation metrics}\label{sec:met_val}

Specifications are compared at two levels. Within a model, structures defined over the same variables are selected by score-based procedures (voting over bootstrap structures in the contemporaneous case and BIC in the two-step lagged algorithm; Sections \ref{sec:met_str_sta} and \ref{sec:met_str_lag}), which penalize complexity over a common variable space \citep{burnham2004multimodel}. These criteria are not comparable across models with different nodes, since each likelihood is defined over a different joint distribution. Comparisons between specifications therefore rely on out-of-sample metrics for the common target, $\pi_t$, which are neutral with respect to model size.

\subsubsection{Out-of-sample evaluation}

We use expanding and rolling windows with an initial training window of
$w=48$ months, a one-month horizon, and a one-period step. The expanding
window adds one observation at each step, whereas the rolling window keeps
48 observations by discarding the oldest. Both schemes thus predict the same
set of months $\mathcal{T}$ exactly once, with $N=|\mathcal{T}|=T-w$
predictions, which makes their metrics directly comparable. In the lagged
specifications, $T$ excludes the initial observations lost to lag
construction.

Inflation is discretized into $r_{\pi}=4$ ordered intervals, coded by their
rank. For each $t\in\mathcal{T}$, let $\hat p_{t,k}$ denote the predicted
probability of interval $k$, and let $\pi_t,\hat\pi_t\in\{1,\dots,r_\pi\}$
denote the observed and predicted intervals of inflation, the latter being
the most probable one, $\hat\pi_t=\arg\max_{k \in \{1,\dots,r_\pi\}} \hat p_{t,k}$.
Besides accuracy, which treats intervals as nominal categories and penalizes
all errors equally, we favor metrics that account for their order, measuring
errors in number of intervals: the ordinal mean absolute error,
$\text{MAE}_{\text{ord}}=N^{-1}\sum_{t\in\mathcal{T}}|\pi_t-\hat\pi_t|$; the
ordinal mean squared error,
$\text{MSE}_{\text{ord}}=N^{-1}\sum_{t\in\mathcal{T}}(\pi_t-\hat\pi_t)^2$, which
penalizes large errors more heavily; and adjacent accuracy,
$\text{Acc}_{\text{adj}}=N^{-1}\sum_{t\in\mathcal{T}}\mathds{1}\{|\pi_t-\hat\pi_t|\leq 1\}$,
the share of predictions within one interval of the observed one. Finally,
the ranked probability score evaluates the full predictive distribution
rather than a point prediction:
\begin{equation}
    \text{RPS}=\frac{1}{N}\sum_{t\in\mathcal{T}}\frac{1}{r_\pi-1}\sum_{k=1}^{r_\pi-1}
    \big(F_{t,k}-O_{t,k}\big)^2,
    \qquad
    F_{t,k}=\sum_{c=1}^{k}\hat p_{t,c},\quad
    O_{t,k}=\mathds{1}\{\pi_t\le k\},
\end{equation}
where $F_{t,k}$ and $O_{t,k}$ are the cumulative predicted and observed
probabilities up to interval $k$. Lower values are better for
$\text{MAE}_{\text{ord}}$, $\text{MSE}_{\text{ord}}$ and RPS, and higher
values for both accuracy measures.

\subsubsection{Arc strength validation}\label{sec:met_cdas}

To assess the robustness of the learned structures, and in particular the orientation of each arc, we apply a block bootstrap with $B = 2500$ resamples (Appendix, Algorithm \ref{algo-boot}), which preserves temporal dependence by resampling contiguous segments of the series. In each resample, the structure is learned by hill climbing with the BIC score under two configurations: an unrestricted one, and an inflation-restricted one in which $\pi_t$ is a sink node, i.e., it cannot have children. Let $\hat f^{\text{U}}(X_i \rightarrow X_j)$ and $\hat f^{\pi}(X_i \rightarrow X_j)$ denote the share of resamples in which the arc appears in a given direction under the unrestricted and the inflation-restricted configuration, respectively; by construction, $\hat f^{\pi}(\pi_t \rightarrow X_j) = 0$. Since both configurations use the same resamples, the design is paired: any difference between them is attributable to the restriction rather than to resampling variability.

We propose a new metric to summarize the directional evidence for an arc $X_i \rightarrow X_j$ through the \textit{combined directional arc strength ratio} and its normalized version, the \textit{combined directional arc strength} (CDAS):
{\small
\begin{equation}
    \text{CDAS}_{\text{ratio}}(X_i \rightarrow X_j) =
    \frac{\hat f^{\pi}(X_i \rightarrow X_j) + \hat f^{\text{U}}(X_i \rightarrow X_j)}
         {\hat f^{\pi}(X_j \rightarrow X_i) + \hat f^{\text{U}}(X_j \rightarrow X_i)},
\end{equation}}
{\small
\begin{equation}
    \text{CDAS}(X_i \rightarrow X_j) =
    \frac{\hat f^{\pi}(X_i \rightarrow X_j) + \hat f^{\text{U}}(X_i \rightarrow X_j)}
         {\hat f^{\pi}(X_i \rightarrow X_j) + \hat f^{\text{U}}(X_i \rightarrow X_j)
          + \hat f^{\pi}(X_j \rightarrow X_i) + \hat f^{\text{U}}(X_j \rightarrow X_i)}.
\end{equation}}

The ratio aggregates the evidence for the evaluated orientation against its reverse across both configurations. Being a quotient of sums rather than an average of quotients, it remains stable when the reverse never appears in one of them. Since it diverges when the reverse is never observed at all, we mainly report the CDAS, which lies in $[0,1]$ and expresses the share of directional evidence supporting the evaluated orientation: 0.5 indicates a tie (indifference threshold), values close to 1 a stable orientation, and values below 0.5 a preference for the reverse direction. Both measures are monotonically related and rank arcs identically.

Three caveats guide the interpretation. First, the CDAS is conditional on the arc being present, so it must be read together with its frequency: a high value based on rare appearances carries little information. Second, because BIC is score-equivalent, orientations within the same Markov equivalence class receive identical scores. The CDAS therefore measures the stability of the orientation selected by the learning procedure across resamples and configurations, rather than a causal direction identified by the data alone. Third, in the lagged specifications the unrestricted configuration retains the temporal restrictions. Arcs between variables of the same period (\textit{Intra-temporal arcs}) are read as above, whereas for arcs between variables of different periods (\textit{Inter-temporal arcs)} the orientation is fixed by time: their CDAS equals one by construction, and the relevant information is the frequency with which the arc appears, which measures the robustness of the lagged dependence itself.


{

\section{Data and Empirical Strategies}\label{sec:empirical}

\subsection{Data}

The sample covers 2003-2024 at monthly frequency; definitions,
transformations and sources of all variables are reported in
Table~\ref{sup_mat:tab:data_sources} of the Appendix. Because
the official CPI is widely considered unreliable during the intervention of
INDEC between 2007 and 2015, the inflation series splices the official index with the CIFRA-CTA index for that period \citep{forte2024pronostico}.
Quarterly GDP series are linearly interpolated to monthly frequency. Whereas the reference studies typically use annual or quarterly data
\citep{Edvinsson2024,mandler2025money}. We work with monthly rates of change rather than year-on-year variations, for two main reasons. First, under Argentina's chronic high inflation, prices, wages, and contracts are revised at short intervals, and the monthly rate is the figure around which official statistics, policy debate, and market expectations are organized. Second, monthly rates date abrupt episodes, such as the devaluations of 2002 and December 2023, instead of spreading them over twelve months. The annual horizon is not lost, since the lagged specifications allow lags of up to twelve months.

\subsection{Discretization}\label{ssec:discretization}

Since the structure of a Bayesian network is learned from the statistical dependencies among variables, and discretization can destroy those dependencies, we discretize the series with the method of
\citet{hartemink2001principled}, which, unlike equal-width or equal-frequency binning, explicitly seeks to preserve the mutual information among variables.
Starting from $\kappa_0=10$ quantile intervals, it iteratively merges the
adjacent pair whose merging least reduces the mutual information with the
remaining variables, until $\kappa$ levels are reached. Inflation is
discretized into four levels, to distinguish inflation regimes without
excessively fragmenting its conditional probability table, and the covariates into three. Inflation is discretized only once, using all variables, so that its intervals are identical across models; the cutoffs of the covariates may differ slightly across specifications.

The evolution of inflation rate with the resulting inflation intervals, $[-0.39,\ 0.90]$, $(0.90,\ 1.57]$,
$(1.57,\ 2.80]$ and $(2.80,\ 25.47]$ are shown in Figure~\ref{fig:inflation}. These intervals are
consistent with the regimes distinguished in the literature. The moderate
inflation band of \citet{dornbusch1993moderate}, 15\% to 30\% per year (1.17\% to 2.21\% per month), falls within the two central intervals. The first interval groups months of low inflation, and the upper one, whose lower bound corresponds to about 40\% per year, covers high and extreme inflation, although the sample contains no hyperinflation episodes (50\% per month) in the sense of \citet{cagan1956monetary}.

\begin{figure}
    \centering
    \includegraphics[width=\linewidth]{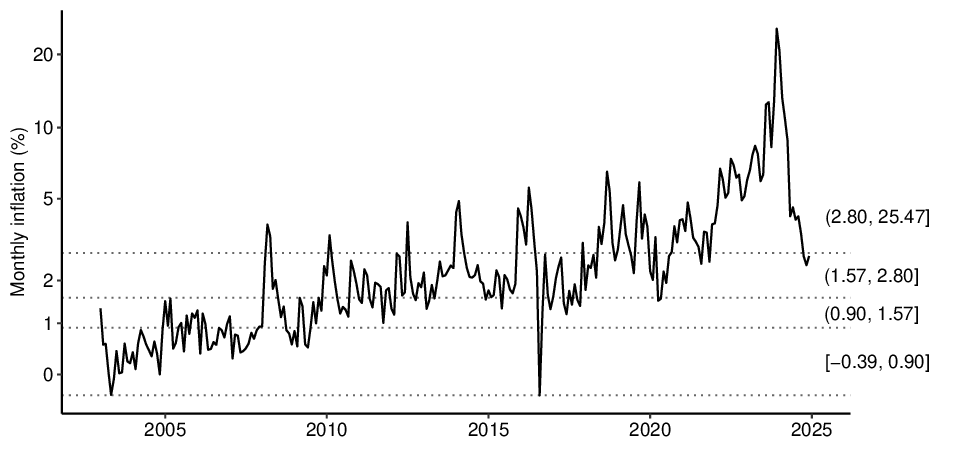}
    \caption{Monthly inflation in Argentina, 2003--2024, pseudo-logarithmic scale. Dotted lines indicate the cutoffs that define the four inflation states.}
    \label{fig:inflation}
\end{figure}

\subsection{From theoretical to estimable networks }

Each theoretical graph is mapped into an estimable network by replacing its
conceptual nodes with observed variables. Unless otherwise noted, variables
enter as monthly percentage changes and are discretized into three states,
and inflation into four (Section~\ref{sec:met_parameter}).

\textit{Monetary models.} In the SMM, money supply
and output are measured by the growth of M3 ($\Delta M_t$) and of real GDP
($\Delta y_t$). With a unit income elasticity of money demand and a stable
velocity, inflation reflects money growth in excess of output growth
\citep{Teles2016,mandler2025money,Fratianni2021}. Rather than imposing this
difference, both variables enter as separate parents of $\pi_t$, so that the conditional distribution of inflation is estimated for each combination of their states. In the OEM, money demand is not directly observable, so its determinants enter as direct parents of inflation. Following
\citet{Barnett2022}, an open-economy money demand depends on income, on the
opportunity cost of holding money and on international relative prices. Hence, we
measure the latter two by the change in the deposit rate ($\Delta i_t$)
\citep{duck1993some} and by the real effective exchange rate
($\Delta\varepsilon_t$), so that
$\text{Pa}(\pi_t)=\{\Delta M_t,\Delta y_t,\Delta i_t,\Delta\varepsilon_t\}$.

\textit{Fiscal models.} The HIM measures the fiscal
deficit ($\mathit{FD}_t$) by the financial balance of the
national public sector as a share of nominal GDP. Real money balances
($M/P_t$) capture the demonetization that, following
\citet{cagan1956monetary}, occurs as agents reduce their exposure to the
inflation tax. Inflation expectations ($\pi^{e}_t$) are proxied by the
monthly average of the Inflation Expectations Survey (UTDT), and currency
substitution ($\mathit{CS}_t$) by the share of dollar deposits in total
deposits, in line with \citet{mongardini2000ratchet} and
\citet{dabus2016high}. The depreciation of the official exchange rate
($\Delta e_t$) captures the pass-through to domestic prices, a key channel in highly dollarized economies. Except for $\Delta e_t$, these variables enter in levels.

Lastly the FDM represents the budgetary management by
the monthly changes in current public spending ($\Delta g_t$) and tax
revenue ($\Delta\tau_t$), both as shares of nominal GDP. Its two financing
channels are measured by the growth of M3 ($\Delta M_t$) and the change in
gross external debt as a share of GDP in US dollars ($\Delta d^{*}_t$),
following \citet{AssibeyYeboah2016}. This specification allows us to
distinguish a liquidity channel, operating through $\Delta M_t$, from an
external financing channel, operating through $\Delta d^{*}_t$.

}

\section{Results and discussion}\label{sec:results}

\subsection{Contemporaneous models}
Below we present and compare the estimated Bayesian networks for the contemporaneous monetary and fiscal models. In the top panel, the left figure shows the theoretical model and the right figure shows the structure learned from the data. The bottom panel compares both: green arcs match across the theoretical and learned graphs, blue arcs appear only in the theoretical structure, and red arcs appear only in the learned one. Each arc in the comparison panel is labeled with its combined directional association strength (CDAS, Section \ref{sec:met_val}). The underlying arc-strength statistics are reported in full in Appendix \ref{Annex_CDAS}.
For each model, we report the conditional probability tables for the inflation node $\pi_t$ and the remaining variables. When a node shares the same parents across models, the corresponding probabilities coincide; however, because node specifications differ across models, the joint probability of the system differs between them.\footnote{The point estimates coincide, but the standard deviations differ, since a node's parent configuration determines the bootstrap resampling used to estimate it.} The conditional probability tables for the theoretical models are provided in Supplementary Materials.

\subsubsection{Structure and Parameter Learning in Monetary Models}\label{static-learning}

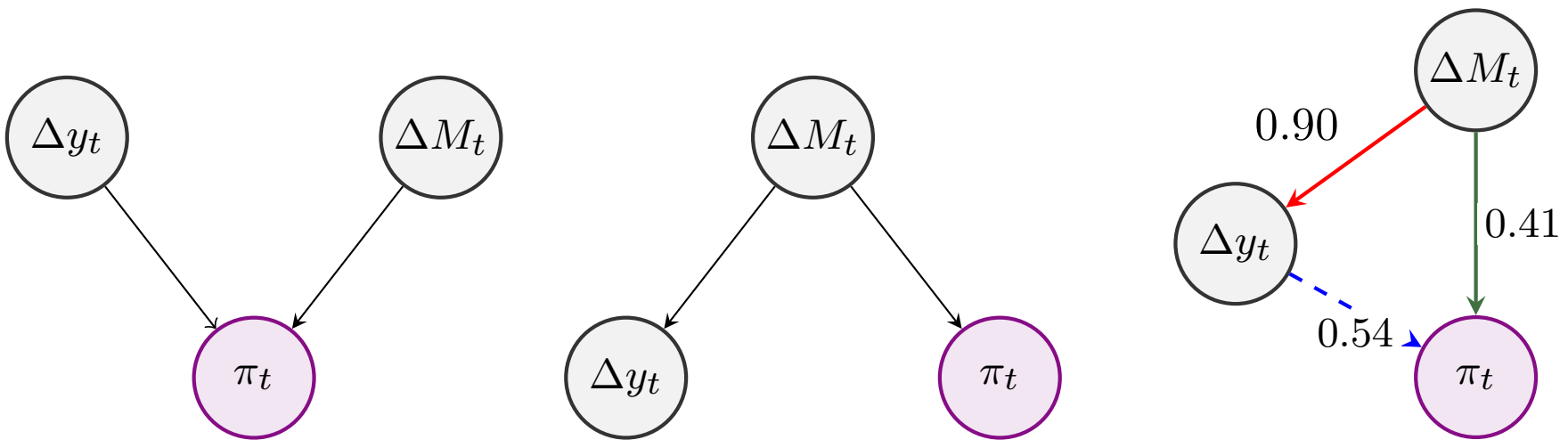
\begin{figure}[H]
    \centering
    \resizebox{!}{4cm}{
    \begin{subfigure}[b]{0.32\textwidth}
        \centering
        \begin{tikzpicture}

            \node[bntarget] (inf) at (0, 0) {$\pi_t$};
            \node[bnnode] (gdp) at (-1.4, 1.8) {$\Delta y_t$};
            \node[bnnode] (m3) at (1.4, 1.8) {$\Delta M_t$};

            \draw[->] (gdp) -- (inf);
            \draw[->, >=stealth, black] (m3) -- (inf);
            
        \end{tikzpicture}
        \caption{Theoretical}
        \label{fig:mon2_teo}
    \end{subfigure}%
    \hfill
    \begin{subfigure}[b]{0.32\textwidth}
        \centering
       \begin{tikzpicture}
            \node[bnnode] (m3) at (0, 1.8) {$\Delta M_t$};
            \node[bnnode] (gdp) at (-1.4, 0) {$\Delta y_t$};
            \node[bntarget] (inf) at  (1.4, 0) {$\pi_t$};

            \draw[->, >=stealth, black] (m3) -- (gdp);
            \draw[->, >=stealth, black] (m3) -- (inf);
        \end{tikzpicture}
        \caption{Learned}
        \label{fig:mon2_learned}
    \end{subfigure}%
    \hfill
    \begin{subfigure}[b]{0.32\textwidth}
        \centering
       \begin{tikzpicture}
            \node[bnnode]   (m3)  at (0, 1.8)  {$\Delta M_t$};
            \node[bnnode]   (gdp) at (-1.8, 0.5) {$\Delta y_t$};
            \node[bntarget] (inf) at (0, -0.5)    {$\pi_t$};
        
            \draw[->, >=stealth, thick, red] (m3) -- (gdp) 
                node[pos=0.5, above left, black] {$0.90$};
                
            \draw[->, >=stealth, thick, green!25!black!75] (m3) -- (inf) 
                node[pos=0.5, right, lbl] {$0.41$};
                
            \draw[->, >=stealth, thick, blue, dashed] (gdp) -- (inf) 
                node[pos=0.5, below, lbl] {$0.54$};
        \end{tikzpicture}
        \caption{Comparative Graph}
        \label{fig:mon2_comp}
    \end{subfigure}
}
    \caption{Bayesian Networks for the Simple Monetary Model (SMM)}
    \label{fig:mon2_static}
\end{figure}

Figure \ref{fig:mon2_static} presents the simple monetary model (SMM), equivalent to the QTM without the neutrality assumption DAG.  The learned structure (Figure \ref{fig:mon2_comp}) links money growth and inflation contemporaneously (green arc), consistent with \cite{AssenmacherWesche2008}, but the orientation is not identified: the  CDAS is 0.409, near the 0.5 indifference threshold, and $\Delta M_t \rightarrow \pi_t$ prevails only when the theoretical restriction on $\pi_t$ is imposed. The slight preference for $\pi_t \rightarrow \Delta M_t$ is compatible with endogenous money, suggesting that money is not a robust contemporaneous driver of inflation.

The CPT (Table \ref{tab:mon2_sta_cpt}, Appendix \ref{Annex_CPT_sta_mon2}) reveals a non-monotonic pattern: the probability of high inflation is lowest in the intermediate monetary regime and rises at both extremes. Sharp nominal contractions coexisting with high inflation are consistent with inertia, adaptive expectations, and stagflation episodes \citep{Barsky2001}, pointing to the limits of a purely monetary, contemporaneous specification and motivating the fiscal and expectations-based models. Since each tail contains about 11\% of observations, with larger bootstrap standard deviations, this result should be read with caution.

The red arc $\Delta M_t \rightarrow \Delta y_t$ reflects an empirically discovered, non-linear mechanism whose orientation is robust (CDAS of 0.902, selected consistently across resamples and under both configurations). At intermediate rates of monetary expansion the link is short-run expansionary, i.e, a moderate positive money shock eases liquidity constraints and stimulates real output. Whereas at both extremes, sharp contractions and sharp expansions alike, the probability of output contraction rises. This behavior at the extremes is consistent with the inverse Tobin effect documented for Argentina and Brazil by \citet{Bae2000}, whereby higher money growth is associated with falling output. The overall pattern thus points to a regime-dependent transmission: expansionary at moderate rates, contractionary at the extremes, in coincidence with the non-linearity of high-inflation economies.

Finally, output growth is not a parent of inflation (blue arc), consistent with prices decoupling from the real cycle under high inflation. The directional strength (0.537) is indeterminate, and the unrestricted configuration favors $\pi_t \rightarrow \Delta y_t$ (0.496 vs. 0.103, see Table \ref{tab:cdas_mon2}), anticipating the inflation--activity link identified in the lagged specification (Figure \ref{fig:mon2_lagged}). 

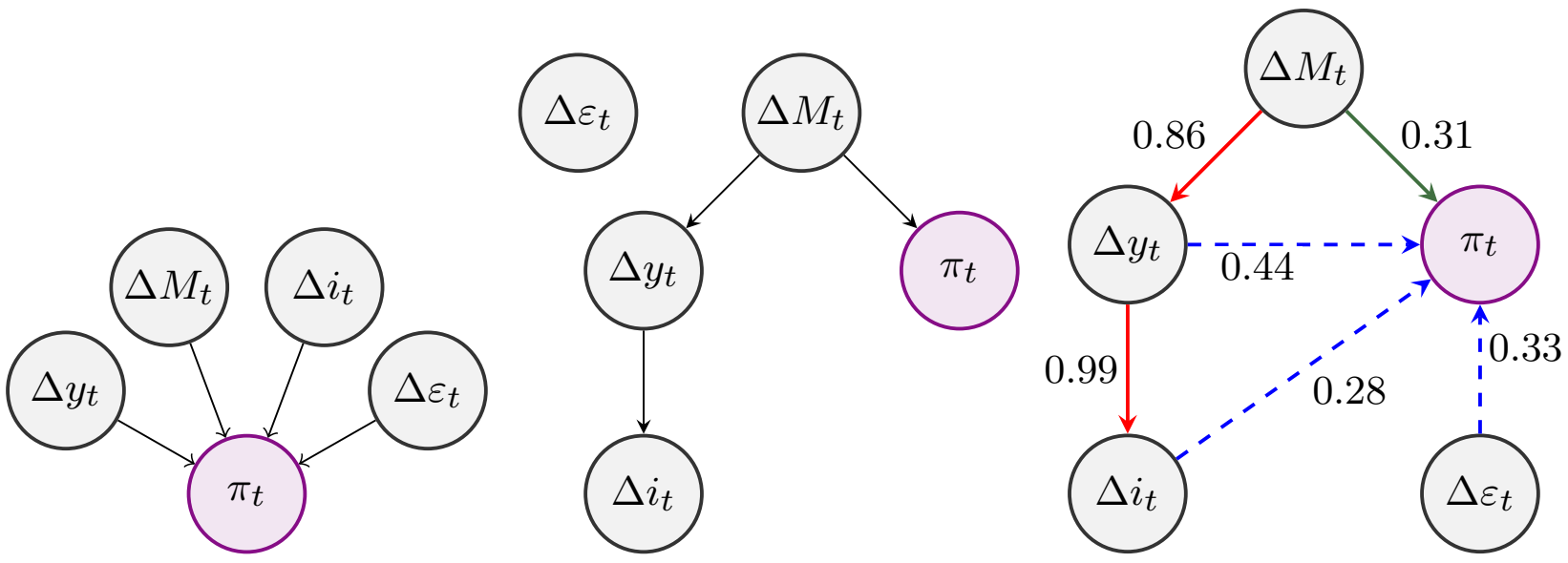
\begin{figure}[H]
    \centering
      \resizebox{!}{4.5cm}{
    \begin{subfigure}[b]{0.3\textwidth} 
        \centering
        \begin{tikzpicture}[]
            \node[bntarget] (pi) at (0,0)      {$\pi_t$};
            \node[bnnode]   (gdp) at (-1.4,0.8) {$\Delta y_t$};
            \node[bnnode]   (m3) at (-0.6,1.6)   {$\Delta M_t$};
            \node[bnnode]   (rdep) at (0.6,1.6)    {$\Delta i_t$};
            \node[bnnode]   (reer) at (1.4,0.8)  {$\Delta \varepsilon_t$};
            \draw[->] (gdp) -- (pi);
            \draw[->] (m3) -- (pi);
            \draw[->] (rdep) -- (pi);
            \draw[->] (reer) -- (pi);
        \end{tikzpicture}
        \caption{Theoretical}
        \label{fig:mon3_teo}
    \end{subfigure}
    \hfill
    \begin{subfigure}[b]{0.3\textwidth}  
        \centering
       \begin{tikzpicture}[]
            \node[bnnode] (m3) {$\Delta M_t$};
            \node[bnnode] (reer) [left = 0.8cm of m3] {$\Delta \varepsilon_t$};
            \node[bnnode] (gdp) [below left = 0.8cm of m3] {$\Delta y_t$};
            \node[bntarget] (inf) [below right= 0.8cm of m3] {$\pi_t$};
            \node[bnnode] (rdep) [below= 0.8cm of gdp] {$\Delta i_t$};
        
            \draw[->, >=stealth, black] (m3) -- (gdp);
            \draw[->, >=stealth, black] (m3) -- (inf);
            \draw[->, >=stealth, black] (gdp) -- (rdep);
        \end{tikzpicture}
        \caption{Learned}
        \label{fig:mon3_learned}
    \end{subfigure}
    \hfill
    \begin{subfigure}[b]{0.3\textwidth}  
        \centering
        \begin{tikzpicture}[]
            \node[bnnode] (m3) {$\Delta M_t$};
            \node[bnnode] (gdp) [below left=1.0cm of m3] {$\Delta y_t$};
            \node[bnnode] (rdep) [below=1.0cm of gdp] {$\Delta i_t$};
            \node[bntarget] (inf) [below right=1.0cm of m3] {$\pi_t$};
            \node[bnnode] (reer) [below=1.0cm of inf] {$\Delta \varepsilon_t$};

            \draw[->, >=stealth, thick, red] (m3) -- (gdp) node[pos=0.5, above left,lbl] {$0.86$};
            \draw[->, >=stealth, thick, green!25!black!75] (m3) -- (inf) node[pos=0.5, above right , lbl] {$0.31$};
            \draw[->, >=stealth, thick, red] (gdp) -- (rdep) node[pos=0.5, left , lbl] {$0.99$};
            \draw[->, >=stealth, thick, blue, dashed] (gdp) -- (inf) node[pos=0.5, below left ,lbl] {$0.44$};
            \draw[->, >=stealth, thick, blue, dashed] (rdep) -- (inf) node[pos=0.5, below right,lbl] {$0.28$};
            \draw[->, >=stealth, thick, blue, dashed] (reer) -- (inf) node[pos=0.5, above right,lbl] {$0.33$};
        \end{tikzpicture}
        \caption{Comparative Graph}
        \label{fig:mon3_comp}
    \end{subfigure}
    }
    \caption{Bayesian Networks for Open-Economy Monetary Model (OEM)}
    \label{fig:mon3_static}
\end{figure}

Figure \ref{fig:mon3_static} presents the open-economy specification.  The neighborhood of inflation remains stable: despite the inclusion of $\Delta y_t$, $\Delta i_t$, and $\Delta \varepsilon_t$, $\Delta M_t$ is still the only node adjacent to $\pi_t$, so the remaining variables are conditionally independent of inflation given money growth, and the local CPT is identical to that of the simple model (Table \ref{tab:mon3_sta_cpt}, Appendix \ref{Annex_CPT_sta_mon3}). Its orientation, however, is even weaker than before: the directional strength of $\Delta M_t \rightarrow \pi_t$ drops to 0.307, and the unrestricted configuration almost never selects it (frequency 0.008, see Table \ref{tab:cdas_mon3}), favoring the reverse direction. Moreover, all four theoretical channels into inflation display directional strengths below 0.5, so contemporaneous inflation lacks stable directional determinants in this model.

The learned structure also reveals a real transmission chain, $\Delta M_t \rightarrow \Delta y_t \rightarrow \Delta i_t$ (red arcs), consistent with short-run monetary non-neutrality. In contrast to the findings of \citet{Habimana2017}, there is no direct liquidity effect: money and the interest rate are independent given output ($\Delta M_t \perp \Delta i_t \mid \Delta y_t$), so transmission to the rate is mediated by real activity. Both orientations are robust, with directional strengths of 0.857 and 0.987, respectively. The link $\Delta y_t \rightarrow \Delta i_t$ admits two readings: a market interpretation, whereby faster activity raises credit demand and pushes the interest rate up, and an endogenous policy response to real and external cycle conditions, as documented for emerging economies by \citet{Kwizera2024}. A notable feature is the disconnection between inflation and the interest rate. Although the theoretical specification includes $\Delta i_t$ as the opportunity cost of holding money \citep{duck1993some}, structure learning shows that its empirical role departs from this postulate: it behaves as a variable endogenous to the real cycle rather than as a direct determinant of money demand and prices.

Regarding the theoretical channels not recovered (blue arcs), once $\Delta M_t$ is known, $\Delta y_t$ and $\Delta i_t$ add no further information on contemporaneous inflation, while $\Delta \varepsilon_t$ remains isolated from the system altogether. The absence of $\Delta y_t \rightarrow \pi_t$ was already discussed, two further discrepancies stand out. First, $\Delta i_t$ does not connect to inflation but appears as the terminal node of the real chain, contradicting the rate--velocity--inflation mechanism. Second, the real effective exchange rate is isolated ($\Delta \varepsilon_t \perp \mathbf{X}_{\{-\Delta \varepsilon_t\}}$), contrary to the imported-inflation channel, Indeed, when the arc between inflation and the real exchange rate appears, the algorithm orients it mainly as $\pi_t \rightarrow \Delta \varepsilon_t$ (frequency 0.816 in the unrestricted configuration), anticipating the real exchange-rate appreciation mechanism examined in the lagged specification.

It is worth noticing that, in this model, the voting system resulted in a three-way tie, with three scores supporting each candidate structure. The stability criterion selected the structure favored by the BDe-family scores (bde, bds and mbde), whose median arc strength (0.71) clearly exceeded that of the other two candidates (0.17 and 0.085). The least stable candidate is the complete graph selected by loglik, nal and pnal, scores that impose little or no penalty on model complexity.

\subsubsection{Structure and Parameter Learning in Fiscal Models}
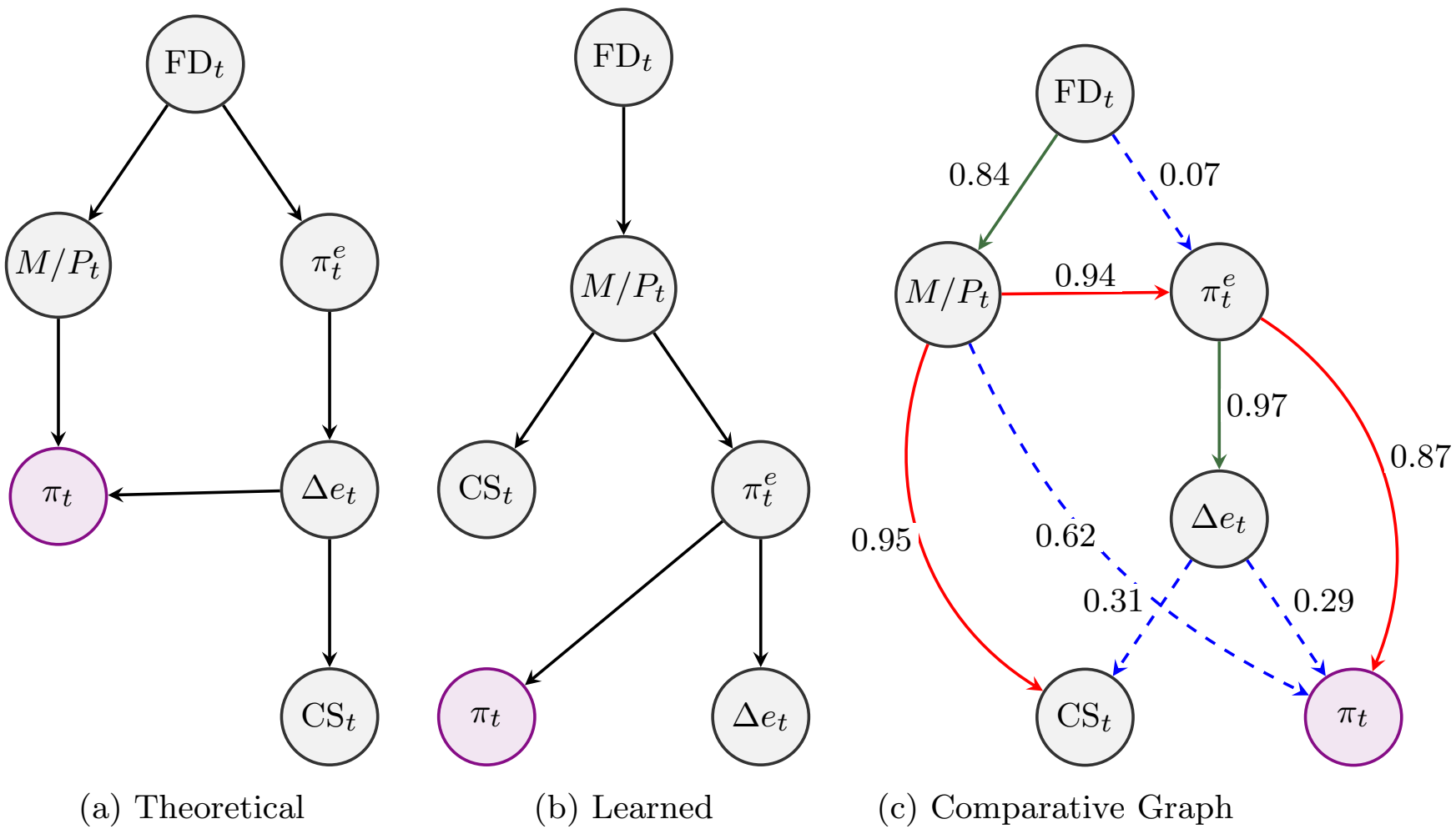
\begin{figure}[H]
    \centering
     \resizebox{!}{6.7cm}{
    \begin{subfigure}{0.3\textwidth}   
        \centering
        \begin{tikzpicture}[node distance=1.3cm and 1.0cm]
            \node[bnnode] (fd) {$\text{FD}_t$};
            \node[bnnode] (mp) [below left=1.2cm and 0.6cm of fd] {$M/P_t$};
            \node[bnnode] (pesp) [below right=1.2cm and 0.6cm of fd] {$\pi^e_t$};
            \node[bntarget] (inf) [below=1.2cm of mp] {$\pi_t$};
            \node[bnnode] (tc) [below=1.2cm of pesp] {$\Delta e_t$};
            \node[bnnode] (cs) [below=1.2cm of tc] {$\text{CS}_t$};
        
            \draw[->, >=stealth, thick, black] (fd) -- (mp);
            \draw[->, >=stealth, thick, black] (fd) -- (pesp);
            \draw[->, >=stealth, thick, black] (mp) -- (inf);
            \draw[->, >=stealth, thick, black] (pesp) -- (tc);
            \draw[->, >=stealth, thick, black] (tc) -- (inf);
            \draw[->, >=stealth, thick, black] (tc) -- (cs);
        \end{tikzpicture}
        \caption{Theoretical}
        \label{fig:def2_teorico}
    \end{subfigure}
    \hfill
    \begin{subfigure}{0.3\textwidth}  
        \centering
        \begin{tikzpicture}[node distance=1.3cm and 1.0cm]
            \node[bnnode] (fd) {$\text{FD}_t$};
            \node[bnnode] (mp) [below=1.2cm of fd] {$M/P_t$};
            \node[bnnode] (cs) [below left=1.2cm and 0.6cm of mp] {$\text{CS}_t$};
            \node[bnnode] (pesp) [below right=1.2cm and 0.6cm of mp] {$\pi^e_t$};
            \node[bntarget] (inf) [below=1.2cm of cs] {$\pi_t$};
            \node[bnnode] (tc) [below=1.2cm of pesp] {$\Delta e_t$};
        
            \draw[->, >=stealth, thick, black] (fd) -- (mp);
            \draw[->, >=stealth, thick, black] (mp) -- (cs);
            \draw[->, >=stealth, thick, black] (mp) -- (pesp);
            \draw[->, >=stealth, thick, black] (pesp) -- (inf);
            \draw[->, >=stealth, thick, black] (pesp) -- (tc);
        \end{tikzpicture}
        \caption{Learned}
        \label{fig:def2_learned}
    \end{subfigure}
    \hfill
    \begin{subfigure}{0.3\textwidth}   
        \centering
        \begin{tikzpicture}[node distance=1.3cm and 1.0cm]
            \node[bnnode] (fd) {$\text{FD}_t$};
            \node[bnnode] (mp) [below left=1.2cm and 0.6cm of fd] {$M/P_t$};
            \node[bnnode] (pesp) [below right=1.2cm and 0.6cm of fd] {$\pi^e_t$};
            \node[bnnode] (tc) [below=1.2cm of pesp] {$\Delta e_t$};
            \node[bnnode] (cs) [below left=1.2cm and 0.6cm of tc] {$\text{CS}_t$};
            \node[bntarget] (inf) [below right=1.2cm and 0.6cm of tc] {$\pi_t$};

            \draw[->, >=stealth, thick, green!25!black!75] (fd) -- 
                node[midway, lbl, above left] {$0.84$} (mp);

            \draw[->, >=stealth, thick, blue, dashed] (fd) -- 
                node[midway, lbl, above right] {$0.07$} (pesp);

            \draw[->, >=stealth, thick, red] (mp) to[bend right=40]
                node[midway, lbl, left] {$0.95$} (cs);

            \draw[->, >=stealth, thick, red] (mp) -- 
                node[midway, lbl, above] {$0.94$} (pesp);

            \draw[->, >=stealth, thick, blue, dashed] (mp) to[bend right=20]
                node[midway, lbl, above left] {$0.62$} (inf);

            \draw[->, >=stealth, thick, green!25!black!75] (pesp) -- 
                node[midway, lbl, right] {$0.97$} (tc);

            \draw[->, >=stealth, thick, red] (pesp) to[bend left=40]
                node[midway, lbl, above right] {$0.87$} (inf);

            \draw[->, >=stealth, thick, blue, dashed] (tc) -- 
                node[midway, lbl, above left] {$0.31$} (cs);

            \draw[->, >=stealth, thick, blue, dashed] (tc) -- 
                node[midway, lbl, above right] {$0.29$} (inf);
        \end{tikzpicture}
        \caption{Comparative Graph}
        \label{fig:def2_comp}
    \end{subfigure}
    }
    \caption{Bayesian Networks for the High-Inflation Model (HIM)}
    \label{fig:def2_static}
\end{figure}

In this subsection we present the networks estimation for the two selected selected fiscal models. The High-Inflation model (HIM) in Figure \ref{fig:def2_comp} includes two theoretical channels in common with the learned structure. The first is fiscal dominance ($FD_t \rightarrow M/P_t$): a higher financial deficit pressures monetization and alters the real balances held in the economy. The second is devaluation expectations ($\pi^e_t \rightarrow \Delta e_t$): when expected inflation rises, agents hedge by purchasing foreign currency, and this demand pressure triggers contemporaneous nominal depreciation.

The fiscal dominance channel is supported by the data, although with a milder effect than theory suggests. The CPT of $M/P_t \mid FD_t$ (Table \ref{tab:def2_sta_cpt}, Appendix \ref{Annex_CPT_sta}) shows that real balances are most likely high under fiscal surplus or balance (0.69)\footnote{Estimates conditional on fiscal surplus should be interpreted with caution given the small number of observations in that state.} and intermediate under large deficits (0.51). Fiscal deterioration is thus associated with lower real money demand, but not with extreme demonetization. The arc is robustly oriented (0.84) and reflects deficit monetization: money-financed deficits erode the real value of money balances through the inflation tax \citep{Cato2005, metin1999money}.

Real balances play a central role in the learned structure: it is their contraction, rather than the deficit directly, that is linked to inflation expectations ($M/P_t \rightarrow \pi^e_t$) and currency substitution ($M/P_t \rightarrow CS_t$). When real balances are at their lowest level, the probability of high expected inflation and of high deposit dollarization both reach 0.88, although this state contains few observations and shows correspondingly larger bootstrap standard deviations. Despite being intra-temporal, both arcs are robustly oriented (0.943 and 0.947), with reverse frequencies close to zero (see Table \ref{tab:cdas_def2}). This is consistent with a high-inflation economy in which falling real balances act as a signal that triggers both upward revisions of expectations and portfolio shifts toward the dollar \citep{dabus2016high}. Notably, while in \citet{cagan1956monetary} money demand depends on expected inflation, suggesting the reverse direction, the learned orientation is compatible with adaptive expectations, whereby the observed contraction of balances drives expectation revisions. The chain ends with the self-validating role of expectations ($\pi^e_t \rightarrow \pi_t$). When expectations are in their highest category, the probability of high observed inflation is 0.80; when they are low, low inflation is the most likely outcome (0.48). The orientation is robust (0.868), consistent with an adaptive framework of indexation and uncertainty translating anticipated inflation into defensive price adjustments. The devaluation--expectations channel is also validated ($\pi^e_t \rightarrow \Delta \varepsilon_t$). Under high expected inflation, the probability of a sharp nominal devaluation rises to 0.47, whereas under low expectations a low devaluation is most likely (0.84). This is one of the most robust orientations in the model (0.967). Its contemporaneous validity is plausible in a high-inflation context, where the foreign exchange market adjusts almost immediately to expectation revisions and policy announcements.

Four theoretical arcs find no empirical support. First, there is no pass-through ($\Delta e_t \perp \pi_t \mid \mathbf{X}_{\{-\Delta e_t,\pi_t\}}$): once expectations are known, the exchange rate adds no information on contemporaneous inflation. The directional strength of $\Delta e_t \rightarrow \pi_t$ is 0.287, and the unrestricted configuration favors the reverse direction, suggesting that any effect of the exchange rate on prices is mediated by expectations. This echoes the OEM, where the real exchange rate likewise emerged as a consequence rather than a cause of inflation. Second, two theoretically expected links are essentially absent: the deficit does not directly affect expectations (directional strength 0.067), and $\Delta e_t \rightarrow CS_t$ is almost never selected (frequency 0.049 in the unrestricted configuration). Third, the direct link $M/P_t \rightarrow \pi_t$ appears in at most a quarter of resamples, and its above-threshold CDAS (0.621) is driven by the restriction on $\pi_t$, since the unrestricted configuration favors the reverse direction (0.20 vs. 0.08). Together, these results reinforce the role of $M/P_t$ as the pivotal variable of the system: real balances affect inflation through expectations rather than directly, and dollarization responds to real balances rather than to devaluation.


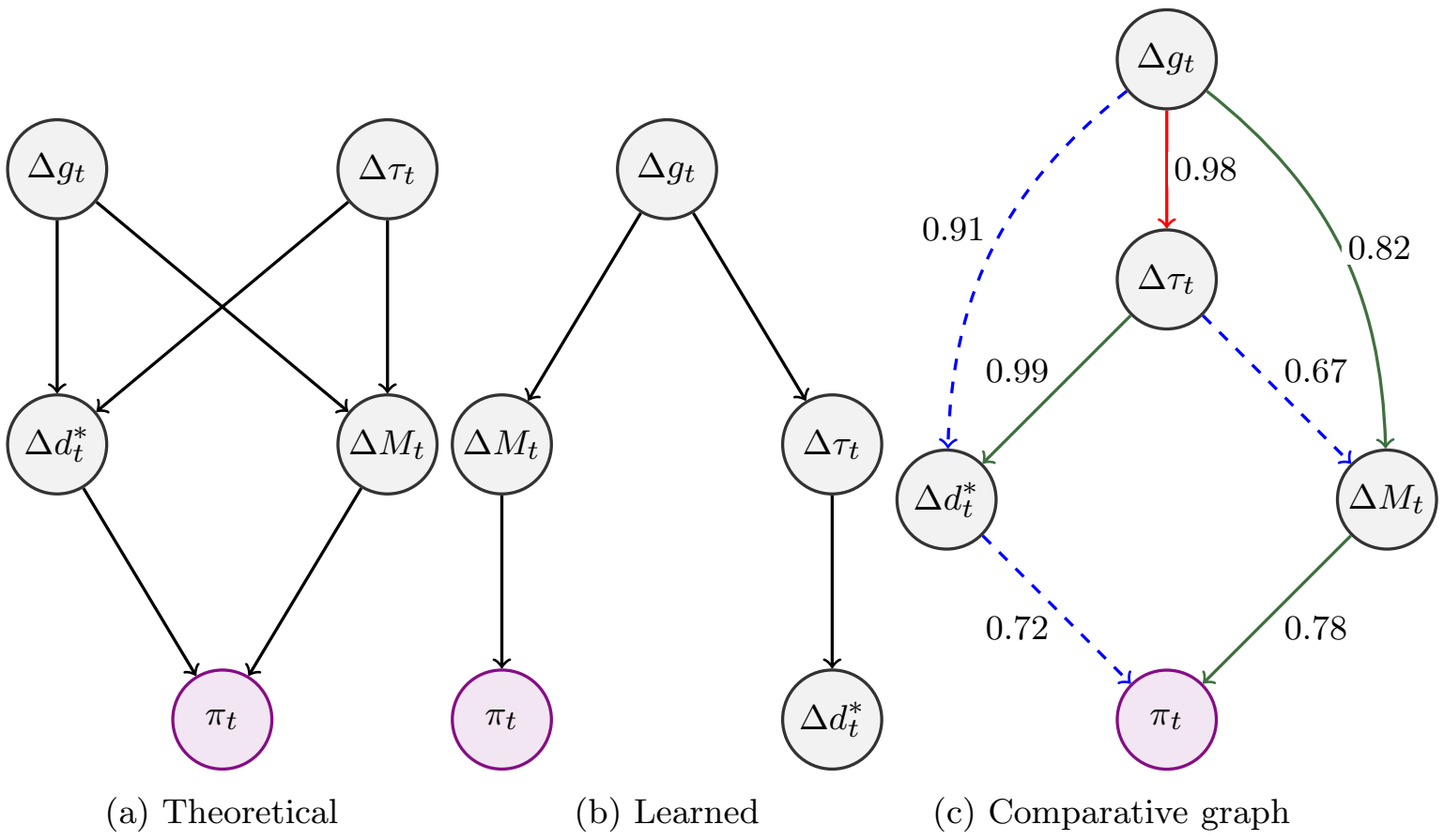
\begin{figure}[H]
\centering
   \resizebox{!}{6cm}{
\begin{subfigure}{0.3\textwidth}
\centering
\begin{tikzpicture}
\node[bnnode] (ga) at (0,0) {$\Delta g_t$};
\node[bnnode] (re) at (3,0) {$\Delta \tau_t$};
\node[bnnode] (de) at (0,-2.5) {$\Delta d_t^*$};
\node[bnnode] (m3) at (3,-2.5) {$\Delta M_t$};
\node[bntarget] (inf) at (1.5,-5) {$\pi_t$};

\draw[->,thick] (ga)--(de);
\draw[->,thick] (ga)--(m3);
\draw[->,thick] (re)--(de);
\draw[->,thick] (re)--(m3);
\draw[->,thick] (de)--(inf);
\draw[->,thick] (m3)--(inf);
\end{tikzpicture}
\caption{Theoretical}
\label{fig:def9_teo}
\end{subfigure}
\hfill
\begin{subfigure}{0.3\textwidth}
\centering
\begin{tikzpicture}
\node[bnnode]   (ga)  at (1.5,0)    {$\Delta g_t$};
\node[bnnode]   (m3)  at (0,-2.5)   {$\Delta M_t$};
\node[bnnode]   (re)  at (3,-2.5)   {$\Delta \tau_t$};
\node[bntarget] (inf) at (0,-5)     {$\pi_t$};
\node[bnnode]   (de)  at (3,-5)     {$\Delta d_t^*$};

\draw[->,thick] (ga)--(m3);
\draw[->,thick] (ga)--(re);
\draw[->,thick] (m3)--(inf);
\draw[->,thick] (re)--(de);
\end{tikzpicture}
\caption{Learned}
\label{fig:def9_learn}
\end{subfigure}
\hfill
\begin{subfigure}{0.3\textwidth}
\centering
\begin{tikzpicture}
\node[bnnode]   (ga)  at (2,0)  {$\Delta g_t$};
\node[bnnode]   (re)  at (2,-2) {$\Delta \tau_t$};
\node[bnnode]   (de)  at (0,-4) {$\Delta d_t^*$};
\node[bnnode]   (m3)  at (4,-4) {$\Delta M_t$};
\node[bntarget] (inf) at (2,-6) {$\pi_t$};

\draw[->,thick, green!25!black!75] (ga) to[bend left=25]
    node[midway, lbl, right] {$0.82$} (m3);          
\draw[->,thick, green!25!black!75] (m3) --
    node[midway, lbl, below right] {$0.78$} (inf);   
\draw[->,thick, green!25!black!75] (re) --
    node[midway, lbl, above left] {$0.99$} (de);     

\draw[->,red,thick] (ga) --
    node[midway, lbl, right] {$0.98$} (re);          

\draw[->,blue,dashed,thick] (ga) to[bend right=25]
    node[midway, lbl, above left] {$0.91$} (de);     
\draw[->,blue,dashed,thick] (re) --
    node[midway, lbl, above right] {$0.67$} (m3);    
\draw[->,blue,dashed,thick] (de) --
    node[midway, lbl, below left] {$0.72$} (inf);    
\end{tikzpicture}
\caption{Comparative graph}
\label{fig:def9_comp}
\end{subfigure}
}
\caption{Bayesian networks for the Fiscal Dominance Model (FDM).}
\label{fig:def9_static}
\end{figure}

Figure \ref{fig:def9_static} presents the FDM, designed to discriminate between deficit financing through liquidity ($\Delta M_t$) and through external solvency ($\Delta d^*_t$). The learned structure identifies the chain $\Delta g_t \rightarrow \Delta M_t \rightarrow \pi_t$, with public spending independent of inflation given money growth ($\Delta g_t \perp \pi_t \mid \Delta M_t$), so the effect of spending on prices is mediated by money creation. Both links are robustly oriented. The fiscal link $\Delta g_t \rightarrow \Delta M_t$ is consistent with a central bank accommodating the Treasury's financing needs. Unlike in the monetary specifications, the forward orientation of $\Delta M_t \rightarrow \pi_t$ (0.778) is preferred even in the unrestricted configuration, although by a narrow margin (0.422 vs.\ 0.332; Table \ref{tab:cdas_def9}). The money--inflation link is thus better oriented when money growth is embedded in a fiscal chain than when it enters as an exogenous aggregate.

 
The CPTs (Table~\ref{tab:def9_sta_cpt}) show that higher spending raises the probability of high monetary expansion (0.59 in the top spending interval). As in the SMM, the probability of high inflation is highest in the highest money-growth interval (0.61). Unlike in the SMM, however, the relationship is monotone: the probability of high inflation rises across money-growth intervals (0.24, 0.28 and 0.61), while that of low inflation falls (0.21, 0.08 and 0.02). This pattern is consistent with a close association between money growth and the upper tail of inflation. A fiscal block emerges in the learned structure, $\Delta g_t \rightarrow \Delta \tau_t \rightarrow \Delta d^*_t$. The link $\Delta g_t \rightarrow \Delta \tau_t$ (0.982) is consistent with the spend-and-tax hypothesis, whereby spending decisions determine revenue rather than the reverse \citep{narayan2006government}. Revenue, in turn, links to external debt (0.994), suggesting that borrowing responds to the revenue position. The direct arc $\Delta g_t \rightarrow \Delta d^*_t$, by contrast, appears in at most 12\% of resamples in the restricted configuration, indicating that spending reaches debt through revenue rather than directly. Crucially, neither revenue nor debt transmits to monetary or inflation dynamics, and the theoretical arc $\Delta\tau_t \rightarrow \Delta M_t$ appears in at most 19\% of resamples.

This pattern resolves the liquidity--solvency dilemma in favor of liquidity. External debt is integrated into the fiscal block but not into the inflation process: the arc $\Delta d^*_t \rightarrow \pi_t$ appears in at most 8\% of resamples, so although its CDAS exceeds the threshold (0.71), it is conditional on these rare appearances and carries little information. A plausible explanation is Argentina's intermittent access to international credit markets over the sample, which channeled financing needs toward money issuance. Inflation in this regime therefore follows a liquidity logic rather than one of external solvency.


\subsubsection{Evaluation metrics}

This section compares the models using the validation metrics described in Section \ref{sec:met_val}. Since the specifications aim to represent transmission mechanisms rather than to forecast inflation, out-of-sample metrics are used as a measure of structural adequacy: they assess how well each structure characterizes the conditional distribution of inflation on data not used for estimation, and whether structure learning improves on the theoretical specification. We use expanding and rolling windows and focus on metrics that respect the ordinal nature of inflation states (RPS, $\text{MAE}_{\text{ord}}$, $\text{MSE}_{\text{ord}}$, and $\text{Acc}_{\text{adj}}$), since simple accuracy penalizes all errors equally. Results are reported in Table \ref{tab:comparison_teo_sta}.

\begin{table}[ht]
\centering
\begin{tabular}{llrrrrr}
\toprule
Model & Type & RPS & $\text{MAE}_{\text{ord}}$ & $\text{MSE}_{\text{ord}}$ & $\text{Acc}_{\text{adj}}$ & Acc \\
\midrule
\multicolumn{7}{l}{\textit{Panel A: Expanding window}} \\
\midrule
SMM & Theoretical & 0.190 & 0.874 & 1.579 & 0.805 & 0.400 \\
    & Learned     & 0.189 & 0.721 & 1.016 & 0.905 & 0.400 \\
\addlinespace
OEM & Theoretical & 0.226 & 1.026 & 1.868 & 0.716 & 0.326 \\
    & Learned     & 0.189 & 0.721 & 1.016 & 0.905 & 0.400 \\
\addlinespace
HIM & Theoretical & 0.131 & 0.512 & 0.717 & 0.922 & 0.578 \\
    & Learned     & \textbf{0.122} & \textbf{0.446} & \textbf{0.530} & \textbf{0.958} & \textbf{0.596} \\
\addlinespace
FDM & Theoretical & 0.186 & 0.779 & 1.074 & 0.895 & 0.347 \\
    & Learned     & 0.183 & 0.711 & 0.868 & 0.932 & 0.363 \\
\midrule
\multicolumn{7}{l}{\textit{Panel B: Rolling window}} \\
\midrule
SMM & Theoretical & 0.126 & 0.537 & 0.737 & 0.911 & 0.558 \\
    & Learned     & 0.115 & 0.479 & 0.626 & 0.937 & 0.589 \\
\addlinespace
OEM & Theoretical & 0.175 & 0.863 & 1.474 & 0.800 & 0.389 \\
    & Learned     & 0.115 & 0.479 & 0.626 & 0.937 & 0.589 \\
\addlinespace
HIM & Theoretical & 0.111 & 0.500 & 0.717 & 0.916 & 0.596 \\
    & Learned     & \textbf{0.104} & \textbf{0.386} & \textbf{0.434} & \textbf{0.976} & \textbf{0.639} \\
\addlinespace
FDM & Theoretical & 0.125 & 0.574 & 0.784 & 0.916 & 0.521 \\
    & Learned     & 0.115 & 0.458 & 0.574 & 0.953 & 0.595 \\
\bottomrule
\end{tabular}

\caption{Out-of-sample structural adequacy: theoretical and learned models}
\label{tab:comparison_teo_sta}
\end{table}

The learned structures match or outperform the theoretical ones in every model, window, and metric, the only tie being the accuracy of the SMM under the expanding window. Gains are largest in the ordinal metrics: in the expanding window, for instance, the learned SMM reduces $\text{MAE}_{\text{ord}}$ from 0.874 to 0.721 and raises $\text{Acc}_{\text{adj}}$ from 0.805 to 0.905. By retaining only the dependencies supported by the data, the learned structures provide a more parsimonious and better-fitting representation of inflation. The two learned monetary models yield identical metrics, as both share the same local neighborhood of inflation, with $\Delta M_t$ as its only adjacent node.

Accuracy is moderate across models (0.33--0.64), whereas adjacent accuracy exceeds 0.90 for all learned structures. Misclassifications thus typically fall in a neighboring category: the structures rarely confuse low- and high-inflation regimes and capture the ordering of inflation states even when the exact category (of inflation interval) is missed.

Performance is almost uniformly better under the rolling window than under the expanding window. Since the rolling scheme discards older observations, this suggests that the dependence structure of inflation is not stable over the sample and that recent data are more informative, consistent with the regime changes that characterize high-inflation economies. The HIM achieves the best performance under both schemes (RPS of 0.122 and 0.104), followed by the learned FDM. This supports the view developed above: inflation is better characterized by expectations and real money balances than by contemporaneous monetary aggregates alone.

\subsection{Lagged-variables models}
Contemporaneous specifications only capture relations within the same period, where arc orientation relies solely on score-based voting. The procedure in Section \ref{sec:met_str_lag} first selects, for each variable, its optimal lag between $t-1$ and $t-12$, and then learns the structure jointly. This serves two purposes. First, temporal precedence provides an ordering criterion unavailable in the contemporaneous case, implemented by forbidding arcs from present to past. This restriction does not impose links between a variable's lag and its current value, so persistence arcs such as $\pi_{t-1} \rightarrow \pi_t$ are selected by the data and constitute evidence of inertia rather than a design artifact. Second, it allows checking the contemporaneous mechanisms: arcs that reappear with a temporally coherent direction gain robustness, while new arcs reveal delayed transmission channels that contemporaneous specifications cannot capture. Lagged models contain two types of arcs. In \textit{inter-temporal} arcs, linking $t-k$ to $t$, orientation is fixed by temporal precedence, so CDAS is trivially one and the informative measure is the frequency of appearance across resamples. In \textit{intra-temporal} arcs, linking variables within the same period, orientation remains free and CDAS retains its interpretation as directional stability.

\begin{figure}[ht]
\centering
 
\begin{subfigure}[t]{0.47\textwidth}
\centering
\begin{adjustbox}{max width=\linewidth}
\begin{tikzpicture}
    \node[bnnodeL] (m3l12) at (0, 1.8) {$\Delta M_{t-12}$};
    \node[bnnodeL] (infl1) at (0, 0) {$\pi_{t-1}$};
    \node[bntargetL] (inf) at (0, -1.8) {$\pi_t$};

    \node[bnnodeL] (gdpl1) at (3.4, 1.8) {$\Delta y_{t-1}$};
    \node[bnnodeL] (m3) at (2.3, 0) {$\Delta M_t$};
    \node[bnnodeL] (gdp) at (4.5, 0) {$\Delta y_t$};

    \draw[->, >=stealth, thick] (m3l12) -- (infl1);
    \draw[->, >=stealth, thick] (infl1) -- (inf);
    \draw[->, >=stealth, thick] (gdpl1) -- (m3);
    \draw[->, >=stealth, thick] (gdpl1) -- (gdp);
\end{tikzpicture}
\end{adjustbox}
\caption{Simple monetary model (SMM)}
\label{fig:mon2_lagged}
\end{subfigure}
\hfill
\begin{subfigure}[t]{0.47\textwidth}
\centering
\begin{adjustbox}{max width=\linewidth}
\begin{tikzpicture}
    \node[bnnodeL] (m3_l12) {$\Delta M_{t-12}$};
    \node[bnnodeL] (inf_l1) [below=0.5cm of m3_l12] {$\pi_{t-1}$};

    \node[bntargetL] (inf) [below left=0.3cm and 0.7cm of inf_l1] {$\pi_t$};
    \node[bnnodeL] (gdp_l1) [below=0.7cm of inf_l1] {$\Delta y_{t-1}$};
    \node[bnnodeL] (reer_l1) [below right=0.3cm and 0.7cm of inf_l1] {$\Delta \varepsilon_{t-1}$};

    \node[bnnodeL] (gdp) [below left=0.3cm and 0.7cm of gdp_l1] {$\Delta y_t$};
    \node[bnnodeL] (rdep_l1) [below right=0.3cm and 0.7cm of gdp_l1] {$\Delta i_{t-1}$};
    \node[bnnodeL] (reer) [below right=0.3cm and 0.7cm of reer_l1] {$\Delta \varepsilon_{t}$};

    \node[bnnodeL] (m3) [below left=0.3cm and 0.7cm of rdep_l1] {$\Delta M_t$};
    \node[bnnodeL] (rdep) [below right=0.3cm and 0.7cm of rdep_l1] {$\Delta i_t$};

    \draw[->, >=stealth, thick] (m3_l12) -- (inf_l1);
    \draw[->, >=stealth, thick] (inf_l1) -- (inf);
    \draw[->, >=stealth, thick] (inf_l1) -- (gdp_l1) node[pos=0.3, right, lbl] {$0.98$};
    \draw[->, >=stealth, thick] (inf_l1) -- (reer_l1) node[pos=0.25, right, lbl] {$0.99$};
    \draw[->, >=stealth, thick] (gdp_l1) -- (gdp);
    \draw[->, >=stealth, thick] (gdp_l1) -- (rdep_l1) node[pos=0.15, right, lbl] {$0.98$};
    \draw[->, >=stealth, thick] (reer_l1) -- (reer);
    \draw[->, >=stealth, thick] (rdep_l1) -- (m3);
    \draw[->, >=stealth, thick] (rdep_l1) -- (rdep);
\end{tikzpicture}
\end{adjustbox}
\caption{Open-economy monetary model (OEM)}
\label{fig:mon3_lagged}
\end{subfigure}

\vspace{0.6cm}

\begin{subfigure}[t]{0.47\textwidth}
\centering
\begin{adjustbox}{max width=\linewidth}
\begin{tikzpicture}
    \node[bnnodeL] (fd_l1) {$\text{FD}_{t-1}$};

    \node[bnnodeL] (fd) [below left=0.3cm and 0.7cm of fd_l1] {$\text{FD}_t$};
    \node[bnnodeL] (mp_l1) [below right=0.3cm and 0.7cm of fd_l1] {$M/P_{t-1}$};

    \node[bnnodeL] (mp) [below left=0.3cm and 0.7cm of mp_l1] {$M/P_t$};
    \node[bnnodeL] (pesp_l1) [below=0.7cm of mp_l1] {$\pi^e_{t-1}$};
    \node[bnnodeL] (cs1_l1) [below right=0.3cm and 0.7cm of mp_l1] {$\text{CS}_{t-1}$};

    \node[bnnodeL] (inf_l1) [below left=0.5cm and 0.6cm of pesp_l1] {$\pi_{t-1}$};
    \node[bnnodeL] (pesp) [below=0.7cm of pesp_l1] {$\pi^e_t$};
    \node[bnnodeL] (tc_l1) [below right=0.5cm and 0.6cm of pesp_l1] {$\Delta e_{t-1}$};
    \node[bnnodeL] (cs) [below right=0.3cm and 0.7cm of cs1_l1] {$\text{CS}_t$};

    \node[bntargetL] (inf) [below=0.5cm of inf_l1] {$\pi_t$};
    \node[bnnodeL] (tc) [below=0.5cm of tc_l1] {$\Delta e_t$};

    \draw[->, >=stealth, thick] (fd_l1) -- (fd);
    \draw[->, >=stealth, thick] (fd_l1) -- (mp_l1) node[pos=0.4, above right, lbl] {$0.66$};
    \draw[->, >=stealth, thick] (mp_l1) -- (mp);
    \draw[->, >=stealth, thick] (mp_l1) -- (pesp_l1) node[pos=0.5, right, lbl] {$0.87$};
    \draw[->, >=stealth, thick] (mp_l1) -- (cs1_l1) node[pos=0.4, above right, lbl] {$0.96$};
    \draw[->, >=stealth, thick] (pesp_l1) -- (inf_l1) node[pos=0.3, left, lbl] {$0.72$};
    \draw[->, >=stealth, thick] (pesp_l1) -- (pesp);
    \draw[->, >=stealth, thick] (pesp_l1) -- (tc_l1) node[pos=0.3, right, lbl] {$0.97$};
    \draw[->, >=stealth, thick] (cs1_l1) -- (cs);
    \draw[->, >=stealth, thick] (inf_l1) -- (inf);
    \draw[->, >=stealth, thick] (tc_l1) -- (tc);
\end{tikzpicture}
\end{adjustbox}
\caption{High inflation model (HIM)}
\label{fig:def2_lags}
\end{subfigure}
\hfill
\begin{subfigure}[t]{0.47\textwidth}
\centering
\begin{adjustbox}{max width=\linewidth}
\begin{tikzpicture}
    \node[bnnodeL] (ga12) at (0,0) {$\Delta g_{t-12}$};

    \node[bnnodeL] (ga) at (-2.5,-1.5) {$\Delta g_{t}$};
    \node[bnnodeL] (re12) at (-0.7,-1.5) {$\Delta \tau_{t-12}$};
    \node[bnnodeL] (m312) at (2,-1.3) {$\Delta M_{t-12}$};

    \node[bnnodeL] (re) at (-1.3,-2.8) {$\Delta \tau_{t}$};
    \node[bnnodeL] (de1) at (0.5,-2.8) {$\Delta d^*_{t-1}$};
    \node[bnnodeL] (infl1) at (2,-2.8) {$\pi_{t-1}$};
    \node[bnnodeL] (m3) at (3.8,-2.8) {$\Delta M_{t}$};

    \node[bnnodeL] (de) at (-0.5,-4.3) {$\Delta d^*_{t}$};
    \node[bntargetL] (inf) at (2,-4.3) {$\pi_t$};

    \draw[->, >=stealth, thick] (ga12) -- (ga);
    \draw[->, >=stealth, thick] (ga12) -- (re12) node[pos=0.5, right, lbl] {$1.00$};
    \draw[->, >=stealth, thick] (ga12) -- (m312) node[pos=0.5, above right, lbl] {$1.00$};
    \draw[->, >=stealth, thick] (re12) -- (re);
    \draw[->, >=stealth, thick] (re) -- (de) node[pos=0.5, above right, lbl] {$1.00$};
    \draw[->, >=stealth, thick] (de1) -- (de);
    \draw[->, >=stealth, thick] (m312) -- (infl1);
    \draw[->, >=stealth, thick] (m312) -- (m3);
    \draw[->, >=stealth, thick] (infl1) -- (inf);
\end{tikzpicture}
\end{adjustbox}
\caption{Fiscal dominance model (FDM)}
\label{fig:def9_lagged}
\end{subfigure}

\caption{Learned structures of the lagged models. Edge labels report the CDAS of intra-temporal arcs; inter-temporal arcs are oriented by temporal precedence.}
\label{fig:lagged_structures}
\end{figure}
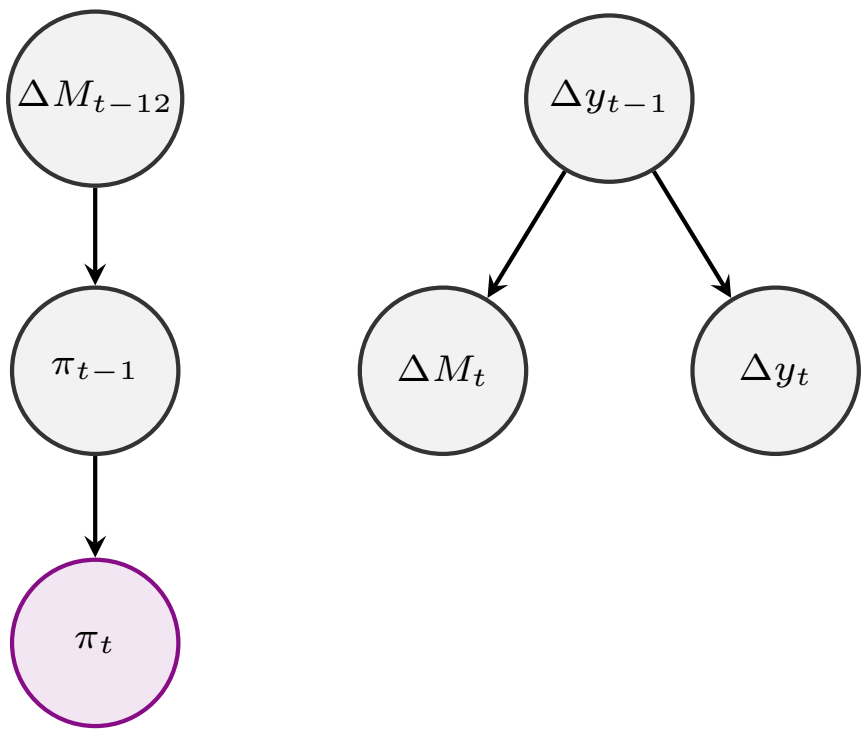
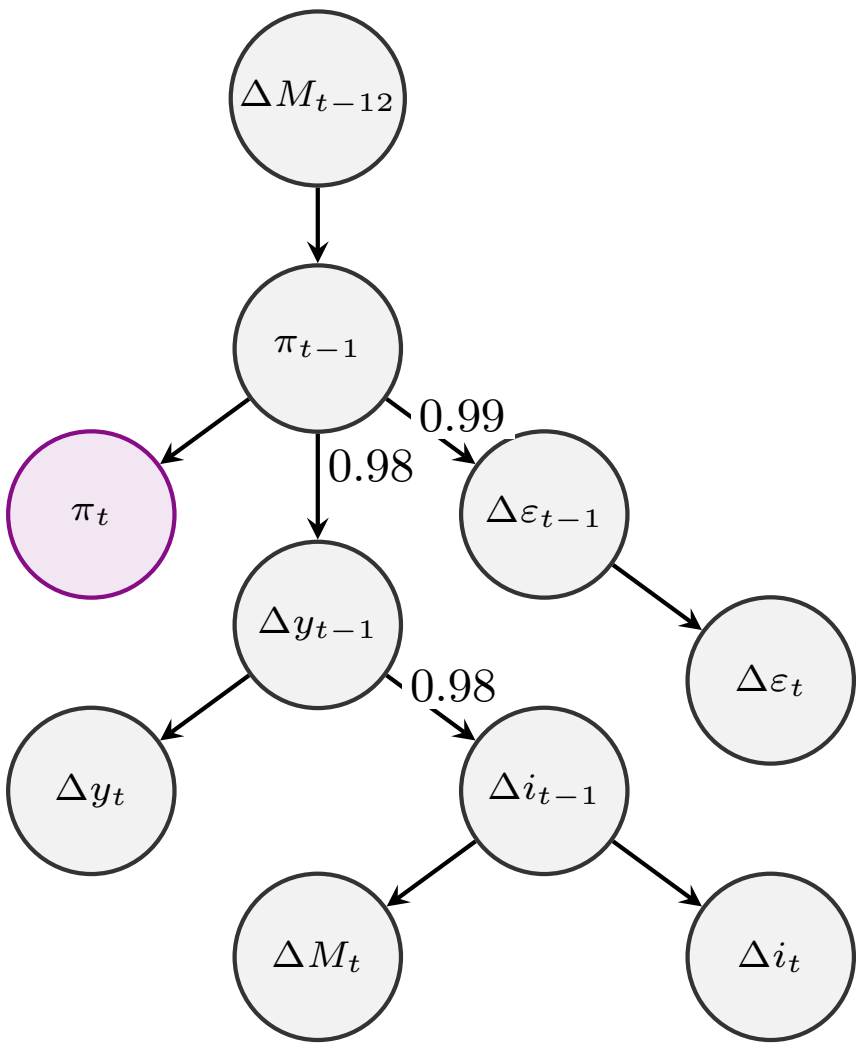
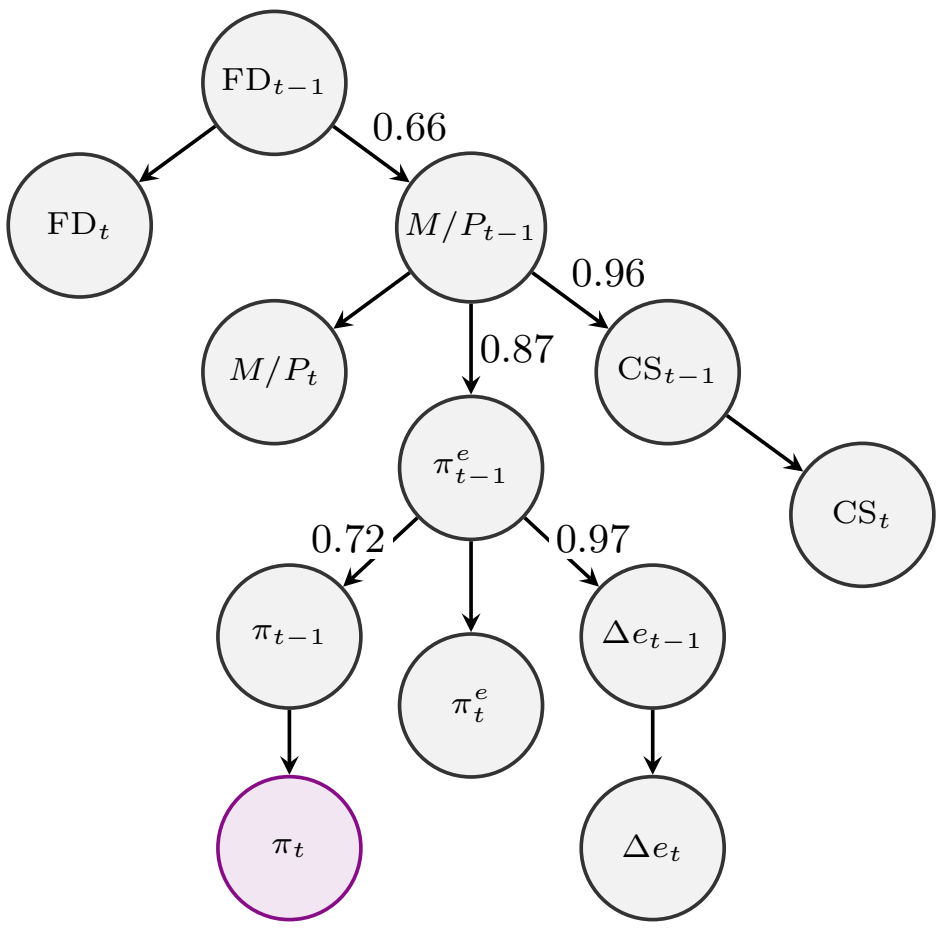
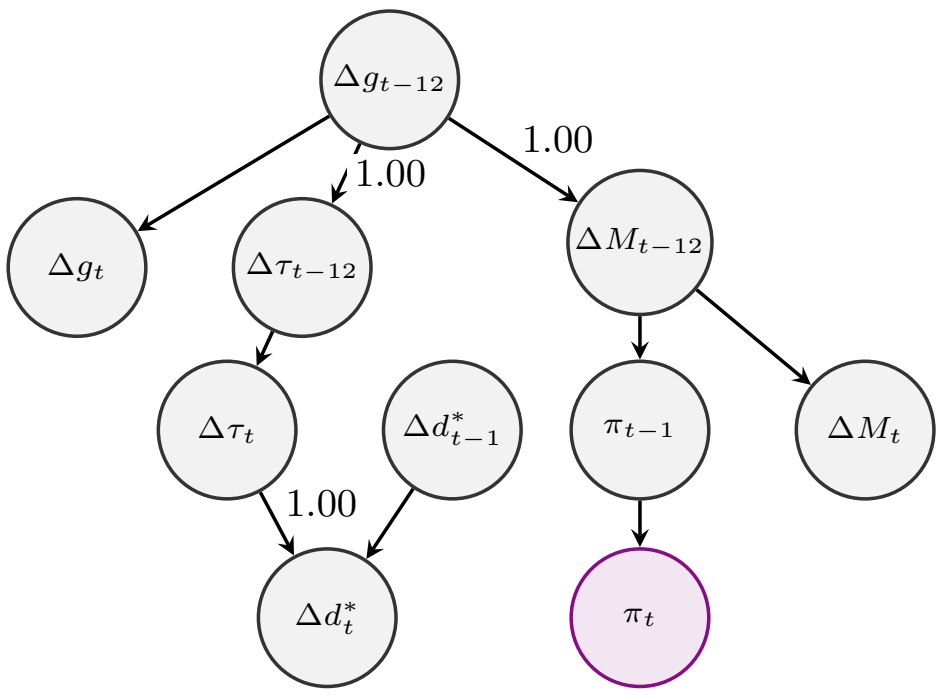

In Figure \ref{fig:lagged_structures} we present the learned lagged structures for the four inflation models. The lagged SMM (Fig. \ref{fig:mon2_lagged} panel (a)) splits into two disconnected blocks: an money-driven inflation chain, $\Delta M_{t-12} \rightarrow \pi_{t-1} \rightarrow \pi_t$, and a real chain, $\Delta y_{t-1} \rightarrow \{\Delta M_t, \Delta y_t\}$. Once the relevant lag is considered, the money--inflation relation becomes monotonic, unlike in the contemporaneous specification: the probability of high inflation is 0.76, 0.31, and 0.20 for high, intermediate, and low lagged money growth (Table~\ref{tab:mon2_lag_cpt}), with the effect concentrated in the high-growth regime. This is consistent with \cite{Jung2025}, who finds a stable link between excess money growth and inflation in high-inflation regimes, although our lag is shorter, plausibly because transmission accelerates under high inflation. However, this arc appears in only 44\% of resamples, whereas inflation persistence appears in all of them (see Table \ref{tab:cdas_lag}), with a diagonal-dominant CPT (0.72, 0.48, 0.62, 0.82) that is stronger in the extreme regimes than in the intermediate one. Inflation is therefore predominantly inertial, with lagged money as a contributing but not robustly identified factor. Together with the static results, this qualifies the scope of the monetary framework: money is not a robust determinant of inflation either contemporaneously, where its direction is ambiguous, or with lags, where its presence is intermittent. The real block is dominated by output persistence, and the static money--output link reappears with lagged output preceding money growth. No arc connects the price and real blocks, extending the decoupling between inflation and the real cycle found in the contemporaneous specification of the model.

The lagged OEM (Fig.~\ref{fig:mon3_lagged}, panel (b)) preserves the inflation parents and children of the SMM, with equivalent CPTs (Table~\ref{tab:mon3_lag_cpt}), the same intermittent monetary link (appearance frequency 0.43), and inflation persistence in all resamples. No open-economy variable precedes inflation. The key difference is that the nominal and real spheres are now connected: past inflation is a parent of both lagged output and the lagged real exchange rate, reversing the direction postulated by theory. Although both arcs are intra-temporal (so precedence does not impose their orientation) the algorithm orients them from inflation consistently (CDAS 0.981 and 0.985), stronger evidence than for inter-temporal arcs. The probability of high output growth declines with past inflation (0.73, 0.61, 0.41, 0.35), consistent with the real costs of inflation \citep{gylfason2001does,burdekin2004does,LpezVillavicencio2011} and threshold effects \citep{azam2022threshold}, though the low-inflation interval contains few observations. The path continues through the real chain $\Delta y_{t-1} \rightarrow \Delta i_{t-1} \rightarrow \{\Delta M_t, \Delta i_t\}$ and the own-persistence of each real variable. The recurrence of the activity--interest rate arc across specifications (CDAS 0.982, against 0.987 in the static case) is itself evidence of its robustness. Finally, high past inflation tends to be associated with real appreciation (the exchange-rate lag typical of high-inflation economies) though not strictly monotonically. The real exchange rate, isolated in the contemporaneous model, thus emerges as a lagged consequence of inflation rather than a determinant.

The lagged HIM (Fig.~\ref{fig:def2_lags}, panel (c)) reproduces the static chain within period $t-1$, as in its contemporaneous version: $FD_{t-1} \rightarrow M/P_{t-1} \rightarrow \{\pi^e_{t-1}, CS_{t-1}\}$ and $\pi^e_{t-1} \rightarrow \{\pi_{t-1}, \Delta e_{t-1}\}$, with each variable linked to its current value through a persistence arc. The CPTs replicate the static patterns (Table~\ref{tab:def2_lag_cpt}): real money balances are most likely high under fiscal surplus or balance (0.69) and intermediate under large deficits (0.51). At their lowest level, high expected inflation and high dollarization become almost certain, and high expectations carry a 0.81 probability of high inflation. All intra-temporal orientations remain above the indifference threshold. They are robust for $M/P_{t-1} \rightarrow \pi^e_{t-1}$ (0.870), $M/P_{t-1} \rightarrow CS_{t-1}$ (0.954), and $\pi^e_{t-1} \rightarrow \Delta e_{t-1}$ (0.968), and weaker than in the contemporaneous model for $FD_{t-1} \rightarrow M/P_{t-1}$ (0.663 vs.\ 0.841) and $\pi^e_{t-1} \rightarrow \pi_{t-1}$ (0.717 vs.\ 0.868). The stability of the real-balances--expectations orientation across both specifications reinforces the adaptive-expectations reading. As in the unlagged case, the nominal exchange rate never precedes inflation at any lag. All variables are highly persistent, and the CPT of $\pi_t \mid \pi_{t-1}$ is nearly identical to that of the monetary models, so the $t-1$ block reaches current inflation only through inflation persistence.

Finally, in the lagged FDM (Fig.~\ref{fig:def9_lagged}) the selected lags are heterogeneous: twelve months for spending, revenue, and money growth, and one month for external debt and inflation. The inflation core replicates previous specifications through the chain $\Delta g_{t-12} \rightarrow \Delta M_{t-12} \rightarrow \pi_{t-1} \rightarrow \pi_t$. The CPT of $\pi_{t-1} \mid \Delta M_{t-12}$ is monotonic for the highest state of $\pi$ (0.25, 0.31, and 0.74 from low to high money growth (Table~\ref{tab:def9_lag_cpt}), and the persistence CPT is almost identical to that of the monetary models. Two results refine the contemporaneous case. First, the spending--monetization link becomes more strongly oriented (CDAS 0.996 vs.\ 0.824), so fiscal dominance appears as a stable mechanism at an annual horizon, and money growth reaches inflation through $\Delta M_{t-12} \rightarrow \pi_{t-1}$ (frequency 0.504). Second, the spend-and-tax link also reappears ($\Delta g_{t-12} \rightarrow \Delta \tau_{t-12}$, frequency 0.970). Third, as in the contemporaneous model, external debt is linked to the system only through revenue: the revenue--debt link is strong ($\Delta \tau_{t} \rightarrow \Delta d^*_{t}$, frequency 0.910) and debt shows its own persistence ($\Delta d^*_{t-1} \rightarrow \Delta d^*_{t}$, frequency 1.000), but it does not depend on spending at any lag. In no structure does external debt precede inflation, which reinforces the resolution of the liquidity--solvency dilemma in favor of liquidity.

Out-of-sample metrics confirm this reading (Table~\ref{tab:comparison_lag}). Including lags improves structural adequacy across all specifications, with RPS falling from 0.10--0.19 in the learned contemporaneous models to 0.08--0.09 in the lagged ones. However, the SMM, OEM, and FDM yield identical metrics: in all three, $\pi_{t-1}$ is the only parent of $\pi_t$, so once past inflation is known the rest of the structure adds no information; the HIM differs only marginally. These gains therefore reflect inflation persistence rather than the contribution of any particular theoretical channel.

\begin{table}[ht]
\centering
\begin{tabular}{lrrrrr}
\toprule
Lagged model & RPS & $\text{MAE}_{\text{ord}}$ & $\text{MSE}_{\text{ord}}$ & $\text{Acc}_{\text{adj}}$ & Acc \\
\midrule
\multicolumn{6}{l}{\textit{Panel A: Expanding window}} \\
\midrule
SMM, OEM, FDM & 0.090 & 0.337 & 0.371 & \textbf{0.983} & 0.680 \\
HIM           & \textbf{0.087} & \textbf{0.327} & \textbf{0.364} & 0.982 & \textbf{0.691} \\
\midrule
\multicolumn{6}{l}{\textit{Panel B: Rolling window}} \\
\midrule
SMM, OEM, FDM & 0.084 & \textbf{0.309} & \textbf{0.343} & \textbf{0.983} & 0.708 \\
HIM           & \textbf{0.082} & \textbf{0.309} & 0.345 & 0.982 & \textbf{0.709} \\
\bottomrule
\end{tabular}

\vspace{0.2cm}
\caption{Out-of-sample structural adequacy: lagged models}
\label{tab:comparison_lag}
\end{table}

Overall, the structural and predictive results converge on a single conclusion: inflation persistence emerges in all four lagged specifications, with nearly identical CPTs and the best out-of-sample adequacy, regardless of the variable set or theoretical framework. Inertia is thus the most robust finding of the paper. The lagged money link recurs at the same horizon wherever money growth is included, but its intermittent presence across resamples places money as a contributing rather than a decisive determinant of inflation. The remaining theoretical channels operate within the fiscal, monetary, and expectational blocks but do not transmit to current inflation except through its own past.

\section{Conclusions}\label{sec:conclusions}

The four specifications reveal a set of patterns that transcend the particular theoretical framework of each model and that, taken together, characterize the inflation dynamics of the case under analysis.

First, inertia is the dominant and most robust mechanism in price dynamics. The persistence arc $\pi_{t-1} \rightarrow \pi_t$ appears in almost all bootstrap resamples across every lagged specification, and its conditional probability table is virtually identical regardless of the variable set considered in SMM, OEM and FDM. This invariance is the most consistent finding in the study: the inflationary state tends to replicate period after period, with greater persistence in the high and low regimes than in the intermediate one. It is also confirmed from a predictive standpoint, since models that differ entirely in their variables yield identical out-of-sample metrics, reconstructing the same local neighborhood of inflation, its own lag and lagged money growth, irrespective of the guiding theory.

Furthermore, the monetary channel is more fragile than the monetarist view postulates. Contemporaneously, the $\Delta M \rightarrow \pi$ arc is not stably oriented
in the monetary models, with a directional strength around or below the
indifference threshold, and is only moderately oriented when
money growth is embedded in a fiscal chain. In the lagged models, money links to inflation at a twelve-month horizon, but with an intermittent presence across resamples. Money thus operates as a contributing factor rather than as a robust, autonomous determinant of inflation.

The real sector is systematically decoupled from inflation. Output growth is not identified as an ancestor of prices in any specification; when a link does emerge, it runs in the opposite direction, from inflation to activity, in line with the real costs of inflation. This decoupling, first observed in the contemporaneous specifications, is confirmed in the lagged ones.

Regarding external and non-monetary financing channels, they do not appear as drivers of inflation. The real exchange rate is either disconnected from inflation or derived from it through the exchange-rate-lag mechanism; the nominal exchange rate is governed by expectations rather than acting as a direct pass-through transmitter. Lastly, external debt is integrated into the fiscal block only through revenue and does not transmit to prices in any structure, so deficit financing reaches inflation through monetization rather than through debt. Taken together, Argentine inflation emerges as a predominantly domestic phenomenon, rooted in monetary, fiscal, and inertial factors, with a limited role for external channels in the transmission mechanism.

These results are consistent with the empirical literature on inflation in Argentina. Studies based on time-series and factor-analysis methods generally point to inertia and the exchange rate as central factors while assigning a limited role to money and real activity considered simultaneously \citep{delavega2024, lopezgalvan2021}. Both fiscal mechanisms are consistent with previous evidence for Argentina.
The monetization channel recovered in the learned FDM, in which public
spending affects inflation only through money growth, echoes work linking
deficit financing through seigniorage to inflation
\citep{kiguelseigniorage1989}. In turn, in the learned HIM, real money
balances affect inflation only through inflation expectations, which are the sole parent of $\pi_t$. This is in line with \citet{basco2009moneyprices}, who find that under high inflation inflation expectations drive the short-run dynamics of the money growth--inflation relationship, a link that weakens, though it
does not disappear, as inflation falls. The contribution of the present approach lies in reaching this diagnosis with a flexible model of the relationships among variables that imposes neither an explicit functional form  nor a causal structure a priori: by learning the dependencies from the data and assessing the robustness of each edge's direction through directional strength, the framework discriminates among the mechanisms postulated by competing theories and quantifies which of them are stable and which are not.

{These findings carry several policy implications. The dominance of inertia suggests that nominal anchors alone are unlikely to deliver rapid disinflation, so fiscal and monetary discipline may need to be complemented with mechanisms that coordinate expectations. The support for the monetization channel, but not for external debt, indicates that how deficits are financed matters as much as their size: ending the monetary financing of the Treasury appears as a necessary condition for disinflation. Since money relates to inflation mainly with a lag of about a year, monetary tightening should not be expected to act immediately. The central role of expectations suggests that credibility is a key transmission channel, through which exchange-rate movements also seem to operate. Finally, the negative association between past inflation and activity points to the real costs of inflation, which strengthens the case for disinflation. These implications rest on stable dependencies in monthly data rather than on structurally identified causal effects.}

{Finally, the proposed methodological framework is not specific to
inflation. It provides a general toolkit for studying the dependence
structure of any economic system observed through time series: learning
which variables are linked, how robust the orientation of each link is, and
at which lags the dependencies operate. When theory postulates a structure,
the same framework allows it to be confronted with the data; when it does
not, it offers an exploratory complement to conventional multivariate
time-series models.}


\bigskip

\bmhead{Supplementary information} This article contains supplementary material available that shows score definitions, the simulations results for Section \ref{sec:met_str_lag}, and conditional probability tables for theoretical models.

\bmhead{Data and code availability} The data and code used in this article are publicly available in the Github Repository under the following link: \url{https://github.com/agdaniela/BayesianNetworksTimeSeriesInflation}

\bigskip

\bibliography{sn-bibliography}

\clearpage

\begin{appendices}

\section{Algorithms and Pseudo-codes Appendix}\label{secA1}

\subsection{Block Bootstrap Sampling}\label{secA1-bb}
 
\begin{algorithm}[H]
\caption{Moving-block bootstrap sampling}
\label{algo-boot}
\begin{algorithmic}[1]
\Require Sample $\mathbb{X}$ with rows $\mathbf{x}_1,\dots,\mathbf{x}_T$; block length $b<T$
\Ensure Resampled dataset $\mathbb{X}^*$ with $T$ rows
\State $K \gets \lceil T/b \rceil$ \Comment{number of blocks}
\State $\mathbb{X}^* \gets \emptyset$
\For{$k = 1$ to $K$}
    \State Draw $u_k$ uniformly from $\{1,\dots,T-b+1\}$
    \State Append the block $(\mathbf{x}_{u_k},\dots,\mathbf{x}_{u_k+b-1})$ to $\mathbb{X}^*$
\EndFor
\State Keep the first $T$ rows of $\mathbb{X}^*$
\State \Return $\mathbb{X}^*$
\end{algorithmic}
\end{algorithm}

\begin{algorithm}[H]
\caption{Bootstrap inference for the CPT parameters}
\label{algo-cpt-boot}
\begin{algorithmic}[1]
\Require Sample $\mathbb{X}$; DAG $G$; block length $b$; number of replicates $B$;
         imaginary sample size $\alpha$; confidence level $1-\gamma$
\Ensure Standard errors and percentile intervals for all $\theta_{ijk}$
\For{$m = 1$ to $B$}
    \State Draw $\mathbb{X}^{*(m)}$ from $\mathbb{X}$ with Algorithm~\ref{algo-boot}
    \State Compute the counts $n^{*(m)}_{ijk}$ from $\mathbb{X}^{*(m)}$, keeping $G$ fixed
    \State $\hat\theta^{*(m)}_{ijk} \gets
           \dfrac{n^{*(m)}_{ijk}+\alpha/(r_iq_i)}{n^{*(m)}_{ij}+\alpha/q_i}$
           for all $i,j,k$
\EndFor
\ForAll{$i,j,k$}
    \State $\bar\theta^{*}_{ijk} \gets \frac{1}{B}\sum_{m=1}^{B}\hat\theta^{*(m)}_{ijk}$
    \State $\widehat{\text{SD}}(\hat\theta_{ijk}) \gets
           \Big(\frac{1}{B-1}\sum_{m=1}^{B}\big(\hat\theta^{*(m)}_{ijk}
           -\bar\theta^{*}_{ijk}\big)^2\Big)^{1/2}$
\EndFor
\State \Return $\{\widehat{\text{SD}}(\hat\theta_{ijk})\}_{i,j,k}$
\end{algorithmic}
\end{algorithm}

\subsection{Stability Test}\label{secA1-test}

If two or more structures receive the same number of votes in the score
voting procedure, the tie is resolved with a stability measure based on the
moving-block bootstrap of Algorithm~\ref{algo-boot}. For each of $B=100$
bootstrap samples $\mathbb{X}^{*(m)}$, a structure
$\mathcal{G}^{*(m)}=(V,E^{*(m)})$ is learned by hill-climbing with the BIC
score, subject to the same blacklist $\mathcal{L}$ used in the original
learning. The \textit{strength} of an arc $X_i\rightarrow X_j$ is the
proportion of replicates in which the arc appears with that direction:
\[
\hat f(X_i\rightarrow X_j)=\frac{1}{B}\sum_{m=1}^{B}
\mathds{1}\{(X_i,X_j)\in E^{*(m)}\}.
\]
An arc that appears reversed in a replicate is not counted in that
replicate. The \textit{stability} of a DAG $\mathcal{G}=(V,E)$ is defined as
the median strength of its arcs,
\[
\text{Stab}(\mathcal{G})=\operatorname{median}\big\{\hat f(a): a\in E\big\},
\]
so that a structure is more stable the more consistently its arcs reappear
across the resampled datasets. The procedure is summarised in
Algorithm~\ref{algo-test}. When several structures tie in the number of
votes, the one with the highest stability is selected. No ties occurred in
the specifications estimated in this paper, so the criterion was not
applied.

\begin{algorithm}[H]
\caption{Structural stability via moving-block bootstrap}
\label{algo-test}
\begin{algorithmic}[1]
\Require Sample $\mathbb{X}$; DAG to evaluate $\mathcal{G}=(V,E)$; number of replicates $B$;
         block length $b$; score $s$; blacklist $\mathcal{L}$
\Ensure Strength $\hat f(a)$ of each arc $a\in E$; stability $\text{Stab}(\mathcal{G})$
\For{$m = 1$ to $B$}
    \State Draw $\mathbb{X}^{*(m)}$ from $\mathbb{X}$ with Algorithm~\ref{algo-boot}
    \State Learn $\mathcal{G}^{*(m)}=(V,E^{*(m)})$ by hill-climbing on $\mathbb{X}^{*(m)}$,
           using the score $s$ and the blacklist $\mathcal{L}$
\EndFor
\ForAll{$a \in E$}
    \State $\hat f(a) \gets \frac{1}{B}\sum_{m=1}^{B}\mathds{1}\{a\in E^{*(m)}\}$
\EndFor
\State $\text{Stab}(\mathcal{G}) \gets \operatorname{median}\{\hat f(a): a\in E\}$
\State \Return $\{\hat f(a)\}_{a\in E}$, $\text{Stab}(\mathcal{G})$
\end{algorithmic}
\end{algorithm}

\clearpage

\subsection{Learning scores}\label{Annex_scores}

 \begin{table}[ht]
\centering
\begin{tabular}{lll}
\hline
Family & Score & Description \\
\hline
Likelihood         & \texttt{loglik} & Multinomial log-likelihood \\
                   & \texttt{nal}    & Node-average log-likelihood \\
                   & \texttt{pnal}   & Penalized node-average log-likelihood \\
Information        & \texttt{aic}    & Akaike information criterion \\
                   & \texttt{bic}    & Bayesian information criterion \\
                   & \texttt{ebic}   & Extended Bayesian information criterion \\
                   & \texttt{fnml}   & Factorized normalized maximum likelihood \\
                   & \texttt{qnml}   & Quotient normalized maximum likelihood \\
Bayesian           & \texttt{bde}    & Bayesian Dirichlet equivalent uniform \\
(Dirichlet)        & \texttt{bds}    & Bayesian Dirichlet sparse \\
                   & \texttt{bdj}    & Bayesian Dirichlet with Jeffreys' prior \\
                   & \texttt{k2}     & Logarithm of the K2 score \\
                   & \texttt{mbde}   & Modified Bayesian Dirichlet equivalent \\
\hline
\end{tabular}
\caption{Scores used in contemporaneous structure learning.}
\label{tab:scores}
\end{table}

\clearpage
\section{Data sources}\label{Annex_data}

\begin{table}[ht]
\centering
\footnotesize
\begin{tabular}{l p{6.2cm} p{2.4cm} p{2.8cm}}
\hline
Symbol & Definition & Transformation & Source \\
\hline
\multicolumn{4}{l}{\textit{Target variable}} \\
$\pi$ & Monthly inflation: percentage change of the CPI. & Level & INDEC and CIFRA-CTA (2007--2015) \\
\hline
\multicolumn{4}{l}{\textit{Money}} \\
$M$ & Broad monetary aggregate M3. & Monthly change & Central Bank of Argentina (BCRA) \\
$y$ & Real GDP, in millions of pesos at 2004 prices; quarterly series linearly interpolated to monthly frequency. & Monthly change & INDEC \\
$i$ & Interest rate on peso fixed-term deposits, 30 to 59 days. & Monthly change & BCRA \\
$\varepsilon$ & Multilateral Real Exchange Rate Index (ITCRM). & Monthly change & BCRA \\
\hline
\multicolumn{4}{l}{\textit{Fiscal deficit: monetization and high inflation}} \\
$\mathit{FD}$ & Financial deficit as a percentage of GDP: ratio of the financial balance of the National Public Sector to nominal GDP (linearly interpolated to monthly frequency), both in millions of pesos. & Level & Ministry of Economy (Secretariat of Finance) and INDEC \\
$M/P$ & Real money balances: ratio of M1 to the CPI. & Level & BCRA and INDEC \\
$\pi^{e}$ & Inflation expectations: average of the Inflation Expectations Survey. & Level & Universidad Torcuato Di Tella \\
$e$ & Official nominal exchange rate (Communication A 3500). & Monthly change & BCRA \\
$\mathit{CS}$ & Currency substitution: ratio of dollar deposits to total deposits. & Level & BCRA \\
\hline
\multicolumn{4}{l}{\textit{Fiscal dominance}} \\
$g$ & Current expenditure of the National Non-Financial Public Sector as a percentage of nominal GDP (linearly interpolated to monthly frequency). & Monthly change & Ministry of Economy (Secretariat of Finance) and INDEC \\
$\tau$ & Total tax revenue as a percentage of nominal GDP (linearly interpolated to monthly frequency). & Monthly change & Ministry of Economy and INDEC \\
$d^{*}$ & Gross external debt, at nominal value, as a percentage of GDP (linearly interpolated to monthly frequency) in US dollars. & Monthly change & INDEC \\
\hline
\end{tabular}

\vspace{0.2cm}
\parbox{\textwidth}{\footnotesize \textit{Note:} the aggregate $M$ is also used
in the fiscal dominance specification. The monthly change is
$\Delta x_t=100\,(x_t-x_{t-1})/x_{t-1}$.}
\caption{Variables, definitions and data sources.}
\label{sup_mat:tab:data_sources}
\end{table}

\clearpage

\section{Combined directional association strength (CDAS) results}\label{Annex_CDAS}

\subsection{Simple Monetary Model (SMM)}\label{CDAS_mon2}

\begin{table}[ht]
\centering
\begin{tabular}{llrrrrrr}
   \hline
 &  & \multicolumn{2}{c}{Evaluated direction} & \multicolumn{2}{c}{Reverse} & & \\
\cmidrule(lr){3-4}\cmidrule(lr){5-6}
Model & Arc & $\hat f^{\pi}$ & $\hat f^{\text{U}}$ & $\hat f^{\pi}$ & $\hat f^{\text{U}}$ & $\text{CDAS}_{\text{ratio}}$ & CDAS \\
\hline
Both & $\Delta M_{t} \rightarrow \pi_{t}$ & 0.405 & 0.000 & 0.000 & 0.585 & 0.692 & 0.409 \\ 
  Learned & $\Delta M_{t} \rightarrow \Delta y_{t}$ & 0.766 & 0.422 & 0.000 & 0.130 & 9.170 & 0.902 \\ 
  Theoretical & $\Delta y_{t} \rightarrow \pi_{t}$ & 0.471 & 0.103 & 0.000 & 0.496 & 1.158 & 0.537 \\ 
   \hline
\end{tabular}
\vspace{0.2cm}
\parbox{\textwidth}{\footnotesize \textit{Note:} $\pi$ and U denote the inflation-restricted configuration, in which inflation cannot have children, and the unrestricted configuration (Section~\ref{sec:met_cdas}). ``Both'' indicates that the arc belongs to both the theoretical and the learned structure.}
\caption{Directional arc strength in the Simple Monetary Model (SMM).} 
\label{tab:cdas_mon2}
\end{table}

\subsection{Open Monetary Model (OEM)}\label{cdas_mon3}

\begin{table}[ht]
\centering
\begin{tabular}{llrrrrrr}
   \hline
 &  & \multicolumn{2}{c}{Evaluated direction} & \multicolumn{2}{c}{Reverse} & & \\
\cmidrule(lr){3-4}\cmidrule(lr){5-6}
Model & Arc & $\hat f^{\pi}$ & $\hat f^{\text{U}}$ & $\hat f^{\pi}$ & $\hat f^{\text{U}}$ & $\text{CDAS}_{\text{ratio}}$ & CDAS \\
\hline
Both & $\Delta M_{t} \rightarrow \pi_{t}$ & 0.226 & 0.008 & 0.000 & 0.528 & 0.444 & 0.307 \\ 
  Learned & $\Delta y_{t} \rightarrow \Delta i_{t}$ & 0.846 & 0.822 & 0.015 & 0.008 & 73.158 & 0.987 \\ 
  Learned & $\Delta M_{t} \rightarrow \Delta y_{t}$ & 0.655 & 0.293 & 0.000 & 0.158 & 5.987 & 0.857 \\ 
  Theoretical & $\Delta y_{t} \rightarrow \pi_{t}$ & 0.375 & 0.077 & 0.000 & 0.587 & 0.771 & 0.435 \\ 
  Theoretical & $\Delta i_{t} \rightarrow \pi_{t}$ & 0.004 & 0.010 & 0.000 & 0.037 & 0.380 & 0.276 \\ 
  Theoretical & $\Delta\varepsilon_{t} \rightarrow \pi_{t}$ & 0.379 & 0.025 & 0.000 & 0.816 & 0.495 & 0.331 \\ 
   \hline
\end{tabular}
\vspace{0.2cm}
\parbox{\textwidth}{\footnotesize \textit{Note:} $\pi$ and U denote the inflation-restricted configuration, in which inflation cannot have children, and the unrestricted configuration (Section~\ref{sec:met_cdas}). ``Both'' indicates that the arc belongs to both the theoretical and the learned structure.}
\caption{Directional arc strength in the Open-Economy Monetary Model (OEM).} 
\label{tab:cdas_mon3}
\end{table}

\clearpage
\subsection{High Inflation Model (HIM)}\label{cdas_def2}

\begin{table}[ht]
\centering
\begin{tabular}{llrrrrrr}
   \hline
 &  & \multicolumn{2}{c}{Evaluated direction} & \multicolumn{2}{c}{Reverse} & & \\
\cmidrule(lr){3-4}\cmidrule(lr){5-6}
Model & Arc & $\hat f^{\pi}$ & $\hat f^{\text{U}}$ & $\hat f^{\pi}$ & $\hat f^{\text{U}}$ & $\text{CDAS}_{\text{ratio}}$ & CDAS \\
\hline
Both & $\mathit{FD}_{t} \rightarrow (M/P)_{t}$ & 0.668 & 0.429 & 0.012 & 0.196 & 5.277 & 0.841 \\ 
  Both & $\pi^{e}_{t} \rightarrow \Delta e_{t}$ & 0.568 & 0.451 & 0.018 & 0.014 & 31.049 & 0.969 \\ 
  Learned & $(M/P)_{t} \rightarrow \mathit{CS}_{t}$ & 0.831 & 0.792 & 0.050 & 0.042 & 17.798 & 0.947 \\ 
  Learned & $(M/P)_{t} \rightarrow \pi^{e}_{t}$ & 0.968 & 0.810 & 0.002 & 0.106 & 16.459 & 0.943 \\ 
  Learned & $\pi^{e}_{t} \rightarrow \pi_{t}$ & 0.614 & 0.494 & 0.000 & 0.168 & 6.593 & 0.868 \\ 
  Theoretical & $\mathit{FD}_{t} \rightarrow \pi^{e}_{t}$ & 0.005 & 0.002 & 0.063 & 0.044 & 0.071 & 0.067 \\ 
  Theoretical & $(M/P)_{t} \rightarrow \pi_{t}$ & 0.247 & 0.080 & 0.000 & 0.200 & 1.639 & 0.621 \\ 
  Theoretical & $\Delta e_{t} \rightarrow \mathit{CS}_{t}$ & 0.025 & 0.024 & 0.057 & 0.049 & 0.459 & 0.314 \\ 
  Theoretical & $\Delta e_{t} \rightarrow \pi_{t}$ & 0.046 & 0.036 & 0.000 & 0.204 & 0.402 & 0.287 \\ 
   \hline
\end{tabular}
\vspace{0.2cm}
\parbox{\textwidth}{\footnotesize \textit{Note:} $\pi$ and U denote the inflation-restricted configuration, in which inflation cannot have children, and the unrestricted configuration (Section~\ref{sec:met_cdas}). ``Both'' indicates that the arc belongs to both the theoretical and the learned structure.}
\caption{Directional arc strength in the High Inflation Model (HIM).} 
\label{tab:cdas_def2}
\end{table}

\subsection{Fiscal Dominance Model (FDM)}\label{cdas_def9}

\begin{table}[ht]
\centering
\begin{tabular}{llrrrrrr}
   \hline
 &  & \multicolumn{2}{c}{Evaluated direction} & \multicolumn{2}{c}{Reverse} & & \\
\cmidrule(lr){3-4}\cmidrule(lr){5-6}
Model & Arc & $\hat f^{\pi}$ & $\hat f^{\text{U}}$ & $\hat f^{\pi}$ & $\hat f^{\text{U}}$ & $\text{CDAS}_{\text{ratio}}$ & CDAS \\
\hline
Both & $\Delta g_{t} \rightarrow \Delta M_{t}$ & 0.806 & 0.611 & 0.017 & 0.285 & 4.684 & 0.824 \\ 
  Both & $\Delta M_{t} \rightarrow \pi_{t}$ & 0.741 & 0.422 & 0.000 & 0.332 & 3.507 & 0.778 \\ 
  Both & $\Delta\tau_{t} \rightarrow \Delta d^{*}_{t}$ & 0.818 & 0.790 & 0.004 & 0.006 & 160.760 & 0.994 \\ 
  Learned & $\Delta g_{t} \rightarrow \Delta\tau_{t}$ & 0.933 & 0.899 & 0.000 & 0.034 & 54.536 & 0.982 \\ 
  Theoretical & $\Delta d^{*}_{t} \rightarrow \pi_{t}$ & 0.086 & 0.056 & 0.000 & 0.057 & 2.507 & 0.715 \\ 
  Theoretical & $\Delta g_{t} \rightarrow \Delta d^{*}_{t}$ & 0.119 & 0.103 & 0.003 & 0.020 & 9.893 & 0.908 \\ 
  Theoretical & $\Delta\tau_{t} \rightarrow \Delta M_{t}$ & 0.188 & 0.059 & 0.044 & 0.081 & 1.990 & 0.666 \\ 
   \hline
\end{tabular}
\vspace{0.2cm}
\parbox{\textwidth}{\footnotesize \textit{Note:} $\pi$ and U denote the inflation-restricted configuration, in which inflation cannot have children, and the unrestricted configuration (Section~\ref{sec:met_cdas}). ``Both'' indicates that the arc belongs to both the theoretical and the learned structure.}
\caption{Directional arc strength in the Fiscal Dominance Model (FDM).} 
\label{tab:cdas_def9}
\end{table}

\clearpage
\needspace{5\baselineskip}

\subsection{CDAS for lagged-variables Models}

\begin{table}[ht]
\centering
\footnotesize
\begin{tabular}{llrrrrr}
\toprule
 & & \multicolumn{2}{c}{Evaluated direction} & \multicolumn{2}{c}{Reverse} & \\
\cmidrule(lr){3-4}\cmidrule(lr){5-6}
Model & Arc & $\hat f^{\pi}$ & $\hat f^{\text{U}}$ & $\hat f^{\pi}$ & $\hat f^{\text{U}}$ & CDAS \\
\midrule
\multicolumn{7}{l}{\textit{Panel A: Intra-temporal arcs}} \\
\midrule
OEM & $\pi_{t-1} \rightarrow \Delta y_{t-1}$ & 0.689 & 0.689 & 0.013 & 0.013 & 0.981 \\
    & $\pi_{t-1} \rightarrow \Delta\varepsilon_{t-1}$ & 0.743 & 0.743 & 0.012 & 0.012 & 0.985 \\
    & $\Delta y_{t-1} \rightarrow \Delta i_{t-1}$ & 0.865 & 0.865 & 0.016 & 0.016 & 0.982 \\
\addlinespace
HIM & $\mathit{FD}_{t-1} \rightarrow (M/P)_{t-1}$ & 0.391 & 0.391 & 0.199 & 0.199 & 0.663 \\
    & $(M/P)_{t-1} \rightarrow \pi^{e}_{t-1}$ & 0.790 & 0.790 & 0.118 & 0.118 & 0.870 \\
    & $(M/P)_{t-1} \rightarrow \mathit{CS}_{t-1}$ & 0.778 & 0.778 & 0.036 & 0.036 & 0.955 \\
    & $\pi^{e}_{t-1} \rightarrow \pi_{t-1}$ & 0.475 & 0.475 & 0.188 & 0.188 & 0.717 \\
    & $\pi^{e}_{t-1} \rightarrow \Delta e_{t-1}$ & 0.420 & 0.420 & 0.014 & 0.014 & 0.968 \\
\addlinespace
FDM & $\Delta g_{t-12} \rightarrow \Delta M_{t-12}$ & 0.940 & 0.940 & 0.004 & 0.004 & 0.996 \\
    & $\Delta g_{t-12} \rightarrow \Delta\tau_{t-12}$ & 0.970 & 0.970 & 0.000 & 0.000 & 1.000 \\
    & $\Delta\tau_{t} \rightarrow \Delta d^{*}_{t}$ & 0.910 & 0.910 & 0.000 & 0.000 & 1.000 \\
\midrule
\multicolumn{7}{l}{\textit{Panel B: Inter-temporal arcs}} \\
\midrule
SMM & $\Delta M_{t-12} \rightarrow \pi_{t-1}$ & 0.432 & 0.432 & & & \\
    & $\pi_{t-1} \rightarrow \pi_{t}$ & 1.000 & 1.000 & & & \\
    & $\Delta y_{t-1} \rightarrow \Delta M_{t}$ & 0.462 & 0.394 & & & \\
    & $\Delta y_{t-1} \rightarrow \Delta y_{t}$ & 1.000 & 1.000 & & & \\
\addlinespace
OEM & $\Delta M_{t-12} \rightarrow \pi_{t-1}$ & 0.426 & 0.426 & & & \\
    & $\pi_{t-1} \rightarrow \pi_{t}$ & 1.000 & 1.000 & & & \\
    & $\Delta i_{t-1} \rightarrow \Delta M_{t}$ & 0.336 & 0.306 & & & \\
    & $\Delta y_{t-1} \rightarrow \Delta y_{t}$ & 1.000 & 1.000 & & & \\
    & $\Delta i_{t-1} \rightarrow \Delta i_{t}$ & 0.964 & 0.964 & & & \\
    & $\Delta\varepsilon_{t-1} \rightarrow \Delta\varepsilon_{t}$ & 0.704 & 0.498 & & & \\
\addlinespace
HIM & $\pi_{t-1} \rightarrow \pi_{t}$ & 0.983 & 0.983 & & & \\
    & $\mathit{FD}_{t-1} \rightarrow \mathit{FD}_{t}$ & 1.000 & 1.000 & & & \\
    & $(M/P)_{t-1} \rightarrow (M/P)_{t}$ & 0.950 & 0.950 & & & \\
    & $\pi^{e}_{t-1} \rightarrow \pi^{e}_{t}$ & 0.994 & 0.994 & & & \\
    & $\mathit{CS}_{t-1} \rightarrow \mathit{CS}_{t}$ & 0.999 & 0.999 & & & \\
    & $\Delta e_{t-1} \rightarrow \Delta e_{t}$ & 0.989 & 0.989 & & & \\
\addlinespace
FDM & $\Delta M_{t-12} \rightarrow \pi_{t-1}$ & 0.504 & 0.504 & & & \\
    & $\pi_{t-1} \rightarrow \pi_{t}$ & 1.000 & 1.000 & & & \\
    & $\Delta g_{t-12} \rightarrow \Delta g_{t}$ & 1.000 & 1.000 & & & \\
    & $\Delta\tau_{t-12} \rightarrow \Delta\tau_{t}$ & 1.000 & 1.000 & & & \\
    & $\Delta M_{t-12} \rightarrow \Delta M_{t}$ & 0.924 & 0.918 & & & \\
    & $\Delta d^{*}_{t-1} \rightarrow \Delta d^{*}_{t}$ & 1.000 & 1.000 & & & \\
\bottomrule
\end{tabular}

\vspace{0.2cm}
\parbox{\textwidth}{\footnotesize \textit{Note:} $\pi$ and U denote the inflation-restricted configuration, in which inflation cannot have children, and the unrestricted configuration (Section~\ref{sec:met_cdas}). For inter-temporal arcs, the reverse orientation is ruled out by temporal precedence, so only the frequency of appearance across resamples is reported.}
\caption{Arc frequency and directional strength in the lagged models}
\label{tab:cdas_lag}
\end{table}

\FloatBarrier   
\clearpage

\section{Conditional probability tables: Contemporaneous Models}\label{Annex_CPT_sta}

\subsection{Simple Monetary Model (OEM)}
\label{Annex_CPT_sta_mon2}

\begin{table}[ht]
\centering
\tiny
\begin{tabular}{lrrr}
\hline
 & $\Delta M_{t}$ & & \\
\hline
[-62.67, 0.11] & 0.11\,(0.024) & & \\
(0.11, 6.87] & 0.77\,(0.045) & & \\
(6.87, 37.19] & 0.11\,(0.036) & & \\
\hline
\hline
$\pi_{t}$ / $\Delta M_{t}$ & [-62.67, 0.11] & (0.11, 6.87] & (6.87, 37.19] \\
\hline
[-0.39, 0.90] & 0.17\,(0.081) & 0.14\,(0.059) & 0.03\,(0.015) \\
(0.90, 1.57] & 0.14\,(0.059) & 0.24\,(0.050) & 0.17\,(0.089) \\
(1.57, 2.80] & 0.14\,(0.076) & 0.38\,(0.070) & 0.10\,(0.057) \\
(2.80, 25.47] & 0.56\,(0.139) & 0.24\,(0.071) & 0.70\,(0.132) \\
\hline
\hline
$\Delta y_{t}$ / $\Delta M_{t}$ & [-62.67, 0.11] & (0.11, 6.87] & (6.87, 37.19] \\
\hline
[-5.22, -0.42] & 0.46\,(0.104) & 0.14\,(0.041) & 0.39\,(0.096) \\
(-0.42, 0.62] & 0.39\,(0.095) & 0.55\,(0.069) & 0.25\,(0.115) \\
(0.62, 3.54] & 0.15\,(0.048) & 0.31\,(0.076) & 0.36\,(0.075) \\
\hline
\end{tabular}
\caption{Conditional probability tables of the learned network for the Simple Monetary Model (SMM).}
\label{tab:mon2_sta_cpt}
\end{table}

\subsection{Open Monetary Model (OEM)}
\label{Annex_CPT_sta_mon3}

\begin{table}[ht]
\centering
\tiny
\begin{tabular}{lrrr}
\hline
 & $\Delta M_{t}$ & & \\
\hline
[-62.67, 0.11] & 0.11\,(0.024) & & \\
(0.11, 6.87] & 0.77\,(0.045) & & \\
(6.87, 37.19] & 0.11\,(0.036) & & \\
\hline
\hline
 & $\Delta\varepsilon_{t}$ & & \\
\hline
[-12.80, -1.05] & 0.40\,(0.042) & & \\
(-1.05, 2.45] & 0.49\,(0.047) & & \\
(2.45, 50.12] & 0.11\,(0.027) & & \\
\hline
\hline
$\pi_{t}$ / $\Delta M_{t}$ & [-62.67, 0.11] & (0.11, 6.87] & (6.87, 37.19] \\
\hline
[-0.39, 0.90] & 0.17\,(0.081) & 0.14\,(0.059) & 0.03\,(0.015) \\
(0.90, 1.57] & 0.14\,(0.059) & 0.24\,(0.050) & 0.17\,(0.089) \\
(1.57, 2.80] & 0.14\,(0.076) & 0.38\,(0.070) & 0.10\,(0.057) \\
(2.80, 25.47] & 0.56\,(0.139) & 0.24\,(0.071) & 0.70\,(0.132) \\
\hline
\hline
$\Delta y_{t}$ / $\Delta M_{t}$ & [-62.67, 0.11] & (0.11, 6.87] & (6.87, 37.19] \\
\hline
[-5.22, -0.42] & 0.46\,(0.104) & 0.14\,(0.041) & 0.39\,(0.096) \\
(-0.42, 0.24] & 0.25\,(0.088) & 0.35\,(0.065) & 0.11\,(0.072) \\
(0.24, 3.54] & 0.29\,(0.095) & 0.51\,(0.080) & 0.50\,(0.081) \\
\hline
\hline
$\Delta i_{t}$ / $\Delta y_{t}$ & [-5.22, -0.42] & (-0.42, 0.24] & (0.24, 3.54] \\
\hline
[-43.15, -3.82] & 0.33\,(0.101) & 0.20\,(0.062) & 0.10\,(0.027) \\
(-3.82, 5.58] & 0.33\,(0.087) & 0.56\,(0.068) & 0.76\,(0.042) \\
(5.58, 37.58] & 0.33\,(0.063) & 0.25\,(0.047) & 0.14\,(0.036) \\
\hline
\end{tabular}
\caption{Conditional probability tables of the learned network for the Open-Economy Monetary Model (OEM).}
\label{tab:mon3_sta_cpt}
\end{table}

\clearpage

\subsection{High Inflation Model (HIM)}
\label{Annex_CPT_sta_def2}

\begin{table}[ht]
\centering
\tiny
\begin{tabular}{lrrr}
\hline
 & $\mathit{FD}_{t}$ & & \\
\hline
[-3.59, -0.49] & 0.57\,(0.094) & & \\
(-0.49, -0.06] & 0.23\,(0.063) & & \\
(-0.06, 1.31] & 0.19\,(0.063) & & \\
\hline
\hline
$(M/P)_{t}$ / $\mathit{FD}_{t}$ & [-3.59, -0.49] & (-0.49, -0.06] & (-0.06, 1.31] \\
\hline
[8.22, 8.64] & 0.04\,(0.025) & 0.08\,(0.033) & 0.21\,(0.150) \\
(8.64, 9.06] & 0.51\,(0.107) & 0.06\,(0.049) & 0.09\,(0.084) \\
(9.06, 9.41] & 0.45\,(0.110) & 0.86\,(0.065) & 0.69\,(0.161) \\
\hline
\hline
$\pi^{e}_{t}$ / $(M/P)_{t}$ & [8.22, 8.64] & (8.64, 9.06] & (9.06, 9.41] \\
\hline
[11.73, 26.17] & 0.06\,(0.103) & 0.02\,(0.007) & 0.09\,(0.029) \\
(26.17, 40.46] & 0.06\,(0.103) & 0.36\,(0.145) & 0.86\,(0.037) \\
(40.46, 230.00] & 0.88\,(0.206) & 0.62\,(0.146) & 0.05\,(0.025) \\
\hline
\hline
$\mathit{CS}_{t}$ / $(M/P)_{t}$ & [8.22, 8.64] & (8.64, 9.06] & (9.06, 9.41] \\
\hline
[0.04, 0.09] & 0.06\,(0.103) & 0.02\,(0.007) & 0.26\,(0.111) \\
(0.09, 0.12] & 0.06\,(0.103) & 0.02\,(0.007) & 0.22\,(0.077) \\
(0.12, 0.42] & 0.88\,(0.206) & 0.97\,(0.015) & 0.52\,(0.125) \\
\hline
\hline
$\pi_{t}$ / $\pi^{e}_{t}$ & [11.73, 26.17] & (26.17, 40.46] & (40.46, 230.00] \\
\hline
[-0.39, 0.90] & 0.48\,(0.195) & 0.09\,(0.045) & 0.01\,(0.007) \\
(0.90, 1.57] & 0.13\,(0.040) & 0.27\,(0.052) & 0.04\,(0.029) \\
(1.57, 2.80] & 0.34\,(0.178) & 0.46\,(0.063) & 0.14\,(0.062) \\
(2.80, 25.47] & 0.06\,(0.041) & 0.18\,(0.060) & 0.80\,(0.087) \\
\hline
\hline
$\Delta e_{t}$ / $\pi^{e}_{t}$ & [11.73, 26.17] & (26.17, 40.46] & (40.46, 230.00] \\
\hline
[-6.65, 1.39] & 0.84\,(0.110) & 0.68\,(0.073) & 0.18\,(0.077) \\
(1.39, 2.97] & 0.08\,(0.055) & 0.16\,(0.055) & 0.35\,(0.084) \\
(2.97, 81.44] & 0.08\,(0.055) & 0.16\,(0.048) & 0.47\,(0.122) \\
\hline
\end{tabular}
\caption{Conditional probability tables of the learned network for the High Inflation Model (HIM).}
\label{tab:def2_sta_cpt}
\end{table}

\subsection{Fiscal Dominance Model (FDM)}\label{Annex_CPT_sta_def9}

\begin{table}[ht]
\centering
\tiny
\begin{tabular}{lrrr}
\hline
 & $\Delta g_{t}$ & & \\
\hline
[-46.79, -1.30] & 0.50\,(0.018) & & \\
(-1.30, 27.51] & 0.39\,(0.023) & & \\
(27.51, 89.19] & 0.11\,(0.011) & & \\
\hline
\hline
$\Delta\tau_{t}$ / $\Delta g_{t}$ & [-46.79, -1.30] & (-1.30, 27.51] & (27.51, 89.19] \\
\hline
[-24.05, -6.76] & 0.31\,(0.024) & 0.10\,(0.026) & 0.04\,(0.004) \\
(-6.76, 1.02] & 0.37\,(0.042) & 0.48\,(0.042) & 0.19\,(0.057) \\
(1.02, 77.90] & 0.33\,(0.033) & 0.41\,(0.034) & 0.77\,(0.055) \\
\hline
\hline
$\Delta M_{t}$ / $\Delta g_{t}$ & [-46.79, -1.30] & (-1.30, 27.51] & (27.51, 89.19] \\
\hline
[-62.67, 2.09] & 0.61\,(0.069) & 0.48\,(0.069) & 0.11\,(0.059) \\
(2.09, 4.24] & 0.28\,(0.056) & 0.29\,(0.053) & 0.30\,(0.091) \\
(4.24, 37.19] & 0.11\,(0.039) & 0.23\,(0.067) & 0.59\,(0.095) \\
\hline
\hline
$\pi_{t}$ / $\Delta M_{t}$ & [-62.67, 2.09] & (2.09, 4.24] & (4.24, 37.19] \\
\hline
[-0.39, 0.90] & 0.21\,(0.074) & 0.08\,(0.044) & 0.02\,(0.004) \\
(0.90, 1.57] & 0.27\,(0.057) & 0.20\,(0.069) & 0.13\,(0.056) \\
(1.57, 2.80] & 0.29\,(0.070) & 0.44\,(0.086) & 0.25\,(0.075) \\
(2.80, 25.47] & 0.24\,(0.077) & 0.28\,(0.092) & 0.61\,(0.112) \\
\hline
\hline
$\Delta d^{*}_{t}$ / $\Delta\tau_{t}$ & [-24.05, -6.76] & (-6.76, 1.02] & (1.02, 77.90] \\
\hline
[-18.03, -1.28] & 0.61\,(0.071) & 0.44\,(0.055) & 0.26\,(0.042) \\
(-1.28, 1.32] & 0.18\,(0.053) & 0.44\,(0.067) & 0.46\,(0.072) \\
(1.32, 60.14] & 0.20\,(0.063) & 0.11\,(0.049) & 0.28\,(0.062) \\
\hline
\end{tabular}
\caption{Conditional probability tables of the learned network for the Fiscal Dominance Model (FDM).}
\label{tab:def9_sta_cpt}
\end{table}

\clearpage

\section{Conditional probability tables: Lagged Models}\label{Annex_CPT_lag}

\subsection{Simple Monetary Model (OEM)}\label{Annex_CPT_lag_mon2}

\begin{table}[ht]
\centering
\tiny
\begin{tabular}{lrrrr}
\hline
 & $\Delta M_{t-12}$ & & & \\
\hline
[-62.67, 0.11] & 0.10\,(0.023) & & & \\
(0.11, 6.87] & 0.80\,(0.034) & & & \\
(6.87, 37.19] & 0.10\,(0.030) & & & \\
\hline
\hline
 & $\Delta y_{t-1}$ & & & \\
\hline
[-5.22, -0.42] & 0.22\,(0.052) & & & \\
(-0.42, 0.62] & 0.51\,(0.065) & & & \\
(0.62, 3.54] & 0.28\,(0.062) & & & \\
\hline
\hline
$\pi_{t-1}$ / $\Delta M_{t-12}$ & [-62.67, 0.11] & (0.11, 6.87] & (6.87, 37.19] & \\
\hline
[-0.39, 0.90] & 0.03\,(0.009) & 0.14\,(0.062) & 0.04\,(0.020) & \\
(0.90, 1.57] & 0.32\,(0.097) & 0.20\,(0.043) & 0.08\,(0.071) & \\
(1.57, 2.80] & 0.45\,(0.088) & 0.34\,(0.064) & 0.12\,(0.092) & \\
(2.80, 25.47] & 0.20\,(0.061) & 0.31\,(0.083) & 0.76\,(0.142) & \\
\hline
\hline
$\Delta M_{t}$ / $\Delta y_{t-1}$ & [-5.22, -0.42] & (-0.42, 0.62] & (0.62, 3.54] & \\
\hline
[-62.67, 0.11] & 0.26\,(0.061) & 0.08\,(0.024) & 0.08\,(0.027) & \\
(0.11, 6.87] & 0.49\,(0.093) & 0.86\,(0.027) & 0.80\,(0.064) & \\
(6.87, 37.19] & 0.26\,(0.088) & 0.06\,(0.017) & 0.12\,(0.056) & \\
\hline
\hline
$\Delta y_{t}$ / $\Delta y_{t-1}$ & [-5.22, -0.42] & (-0.42, 0.62] & (0.62, 3.54] & \\
\hline
[-5.22, -0.42] & 0.76\,(0.046) & 0.08\,(0.022) & 0.03\,(0.019) & \\
(-0.42, 0.62] & 0.12\,(0.047) & 0.86\,(0.023) & 0.17\,(0.040) & \\
(0.62, 3.54] & 0.12\,(0.031) & 0.05\,(0.017) & 0.80\,(0.044) & \\
\hline
\hline
$\pi_{t}$ / $\pi_{t-1}$ & [-0.39, 0.90] & (0.90, 1.57] & (1.57, 2.80] & (2.80, 25.47] \\
\hline
[-0.39, 0.90] & 0.72\,(0.127) & 0.12\,(0.045) & 0.02\,(0.013) & 0.01\,(0.003) \\
(0.90, 1.57] & 0.23\,(0.090) & 0.48\,(0.069) & 0.20\,(0.043) & 0.02\,(0.014) \\
(1.57, 2.80] & 0.02\,(0.028) & 0.37\,(0.080) & 0.62\,(0.050) & 0.15\,(0.049) \\
(2.80, 25.47] & 0.02\,(0.028) & 0.03\,(0.022) & 0.16\,(0.049) & 0.82\,(0.057) \\
\hline
\end{tabular}
\caption{Conditional probability tables for the lagged Simple Monetary Model (SMM).}
\label{tab:mon2_lag_cpt}
\end{table}

\clearpage 

\subsection{Open Monetary Model (OEM)}\label{Annex_CPT_lag_mon3}

\begin{table}[ht]
\centering
\tiny
\begin{tabular}{lrrrr}
\hline
 & $\Delta M_{t-12}$ & & & \\
\hline
[-62.67, 0.11] & 0.10\,(0.023) & & & \\
(0.11, 6.87] & 0.80\,(0.034) & & & \\
(6.87, 37.19] & 0.10\,(0.030) & & & \\
\hline
\hline
$\pi_{t-1}$ / $\Delta M_{t-12}$ & [-62.67, 0.11] & (0.11, 6.87] & (6.87, 37.19] & \\
\hline
[-0.39, 0.90] & 0.03\,(0.009) & 0.14\,(0.062) & 0.04\,(0.020) & \\
(0.90, 1.57] & 0.32\,(0.097) & 0.20\,(0.043) & 0.08\,(0.071) & \\
(1.57, 2.80] & 0.45\,(0.088) & 0.34\,(0.064) & 0.12\,(0.092) & \\
(2.80, 25.47] & 0.20\,(0.061) & 0.31\,(0.083) & 0.76\,(0.142) & \\
\hline
\hline
$\pi_{t}$ / $\pi_{t-1}$ & [-0.39, 0.90] & (0.90, 1.57] & (1.57, 2.80] & (2.80, 25.47] \\
\hline
[-0.39, 0.90] & 0.72\,(0.127) & 0.12\,(0.045) & 0.02\,(0.013) & 0.01\,(0.003) \\
(0.90, 1.57] & 0.23\,(0.090) & 0.48\,(0.069) & 0.20\,(0.043) & 0.02\,(0.014) \\
(1.57, 2.80] & 0.02\,(0.028) & 0.37\,(0.080) & 0.62\,(0.050) & 0.15\,(0.049) \\
(2.80, 25.47] & 0.02\,(0.028) & 0.03\,(0.022) & 0.16\,(0.049) & 0.82\,(0.057) \\
\hline
\hline
$\Delta y_{t-1}$ / $\pi_{t-1}$ & [-0.39, 0.90] & (0.90, 1.57] & (1.57, 2.80] & (2.80, 25.47] \\
\hline
[-5.22, -0.42] & 0.20\,(0.174) & 0.14\,(0.067) & 0.13\,(0.046) & 0.35\,(0.090) \\
(-0.42, 0.24] & 0.06\,(0.092) & 0.25\,(0.063) & 0.47\,(0.081) & 0.29\,(0.080) \\
(0.24, 3.54] & 0.73\,(0.203) & 0.61\,(0.080) & 0.41\,(0.091) & 0.35\,(0.097) \\
\hline
\hline
$\Delta\varepsilon_{t-1}$ / $\pi_{t-1}$ & [-0.39, 0.90] & (0.90, 1.57] & (1.57, 2.80] & (2.80, 25.47] \\
\hline
[-12.80, -1.05] & 0.17\,(0.044) & 0.23\,(0.059) & 0.57\,(0.059) & 0.44\,(0.057) \\
(-1.05, 2.45] & 0.73\,(0.092) & 0.73\,(0.060) & 0.34\,(0.056) & 0.37\,(0.062) \\
(2.45, 50.12] & 0.10\,(0.093) & 0.04\,(0.019) & 0.09\,(0.042) & 0.19\,(0.054) \\
\hline
\hline
$\Delta y_{t}$ / $\Delta y_{t-1}$ & [-5.22, -0.42] & (-0.42, 0.24] & (0.24, 3.54] & \\
\hline
[-5.22, -0.42] & 0.76\,(0.046) & 0.12\,(0.028) & 0.03\,(0.017) & \\
(-0.42, 0.24] & 0.10\,(0.046) & 0.80\,(0.029) & 0.09\,(0.026) & \\
(0.24, 3.54] & 0.14\,(0.037) & 0.08\,(0.027) & 0.88\,(0.031) & \\
\hline
\hline
$\Delta\varepsilon_{t}$ / $\Delta\varepsilon_{t-1}$ & [-12.80, -1.05] & (-1.05, 2.45] & (2.45, 50.12] & \\
\hline
[-12.80, -1.05] & 0.60\,(0.050) & 0.30\,(0.037) & 0.19\,(0.066) & \\
(-1.05, 2.45] & 0.34\,(0.050) & 0.58\,(0.053) & 0.48\,(0.089) & \\
(2.45, 50.12] & 0.05\,(0.019) & 0.12\,(0.033) & 0.33\,(0.062) & \\
\hline
\hline
$\Delta i_{t-1}$ / $\Delta y_{t-1}$ & [-5.22, -0.42] & (-0.42, 0.24] & (0.24, 3.54] & \\
\hline
[-43.15, -3.82] & 0.33\,(0.100) & 0.20\,(0.063) & 0.09\,(0.028) & \\
(-3.82, 5.58] & 0.33\,(0.084) & 0.57\,(0.069) & 0.76\,(0.045) & \\
(5.58, 37.58] & 0.33\,(0.061) & 0.23\,(0.045) & 0.15\,(0.037) & \\
\hline
\hline
$\Delta M_{t}$ / $\Delta i_{t-1}$ & [-43.15, -3.82] & (-3.82, 5.58] & (5.58, 37.58] & \\
\hline
[-62.67, 0.11] & 0.22\,(0.071) & 0.04\,(0.014) & 0.26\,(0.066) & \\
(0.11, 6.87] & 0.55\,(0.095) & 0.89\,(0.033) & 0.58\,(0.092) & \\
(6.87, 37.19] & 0.24\,(0.090) & 0.07\,(0.032) & 0.16\,(0.061) & \\
\hline
\hline
$\Delta i_{t}$ / $\Delta i_{t-1}$ & [-43.15, -3.82] & (-3.82, 5.58] & (5.58, 37.58] & \\
\hline
[-43.15, -3.82] & 0.57\,(0.074) & 0.08\,(0.024) & 0.12\,(0.038) & \\
(-3.82, 5.58] & 0.29\,(0.071) & 0.78\,(0.042) & 0.40\,(0.050) & \\
(5.58, 37.58] & 0.14\,(0.041) & 0.13\,(0.029) & 0.48\,(0.047) & \\
\hline
\end{tabular}
\caption{Conditional probability tables for the lagged Open-Economy Monetary Model (OEM).}
\label{tab:mon3_lag_cpt}
\end{table}

\clearpage

\subsection{High Inflation Model (HIM)}\label{Annex_CPT_lag_def2}

\begin{table}[ht]
\centering
\tiny
\begin{tabular}{lrrrr}
\hline
 & $\mathit{FD}_{t-1}$ & & & \\
\hline
[-3.59, -0.49] & 0.58\,(0.093) & & & \\
(-0.49, -0.06] & 0.23\,(0.063) & & & \\
(-0.06, 1.31] & 0.19\,(0.061) & & & \\
\hline
\hline
$\mathit{FD}_{t}$ / $\mathit{FD}_{t-1}$ & [-3.59, -0.49] & (-0.49, -0.06] & (-0.06, 1.31] & \\
\hline
[-3.59, -0.49] & 0.94\,(0.022) & 0.14\,(0.036) & 0.03\,(0.026) & \\
(-0.49, -0.06] & 0.06\,(0.021) & 0.74\,(0.058) & 0.16\,(0.065) & \\
(-0.06, 1.31] & 0.01\,(0.001) & 0.12\,(0.044) & 0.81\,(0.080) & \\
\hline
\hline
$(M/P)_{t-1}$ / $\mathit{FD}_{t-1}$ & [-3.59, -0.49] & (-0.49, -0.06] & (-0.06, 1.31] & \\
\hline
[8.22, 8.64] & 0.04\,(0.025) & 0.06\,(0.025) & 0.21\,(0.142) & \\
(8.64, 9.06] & 0.51\,(0.108) & 0.06\,(0.049) & 0.09\,(0.084) & \\
(9.06, 9.41] & 0.45\,(0.111) & 0.88\,(0.059) & 0.69\,(0.159) & \\
\hline
\hline
$(M/P)_{t}$ / $(M/P)_{t-1}$ & [8.22, 8.64] & (8.64, 9.06] & (9.06, 9.41] & \\
\hline
[8.22, 8.64] & 0.76\,(0.202) & 0.06\,(0.035) & 0.01\,(0.001) & \\
(8.64, 9.06] & 0.18\,(0.134) & 0.82\,(0.056) & 0.08\,(0.033) & \\
(9.06, 9.41] & 0.06\,(0.102) & 0.13\,(0.045) & 0.92\,(0.034) & \\
\hline
\hline
$\pi^{e}_{t-1}$ / $(M/P)_{t-1}$ & [8.22, 8.64] & (8.64, 9.06] & (9.06, 9.41] & \\
\hline
[11.73, 26.17] & 0.06\,(0.102) & 0.02\,(0.005) & 0.09\,(0.030) & \\
(26.17, 40.46] & 0.06\,(0.102) & 0.36\,(0.145) & 0.86\,(0.037) & \\
(40.46, 230.00] & 0.87\,(0.205) & 0.62\,(0.147) & 0.05\,(0.025) & \\
\hline
\hline
$\mathit{CS}_{t-1}$ / $(M/P)_{t-1}$ & [8.22, 8.64] & (8.64, 9.06] & (9.06, 9.41] & \\
\hline
[0.04, 0.09] & 0.06\,(0.102) & 0.02\,(0.005) & 0.26\,(0.110) & \\
(0.09, 0.12] & 0.06\,(0.102) & 0.02\,(0.005) & 0.22\,(0.077) & \\
(0.12, 0.42] & 0.87\,(0.205) & 0.97\,(0.011) & 0.52\,(0.124) & \\
\hline
\hline
$\pi_{t-1}$ / $\pi^{e}_{t-1}$ & [11.73, 26.17] & (26.17, 40.46] & (40.46, 230.00] & \\
\hline
[-0.39, 0.90] & 0.48\,(0.195) & 0.09\,(0.043) & 0.01\,(0.007) & \\
(0.90, 1.57] & 0.13\,(0.040) & 0.27\,(0.051) & 0.04\,(0.029) & \\
(1.57, 2.80] & 0.34\,(0.177) & 0.46\,(0.063) & 0.13\,(0.060) & \\
(2.80, 25.47] & 0.06\,(0.041) & 0.18\,(0.060) & 0.81\,(0.087) & \\
\hline
\hline
$\pi^{e}_{t}$ / $\pi^{e}_{t-1}$ & [11.73, 26.17] & (26.17, 40.46] & (40.46, 230.00] & \\
\hline
[11.73, 26.17] & 0.50\,(0.156) & 0.04\,(0.015) & 0.02\,(0.010) & \\
(26.17, 40.46] & 0.43\,(0.145) & 0.93\,(0.018) & 0.06\,(0.054) & \\
(40.46, 230.00] & 0.08\,(0.055) & 0.04\,(0.014) & 0.92\,(0.062) & \\
\hline
\hline
$\Delta e_{t-1}$ / $\pi^{e}_{t-1}$ & [11.73, 26.17] & (26.17, 40.46] & (40.46, 230.00] & \\
\hline
[-6.65, 1.39] & 0.84\,(0.111) & 0.68\,(0.074) & 0.18\,(0.080) & \\
(1.39, 2.97] & 0.08\,(0.055) & 0.16\,(0.055) & 0.34\,(0.082) & \\
(2.97, 81.44] & 0.08\,(0.055) & 0.16\,(0.049) & 0.48\,(0.126) & \\
\hline
\hline
$\mathit{CS}_{t}$ / $\mathit{CS}_{t-1}$ & [0.04, 0.09] & (0.09, 0.12] & (0.12, 0.42] & \\
\hline
[0.04, 0.09] & 0.81\,(0.090) & 0.20\,(0.137) & 0.01\,(0.001) & \\
(0.09, 0.12] & 0.14\,(0.068) & 0.64\,(0.176) & 0.03\,(0.017) & \\
(0.12, 0.42] & 0.06\,(0.036) & 0.16\,(0.089) & 0.96\,(0.017) & \\
\hline
\hline
$\pi_{t}$ / $\pi_{t-1}$ & [-0.39, 0.90] & (0.90, 1.57] & (1.57, 2.80] & (2.80, 25.47] \\
\hline
[-0.39, 0.90] & 0.71\,(0.161) & 0.09\,(0.036) & 0.02\,(0.013) & 0.01\,(0.002) \\
(0.90, 1.57] & 0.23\,(0.110) & 0.46\,(0.071) & 0.20\,(0.043) & 0.02\,(0.014) \\
(1.57, 2.80] & 0.03\,(0.040) & 0.41\,(0.082) & 0.62\,(0.048) & 0.15\,(0.045) \\
(2.80, 25.47] & 0.03\,(0.040) & 0.04\,(0.023) & 0.16\,(0.047) & 0.82\,(0.052) \\
\hline
\hline
$\Delta e_{t}$ / $\Delta e_{t-1}$ & [-6.65, 1.39] & (1.39, 2.97] & (2.97, 81.44] & \\
\hline
[-6.65, 1.39] & 0.83\,(0.047) & 0.19\,(0.064) & 0.18\,(0.063) & \\
(1.39, 2.97] & 0.09\,(0.027) & 0.62\,(0.099) & 0.15\,(0.052) & \\
(2.97, 81.44] & 0.08\,(0.030) & 0.19\,(0.058) & 0.67\,(0.084) & \\
\hline
\end{tabular}
\caption{Conditional probability tables for the lagged High Inflation Model (HIM).}
\label{tab:def2_lag_cpt}
\end{table}

\clearpage

\subsection{Fiscal Dominance Model (FDM)}\label{Annex_CPT_lag_def9}

\begin{table}[ht]
\centering
\tiny
\begin{tabular}{lrrrr}
\hline
 & $\Delta g_{t-12}$ & & & \\
\hline
[-46.79, -1.30] & 0.50\,(0.018) & & & \\
(-1.30, 27.51] & 0.39\,(0.023) & & & \\
(27.51, 89.19] & 0.11\,(0.011) & & & \\
\hline
\hline
 & $\Delta d^{*}_{t-1}$ & & & \\
\hline
[-18.03, -1.28] & 0.39\,(0.040) & & & \\
(-1.28, 1.32] & 0.40\,(0.049) & & & \\
(1.32, 60.14] & 0.20\,(0.046) & & & \\
\hline
\hline
$\Delta g_{t}$ / $\Delta g_{t-12}$ & [-46.79, -1.30] & (-1.30, 27.51] & (27.51, 89.19] & \\
\hline
[-46.79, -1.30] & 0.77\,(0.030) & 0.26\,(0.033) & 0.04\,(0.004) & \\
(-1.30, 27.51] & 0.22\,(0.030) & 0.66\,(0.040) & 0.31\,(0.067) & \\
(27.51, 89.19] & 0.01\,(0.000) & 0.08\,(0.020) & 0.65\,(0.066) & \\
\hline
\hline
$\Delta\tau_{t-12}$ / $\Delta g_{t-12}$ & [-46.79, -1.30] & (-1.30, 27.51] & (27.51, 89.19] & \\
\hline
[-24.05, -6.76] & 0.31\,(0.024) & 0.10\,(0.027) & 0.04\,(0.004) & \\
(-6.76, 1.02] & 0.37\,(0.045) & 0.49\,(0.045) & 0.19\,(0.058) & \\
(1.02, 77.90] & 0.32\,(0.035) & 0.41\,(0.036) & 0.76\,(0.056) & \\
\hline
\hline
$\Delta M_{t-12}$ / $\Delta g_{t-12}$ & [-46.79, -1.30] & (-1.30, 27.51] & (27.51, 89.19] & \\
\hline
[-62.67, 2.09] & 0.61\,(0.070) & 0.50\,(0.070) & 0.12\,(0.060) & \\
(2.09, 4.24] & 0.29\,(0.059) & 0.31\,(0.052) & 0.31\,(0.091) & \\
(4.24, 37.19] & 0.10\,(0.029) & 0.19\,(0.067) & 0.57\,(0.095) & \\
\hline
\hline
$\pi_{t-1}$ / $\Delta M_{t-12}$ & [-62.67, 2.09] & (2.09, 4.24] & (4.24, 37.19] & \\
\hline
[-0.39, 0.90] & 0.16\,(0.066) & 0.13\,(0.060) & 0.02\,(0.005) & \\
(0.90, 1.57] & 0.27\,(0.050) & 0.15\,(0.045) & 0.09\,(0.065) & \\
(1.57, 2.80] & 0.32\,(0.061) & 0.41\,(0.082) & 0.24\,(0.099) & \\
(2.80, 25.47] & 0.25\,(0.070) & 0.31\,(0.100) & 0.65\,(0.131) & \\
\hline
\hline
$\Delta\tau_{t}$ / $\Delta\tau_{t-12}$ & [-24.05, -6.76] & (-6.76, 1.02] & (1.02, 77.90] & \\
\hline
[-24.05, -6.76] & 0.61\,(0.049) & 0.12\,(0.034) & 0.07\,(0.023) & \\
(-6.76, 1.02] & 0.30\,(0.047) & 0.65\,(0.049) & 0.19\,(0.045) & \\
(1.02, 77.90] & 0.09\,(0.034) & 0.23\,(0.042) & 0.74\,(0.049) & \\
\hline
\hline
$\Delta M_{t}$ / $\Delta M_{t-12}$ & [-62.67, 2.09] & (2.09, 4.24] & (4.24, 37.19] & \\
\hline
[-62.67, 2.09] & 0.68\,(0.058) & 0.37\,(0.060) & 0.16\,(0.048) & \\
(2.09, 4.24] & 0.26\,(0.050) & 0.40\,(0.060) & 0.21\,(0.073) & \\
(4.24, 37.19] & 0.07\,(0.032) & 0.23\,(0.069) & 0.63\,(0.089) & \\
\hline
\hline
$\pi_{t}$ / $\pi_{t-1}$ & [-0.39, 0.90] & (0.90, 1.57] & (1.57, 2.80] & (2.80, 25.47] \\
\hline
[-0.39, 0.90] & 0.72\,(0.127) & 0.12\,(0.045) & 0.02\,(0.013) & 0.01\,(0.003) \\
(0.90, 1.57] & 0.23\,(0.090) & 0.48\,(0.069) & 0.20\,(0.043) & 0.02\,(0.014) \\
(1.57, 2.80] & 0.02\,(0.028) & 0.37\,(0.080) & 0.62\,(0.050) & 0.15\,(0.049) \\
(2.80, 25.47] & 0.02\,(0.028) & 0.03\,(0.022) & 0.16\,(0.049) & 0.82\,(0.057) \\
\hline
\hline
\multicolumn{5}{c}{$\Delta d^{*}_{t-1} \in [-18.03, -1.28]$} \\
\hline
$\Delta d^{*}_{t}$ / $\Delta\tau_{t}$ & [-24.05, -6.76] & (-6.76, 1.02] & (1.02, 77.90] & \\
\hline
[-18.03, -1.28] & 0.84\,(0.101) & 0.86\,(0.059) & 0.45\,(0.067) & \\
(-1.28, 1.32] & 0.12\,(0.099) & 0.08\,(0.045) & 0.42\,(0.077) & \\
(1.32, 60.14] & 0.03\,(0.010) & 0.06\,(0.044) & 0.13\,(0.056) & \\
\hline
\multicolumn{5}{c}{$\Delta d^{*}_{t-1} \in (-1.28, 1.32]$} \\
\hline
$\Delta d^{*}_{t}$ / $\Delta\tau_{t}$ & [-24.05, -6.76] & (-6.76, 1.02] & (1.02, 77.90] & \\
\hline
[-18.03, -1.28] & 0.70\,(0.092) & 0.06\,(0.037) & 0.06\,(0.037) & \\
(-1.28, 1.32] & 0.18\,(0.080) & 0.90\,(0.054) & 0.67\,(0.090) & \\
(1.32, 60.14] & 0.12\,(0.070) & 0.04\,(0.027) & 0.27\,(0.083) & \\
\hline
\multicolumn{5}{c}{$\Delta d^{*}_{t-1} \in (1.32, 60.14]$} \\
\hline
$\Delta d^{*}_{t}$ / $\Delta\tau_{t}$ & [-24.05, -6.76] & (-6.76, 1.02] & (1.02, 77.90] & \\
\hline
[-18.03, -1.28] & 0.40\,(0.096) & 0.22\,(0.131) & 0.20\,(0.099) & \\
(-1.28, 1.32] & 0.15\,(0.087) & 0.29\,(0.149) & 0.20\,(0.117) & \\
(1.32, 60.14] & 0.46\,(0.094) & 0.49\,(0.171) & 0.61\,(0.168) & \\
\hline
\end{tabular}
\caption{Conditional probability tables for the lagged Fiscal Dominance Model (FDM).}
\label{tab:def9_lag_cpt}
\end{table}



\clearpage
\section*{Supplementary Material}
\setcounter{section}{0}
\setcounter{table}{0}
\setcounter{figure}{0}
\setcounter{equation}{0}
\renewcommand{\thesection}{S\arabic{section}}
\renewcommand{\thetable}{S\arabic{table}}
\renewcommand{\thefigure}{S\arabic{figure}}
\renewcommand{\theequation}{S\arabic{equation}}

\addcontentsline{toc}{section}{Supplementary Material}

\noindent\textbf{Money, Deficits and Inflation in Argentina: Evidence from Bayesian Networks}\\
 
\medskip
\noindent

\bigskip
\hrule
\bigskip

\section{Methodological Details}
\label{sec:method_details}

\subsection{Score Definitions}
\label{supmat:scores}

All the scores in $\mathcal{S}$ are \textit{decomposable}: the score of a DAG
is the sum of local terms, one for each node and its parents,
\[
s(\mathcal{G},\mathbb{X})=\sum_{i=1}^{p} s_i\big(X_i,\text{Pa}(X_i)\big),
\]
and each local term depends on the data only through the counts $n_{ijk}$ and
$n_{ij}=\sum_k n_{ijk}$ defined in Section~\ref{sec:met_str_lag}.
Following the implementation in \texttt{bnlearn} \citep{Scutari2021}, all
scores are oriented so that higher values indicate a better fit. Let
$d_i=q_i(r_i-1)$ be the number of free parameters of the CPT of $X_i$ and
$d=\sum_i d_i$.

\paragraph{Likelihood-based scores.}
The multinomial log-likelihood (\texttt{loglik}) evaluates the fit at the
maximum likelihood estimates,
\[
\ell(\mathcal{G},\mathbb{X})=\sum_{i=1}^{p}\ell_i,\qquad
\ell_i=\sum_{j=1}^{q_i}\sum_{k=1}^{r_i} n_{ijk}\log\frac{n_{ijk}}{n_{ij}},
\]
with the convention $0\log 0=0$. Since $\ell$ never decreases when arcs are
added, it favours dense graphs; the information criteria correct for this by
penalising the number of parameters:
\[
s_{\text{AIC}}=\ell-d,\qquad
s_{\text{BIC}}=\ell-\frac{\log T}{2}\,d,\qquad
s_{\text{eBIC}}=s_{\text{BIC}}-2\gamma\,d\log p,
\]
where the Akaike (\texttt{aic}) and Bayesian (\texttt{bic}) information
criteria \citep{akaike1974new,schwarz1978estimating} are rescaled by $-1/2$ so
as to be comparable with $\ell$, and the extended BIC (\texttt{ebic})
\citep{foygel2010extended} adds a second penalty that grows with the number
of variables, with $\gamma=0.5$. The node-average log-likelihood
(\texttt{nal}) \citep{bodewes2021learning} averages each local term over the
observations used to compute it; with complete data, as here, it reduces to
$s_{\text{NAL}}=\sum_i \ell_i/T$. Its penalised version (\texttt{pnal}) is
$s_{\text{pNAL}}=\sum_i\big(\ell_i/T-\lambda\,d_i\big)$, with
$\lambda=T^{-1/4}/p$.

\paragraph{Normalised maximum likelihood scores.}
These scores replace the parametric penalty with the regret of the
normalised maximum likelihood distribution. Let
\[
\mathcal{C}(r,n)=\sum_{h_1+\cdots+h_r=n}\frac{n!}{h_1!\cdots h_r!}
\prod_{k=1}^{r}\Big(\frac{h_k}{n}\Big)^{h_k}
\]
denote the normalising constant of a multinomial distribution with $r$
categories and $n$ observations. The factorised NML score (\texttt{fnml})
\citep{silander2008factorized} normalises each column of the CPT separately,
\[
s_{\text{fNML}}=\sum_{i=1}^{p}\sum_{j=1}^{q_i}
\Bigg[\sum_{k=1}^{r_i} n_{ijk}\log\frac{n_{ijk}}{n_{ij}}
-\log\mathcal{C}(r_i,n_{ij})\Bigg],
\]
while the quotient NML score (\texttt{qnml}) \citep{silander2018quotient}
treats each family $\{X_i\}\cup\text{Pa}(X_i)$ and each parent set
$\text{Pa}(X_i)$ as single categorical variables, with $r_iq_i$ and $q_i$
categories respectively:
\[
s_{\text{qNML}}=\sum_{i=1}^{p}\Big[\ell_i-\log\mathcal{C}(r_iq_i,T)
+\log\mathcal{C}(q_i,T)\Big].
\]

\paragraph{Bayesian Dirichlet scores.}
These scores are the logarithm of the marginal likelihood
$P(\mathbb{X}\mid\mathcal{G})$, obtained by integrating the multinomial
likelihood over Dirichlet priors
$\boldsymbol{\theta}_{ij}\sim\text{Dir}(\alpha_{ij1},\dots,\alpha_{ijr_i})$
\citep{heckerman1995learning}.
\[
s_{\text{BD}}=\sum_{i=1}^{p}\sum_{j=1}^{q_i}\Bigg[
\log\frac{\Gamma(\alpha_{ij})}{\Gamma(\alpha_{ij}+n_{ij})}
+\sum_{k=1}^{r_i}\log\frac{\Gamma(\alpha_{ijk}+n_{ijk})}{\Gamma(\alpha_{ijk})}
\Bigg],\qquad \alpha_{ij}=\sum_{k=1}^{r_i}\alpha_{ijk},
\]
and the scores differ only in the choice of the hyperparameters:
\begin{itemize}
\item Bayesian Dirichlet equivalent uniform, BDeu (\texttt{bde}):
  $\alpha_{ijk}=\alpha/(r_iq_i)$, the same prior used for parameter
  estimation, here with imaginary sample size $\alpha=1$;
\item Bayesian Dirichlet sparse, BDs (\texttt{bds})
  \citep{scutari2016empirical}: $\alpha_{ijk}=\alpha/(r_i\tilde q_i)$ for the
  $\tilde q_i$ parent configurations observed in the sample and
  $\alpha_{ijk}=0$ otherwise, so that unobserved configurations do not
  contribute to the score;
\item Bayesian Dirichlet with Jeffreys' prior, BDJ (\texttt{bdj})
  \citep{suzuki2016theoretical}: $\alpha_{ijk}=1/2$;
\item K2 (\texttt{k2}) \citep{cooper1992bayesian}: a uniform prior,
  $\alpha_{ijk}=1$;
\item modified BDeu, mBDe (\texttt{mbde}) \citep{cooper1999causal}: a variant
  of BDeu for mixtures of experimental and observational data; since all our
  data are observational, it coincides with BDeu.
\end{itemize}
A uniform prior over DAGs is assumed throughout. Among these scores, \texttt{loglik}, \texttt{aic}, \texttt{bic},
\texttt{ebic}, \texttt{bde} and \texttt{qnml} are \textit{score equivalent}:
they assign the same value to DAGs in the same equivalence class. \texttt{k2}, \texttt{bds}, \texttt{bdj}, \texttt{mbde}
and \texttt{fnml} are not, so they can distinguish between the orientations
of some arcs that the former cannot. 

\subsection{Lagged model two step algorithm simulations}\label{supmat:lagged_simus}

To assess the ability of the two-step procedure of
Section~\ref{sec:met_str_lag} to recover the true lag structure, we
simulate data from linear Gaussian processes with known lags and
dependencies. For each configuration and case, we generate 100 samples of
size $T=1000$. Since the procedure operates on discrete Bayesian networks,
each simulated series is first discretised into four states using its sample
quartiles as cut points, so that each state contains approximately the same
number of observations. The two-step procedure (Algorithm~\ref{algo-lags}) is
then applied to the discretised data, with maximum lag $L_{\max}=12$ and the
BIC score. In each replication we record the lag selected for each variable
and the learned structure. As in the empirical application, the arc
$X_{t-\ell}\rightarrow X_t$ is imposed only in the first stage, when
selecting the lag of each variable, so the second stage may omit the
autoregressive arcs when the dependence is weak.

\paragraph{Configuration 1.}

\textit{Case 1: one node.}
The data are generated from a process in which $A_t$ depends only on its
sixth lag:
\[
A_t=\phi_A A_{t-6}+\varepsilon_{A,t},\qquad
\varepsilon_{A,t}\sim\mathcal{N}(0,\sigma_A^2),
\]
with $\phi_A=0.75$ and $\sigma_A^2=1$. We generate 100 samples of size
$T=1000$ and apply the procedure described in
Section~\ref{sec:met_str_lag}. In all 100 replications the procedure selects
the correct lag and recovers the true structure (Table~\ref{tab:set1-case1}).

\begin{table}[htbp]
\centering
\begin{tabular}{lc}
\toprule
Structure & Frequency \\
\midrule
$[A_{t-6}][A\,|\,A_{t-6}]$ & 100 \\
\bottomrule
\end{tabular}
\caption{Configuration 1, case 1: structures learned in 100 replications.}
\label{tab:set1-case1}
\end{table}

\textit{Case 2: two nodes.}
The data generating process is
\begin{align*}
A_t &= \phi_A A_{t-6}+\varepsilon_{A,t}, &
\varepsilon_{A,t}&\sim\mathcal{N}(0,\sigma_A^2),\\
B_t &= \phi_B B_{t-3}+\beta_{AB}\,A_{t-6}+\varepsilon_{B,t}, &
\varepsilon_{B,t}&\sim\mathcal{N}(0,\sigma_B^2),
\end{align*}
with $\phi_A=0.75$, $\sigma_A^2=1$, $\phi_B=-0.75$, $\beta_{AB}=0.75$ and
$\sigma_B^2=1.1$. Since $B_t$ depends with equal weight on its own third lag
and on the sixth lag of $A$, both variables are expected to influence $B_t$.
Table~\ref{tab:set1-case2} summarises the results. The procedure selects the
correct lags in all replications, and in 99 of them the learned structure
links $B_t$ to its own lag $B_{t-3}$ and, indirectly, to $A_{t-6}$ through
the contemporaneous $A_t$. The arc $A_{t-6}\rightarrow B_{t-3}$, absent from the data generating process, also appears in most replications. Since the procedure retains a single lag per variable, $B_{t-3}$ depends on $B_{t-6}$, which is not in the network, and $B_{t-6}$ depends in turn on $A_{t-12}$, which is correlated with $A_{t-6}$. The arc therefore absorbs the dependence
transmitted through the lags omitted from the network.

\begin{table}[htbp]
\centering
\begin{tabular}{lc}
\toprule
Structure & Frequency \\
\midrule
$[A_{t-6}][A\,|\,A_{t-6}][B_{t-3}\,|\,A_{t-6}][B\,|\,A:B_{t-3}]$ & 99 \\
$[A_{t-6}][B_{t-3}][A\,|\,A_{t-6}][B\,|\,A:B_{t-3}]$ & 1 \\
\bottomrule
\end{tabular}
\caption{Configuration 1, case 2: structures learned in 100 replications.}
\label{tab:set1-case2}
\end{table}

\textit{Case 3: three nodes.}
The data generating process is
\begin{align*}
A_t &= \phi_A A_{t-6}+\varepsilon_{A,t}, &
\varepsilon_{A,t}&\sim\mathcal{N}(0,\sigma_A^2),\\
B_t &= \phi_B B_{t-3}+\beta_{AB}\,A_t+\varepsilon_{B,t}, &
\varepsilon_{B,t}&\sim\mathcal{N}(0,\sigma_B^2),\\
C_t &= \phi_C C_{t-1}+\beta_{AC}\,A_{t-6}+\varepsilon_{C,t}, &
\varepsilon_{C,t}&\sim\mathcal{N}(0,\sigma_C^2),
\end{align*}
with $\phi_A=0.75$, $\sigma_A^2=1$, $\phi_B=-0.75$, $\beta_{AB}=0.75$,
$\sigma_B^2=1.1$, $\phi_C=0.85$, $\beta_{AC}=0.85$ and $\sigma_C^2=1$.
Thus, $A$ depends only on its sixth lag; $B$ depends with equal weight on
its third lag and on the contemporaneous value of $A$; and $C$ depends with
equal weight on its first lag and on the sixth lag of $A$.

Table~\ref{tab:set1-case3} reports the results. The procedure selects the
correct lags in all replications. In 97 of them, $B_t$ depends on its third
lag and directly on the contemporaneous $A_t$, while $C_t$ depends on its
first lag and directly on $A_{t-6}$, without mediation by $A_t$, as in the
data generating process. In the remaining 3 replications, the structure adds
the arc $A_{t-6}\rightarrow C_{t-1}$, which captures an indirect influence of
$A_{t-6}$ on $C_t$ through $C_{t-1}$.

\begin{table}[htbp]
\centering
\begin{tabular}{lc}
\toprule
Structure & Frequency \\
\midrule
$[A_{t-6}][C_{t-1}][A\,|\,A_{t-6}][B_{t-3}\,|\,A_{t-6}][B\,|\,A:B_{t-3}][C\,|\,A_{t-6}:C_{t-1}]$ & 97 \\
$[A_{t-6}][A\,|\,A_{t-6}][B_{t-3}\,|\,A_{t-6}][B\,|\,A:B_{t-3}][C_{t-1}\,|\,A_{t-6}][C\,|\,A_{t-6}:C_{t-1}]$ & 3 \\
\bottomrule
\end{tabular}
\caption{Configuration 1, case 3: structures learned in 100 replications.}
\label{tab:set1-case3}
\end{table}

\paragraph{Configuration 2.}
This configuration uses the two-variable process of Configuration 1, case 2,
\begin{align*}
A_t &= \phi_A A_{t-6}+\varepsilon_{A,t}, &
\varepsilon_{A,t}&\sim\mathcal{N}(0,\sigma_A^2),\\
B_t &= \phi_B B_{t-3}+\beta_{AB}\,A_{t-6}+\varepsilon_{B,t}, &
\varepsilon_{B,t}&\sim\mathcal{N}(0,\sigma_B^2),
\end{align*}
with $\sigma_A^2=1$ and $\sigma_B^2=1.1$, and varies the relative strength of
the autoregressive and cross dependencies.

\textit{Case 1: unit autoregressive and cross coefficients.}
We set $\phi_A=1$, $\phi_B=-1$ and $\beta_{AB}=1$, so that both dependencies
have coefficients equal to one in absolute value. The procedure selects the
correct lag for $B$ in 86 of the 100 replications; in the remaining 14, it
assigns $B$ the same lag as $A$ (six), which suggests that the strong
influence of $A_{t-6}$ can lead the procedure to match the lags of both
variables. Table~\ref{tab:set2-case1} reports the learned structures. As
expected, the contemporaneous $A_t$ has no effect on $B_t$. The influence of
$A_{t-6}$ on $B_t$, however, is not captured directly: in the most frequent
structure it appears only through the arc $A_{t-6}\rightarrow B_{t-3}$ (see the discussion of Configuration 1, case 2). The
second row shows the same structure with $B$ lagged six periods.

\begin{table}[htbp]
\centering
\begin{tabular}{lc}
\toprule
Structure & Frequency \\
\midrule
$[A_{t-6}][A\,|\,A_{t-6}][B_{t-3}\,|\,A_{t-6}][B\,|\,B_{t-3}]$ & 84 \\
$[A_{t-6}][A\,|\,A_{t-6}][B_{t-6}\,|\,A_{t-6}][B\,|\,B_{t-6}]$ & 14 \\
$[A_{t-6}][A\,|\,A_{t-6}][B_{t-3}][B\,|\,B_{t-3}]$ & 2 \\
\bottomrule
\end{tabular}
\caption{Configuration 2, case 1: structures learned in 100 replications.}
\label{tab:set2-case1}
\end{table}

\textit{Case 2: weak autoregressive and cross dependence.}
We set $\phi_A=0.25$, $\phi_B=0.15$ and $\beta_{AB}=0.05$. Despite the small
coefficients, the procedure selects the correct lags for both variables in
74 of the 100 replications; the errors concern only the lag of $B$, which is
set at 11, 6 or 7 periods in most of the remaining replications.
Table~\ref{tab:set2-case2} reports the learned structures. In the most
frequent ones, $A$, contemporaneous or lagged, has no influence on $B$, as
expected given that the cross coefficient is close to zero. Since the
autoregressive arcs are not imposed in the second stage, they are also
omitted when the dependence is weak: in the most frequent structure, neither
$A_t$ nor $B_t$ is linked to its lag.

\begin{table}[htbp]
\centering
\begin{tabular}{lc}
\toprule
Structure & Frequency \\
\midrule
$[A_{t-6}][A][B_{t-3}][B]$ & 53 \\
$[A_{t-6}][A\,|\,A_{t-6}][B_{t-3}][B]$ & 21 \\
$[A_{t-6}][A][B_{t-7}][B]$ & 4 \\
Other & 22 \\
\bottomrule
\end{tabular}
\caption{Configuration 2, case 2: structures learned in 100 replications.}
\label{tab:set2-case2}
\end{table}

\textit{Case 3: cross dependence weaker than autoregressive dependence.}
We set $\phi_A=0.75$, $\phi_B=0.90$ and $\beta_{AB}=0.65$, so that $B$ has a
stronger autoregressive dependence than cross dependence, although the
latter is not negligible. The procedure selects the correct lags for both
variables in all 100 replications. Table~\ref{tab:set2-case3} shows that in
80 of them the learned structure captures the dependence on the lag of $A$
indirectly, through $B_{t-3}$. The second most frequent structure treats $A$
and $B$ as independent, and the direct arc $A_{t-6}\rightarrow B_t$ appears
only in 4 replications.

\begin{table}[htbp]
\centering
\begin{tabular}{lc}
\toprule
Structure & Frequency \\
\midrule
$[A_{t-6}][A\,|\,A_{t-6}][B_{t-3}\,|\,A_{t-6}][B\,|\,B_{t-3}]$ & 80 \\
$[A_{t-6}][A\,|\,A_{t-6}][B_{t-3}][B\,|\,B_{t-3}]$ & 15 \\
$[A_{t-6}][A\,|\,A_{t-6}][B_{t-3}\,|\,A_{t-6}][B\,|\,A_{t-6}:B_{t-3}]$ & 4 \\
Other & 1 \\
\bottomrule
\end{tabular}
\caption{Configuration 2, case 3: most frequent structures learned in 100
replications.}
\label{tab:set2-case3}
\end{table}

\textit{Case 4: cross dependence stronger than autoregressive dependence.}
We set $\phi_A=0.75$, $\phi_B=0.65$ and $\beta_{AB}=0.90$, so that $B$
depends more strongly on $A_{t-6}$ than on its own lag. The procedure selects
the correct lags in 99 replications; in the remaining one, it assigns $B$ a
lag of six. Table~\ref{tab:set2-case4} shows that in 86 replications the
learned structure captures the dependence on $A_{t-6}$ both directly and
indirectly, through $B_{t-3}$. The second most frequent structure captures
only the direct influence of $A_{t-6}$ on $B_t$, together with the
autoregressive arc of $B$.

\begin{table}[htbp]
\centering
\begin{tabular}{lc}
\toprule
Structure & Frequency \\
\midrule
$[A_{t-6}][A\,|\,A_{t-6}][B_{t-3}\,|\,A_{t-6}][B\,|\,A_{t-6}:B_{t-3}]$ & 86 \\
$[A_{t-6}][A\,|\,A_{t-6}][B_{t-3}][B\,|\,A_{t-6}:B_{t-3}]$ & 13 \\
$[A_{t-6}][A\,|\,A_{t-6}][B_{t-6}\,|\,A_{t-6}][B\,|\,A_{t-6}:B_{t-6}]$ & 1 \\
\bottomrule
\end{tabular}
\caption{Configuration 2, case 4: structures learned in 100 replications.}
\label{tab:set2-case4}
\end{table}

\clearpage
\section{Additional Results}
\label{supmat:additional_results}

\subsection{Conditional probability tables: Theoretical models}
\label{supmat:cpts_teo}
The following tables show results for theoretical models.\\

\subsubsection{Simple Monetary Model (SMM)}\label{supmat:cpts_mon2_teo}

\begingroup
\scriptsize
\setlength{\tabcolsep}{3pt}
\setlength{\LTleft}{0pt}
\setlength{\LTright}{0pt}
\begin{longtable}{@{\extracolsep{\fill}}lcccrrrrr}
\hline
Variable & State & \multicolumn{1}{c}{Interval} & Probability & & & \\
\hline
\endfirsthead
\hline
$\Delta y_{t}$ & $\Delta M_{t}$ & $n_{ij}$ & $\pi_{t}\in[-0.39, 0.90]$ & $\pi_{t}\in(0.90, 1.57]$ & $\pi_{t}\in(1.57, 2.80]$ & $\pi_{t}\in(2.80, 25.47]$ \\
\hline
\endhead
\hline
\endfoot
\hline
\caption{Conditional probability tables for the theoretical Simple Monetary Model (SMM).}\label{tab:mon2_teo_cpt}\\
\endlastfoot
$\Delta y_{t}$ & Low (L) & \multicolumn{1}{c}{[-5.22, -0.42]} & 0.21\,(0.051) & & & \\
 & Medium (M) & \multicolumn{1}{c}{(-0.42, 0.62]} & 0.50\,(0.066) & & & \\
 & High (H) & \multicolumn{1}{c}{(0.62, 3.54]} & 0.30\,(0.066) & & & \\
\hline
$\Delta M_{t}$ & Low (L) & \multicolumn{1}{c}{[-62.67, 0.11]} & 0.11\,(0.024) & & & \\
 & Medium (M) & \multicolumn{1}{c}{(0.11, 6.87]} & 0.77\,(0.045) & & & \\
 & High (H) & \multicolumn{1}{c}{(6.87, 37.19]} & 0.11\,(0.036) & & & \\
\hline
\multicolumn{7}{l}{\textit{Parent configurations and conditional distribution of} $\pi_{t}$} \\
\hline
$\Delta y_{t}$ & $\Delta M_{t}$ & $n_{ij}$ & $\pi_{t}\in[-0.39, 0.90]$ & $\pi_{t}\in(0.90, 1.57]$ & $\pi_{t}\in(1.57, 2.80]$ & $\pi_{t}\in(2.80, 25.47]$ \\
\hline
L & L & 12 & 0.17\,(0.121) & 0.10\,(0.074) & 0.02\,(0.018) & 0.71\,(0.179) \\
M & L & 10 & 0.11\,(0.100) & 0.11\,(0.101) & 0.29\,(0.165) & 0.48\,(0.171) \\
H & L & 3 & 0.31\,(0.214) & 0.31\,(0.126) & 0.07\,(0.064) & 0.31\,(0.174) \\
L & M & 26 & 0.12\,(0.090) & 0.16\,(0.079) & 0.31\,(0.124) & 0.42\,(0.146) \\
M & M & 104 & 0.06\,(0.036) & 0.26\,(0.062) & 0.47\,(0.073) & 0.21\,(0.073) \\
H & M & 58 & 0.29\,(0.120) & 0.24\,(0.077) & 0.26\,(0.098) & 0.21\,(0.104) \\
L & H & 10 & 0.02\,(0.035) & 0.11\,(0.080) & 0.11\,(0.074) & 0.74\,(0.147) \\
M & H & 6 & 0.04\,(0.025) & 0.32\,(0.187) & 0.04\,(0.025) & 0.60\,(0.194) \\
H & H & 9 & 0.03\,(0.030) & 0.13\,(0.093) & 0.13\,(0.092) & 0.72\,(0.183) \\
\end{longtable}
{\footnotesize \textit{Note:} L, M and H: low, medium and high states of each parent. $n_{ij}$: number of observations with that configuration. $^{\dagger}$: unobserved configuration, which receives a uniform distribution. Bootstrap standard errors in parentheses.\par}
\endgroup

\clearpage 
\subsubsection{Open Monetary Model (OEM)}\label{supmat:cpts_mon3_teo}

\begingroup
\scriptsize
\setlength{\tabcolsep}{3pt}
\setlength{\LTleft}{0pt}
\setlength{\LTright}{0pt}
\begin{longtable}{@{\extracolsep{\fill}}lcccrrrrr}
 \hline
Variable & State & \multicolumn{3}{c}{Interval} & Probability & & & \\
\hline
\endfirsthead
\hline
$\Delta y_{t}$ & $\Delta M_{t}$ & $\Delta i_{t}$ & $\Delta\varepsilon_{t}$ & $n_{ij}$ & $\pi_{t}\in[-0.39, 0.90]$ & $\pi_{t}\in(0.90, 1.57]$ & $\pi_{t}\in(1.57, 2.80]$ & $\pi_{t}\in(2.80, 25.47]$ \\
\hline
\endhead
\hline
\endfoot
\hline
\multicolumn{9}{p{0.95\linewidth}}{\footnotesize L, M and H: low, medium and high states of each parent. $n_{ij}$: number of observations with that configuration. $^{\dagger}$: unobserved configuration, which receives a uniform distribution. Bootstrap standard errors in parentheses.}\\
\caption{Conditional probability tables for the theoretical Open-Economy Monetary Model (OEM).}\label{tab:mon3_teo_cpt}\\
\endlastfoot
$\Delta y_{t}$ & Low (L) & \multicolumn{3}{c}{[-5.22, -0.42]} & 0.21\,(0.051) & & & \\
 & Medium (M) & \multicolumn{3}{c}{(-0.42, 0.24]} & 0.31\,(0.058) & & & \\
 & High (H) & \multicolumn{3}{c}{(0.24, 3.54]} & 0.48\,(0.074) & & & \\
\hline
$\Delta M_{t}$ & Low (L) & \multicolumn{3}{c}{[-62.67, 0.11]} & 0.11\,(0.024) & & & \\
 & Medium (M) & \multicolumn{3}{c}{(0.11, 6.87]} & 0.77\,(0.045) & & & \\
 & High (H) & \multicolumn{3}{c}{(6.87, 37.19]} & 0.11\,(0.036) & & & \\
\hline
$\Delta i_{t}$ & Low (L) & \multicolumn{3}{c}{[-43.15, -3.82]} & 0.18\,(0.039) & & & \\
 & Medium (M) & \multicolumn{3}{c}{(-3.82, 5.58]} & 0.61\,(0.053) & & & \\
 & High (H) & \multicolumn{3}{c}{(5.58, 37.58]} & 0.22\,(0.034) & & & \\
\hline
$\Delta\varepsilon_{t}$ & Low (L) & \multicolumn{3}{c}{[-12.80, -1.05]} & 0.40\,(0.042) & & & \\
 & Medium (M) & \multicolumn{3}{c}{(-1.05, 2.45]} & 0.49\,(0.047) & & & \\
 & High (H) & \multicolumn{3}{c}{(2.45, 50.12]} & 0.11\,(0.027) & & & \\
\hline
\multicolumn{9}{l}{\textit{Parent configurations and conditional distribution of} $\pi_{t}$} \\
\hline
$\Delta y_{t}$ & $\Delta M_{t}$ & $\Delta i_{t}$ & $\Delta\varepsilon_{t}$ & $n_{ij}$ & $\pi_{t}\in[-0.39, 0.90]$ & $\pi_{t}\in(0.90, 1.57]$ & $\pi_{t}\in(1.57, 2.80]$ & $\pi_{t}\in(2.80, 25.47]$ \\
\hline
L & L & L & L & 0$^{\dagger}$ & 0.25 & 0.25 & 0.25 & 0.25 \\
M & L & L & L & 0$^{\dagger}$ & 0.25 & 0.25 & 0.25 & 0.25 \\
H & L & L & L & 1 & 0.03\,(0.109) & 0.03\,(0.109) & 0.03\,(0.109) & 0.92\,(0.326) \\
L & M & L & L & 7 & 0.00\,(0.023) & 0.14\,(0.188) & 0.43\,(0.236) & 0.43\,(0.223) \\
M & M & L & L & 6 & 0.01\,(0.021) & 0.01\,(0.021) & 0.66\,(0.197) & 0.33\,(0.193) \\
H & M & L & L & 3 & 0.01\,(0.068) & 0.33\,(0.156) & 0.65\,(0.240) & 0.01\,(0.068) \\
L & H & L & L & 4 & 0.01\,(0.106) & 0.25\,(0.148) & 0.25\,(0.095) & 0.49\,(0.155) \\
M & H & L & L & 0$^{\dagger}$ & 0.25 & 0.25 & 0.25 & 0.25 \\
H & H & L & L & 1 & 0.03\,(0.112) & 0.03\,(0.112) & 0.03\,(0.112) & 0.92\,(0.335) \\
L & L & M & L & 2 & 0.01\,(0.081) & 0.01\,(0.081) & 0.01\,(0.081) & 0.96\,(0.242) \\
M & L & M & L & 0$^{\dagger}$ & 0.25 & 0.25 & 0.25 & 0.25 \\
H & L & M & L & 1 & 0.03\,(0.108) & 0.03\,(0.108) & 0.92\,(0.325) & 0.03\,(0.108) \\
L & M & M & L & 3 & 0.01\,(0.044) & 0.01\,(0.044) & 0.65\,(0.283) & 0.33\,(0.274) \\
M & M & M & L & 24 & 0.00\,(0.000) & 0.17\,(0.100) & 0.54\,(0.135) & 0.29\,(0.107) \\
H & M & M & L & 26 & 0.08\,(0.067) & 0.12\,(0.062) & 0.61\,(0.104) & 0.19\,(0.096) \\
L & H & M & L & 0$^{\dagger}$ & 0.25 & 0.25 & 0.25 & 0.25 \\
M & H & M & L & 0$^{\dagger}$ & 0.25 & 0.25 & 0.25 & 0.25 \\
H & H & M & L & 3 & 0.01\,(0.071) & 0.33\,(0.329) & 0.01\,(0.071) & 0.65\,(0.334) \\
L & L & H & L & 3 & 0.33\,(0.328) & 0.01\,(0.070) & 0.01\,(0.070) & 0.65\,(0.346) \\
M & L & H & L & 2 & 0.01\,(0.069) & 0.49\,(0.343) & 0.49\,(0.343) & 0.01\,(0.069) \\
H & L & H & L & 0$^{\dagger}$ & 0.25 & 0.25 & 0.25 & 0.25 \\
L & M & H & L & 2 & 0.01\,(0.075) & 0.49\,(0.328) & 0.01\,(0.075) & 0.49\,(0.329) \\
M & M & H & L & 3 & 0.01\,(0.048) & 0.01\,(0.048) & 0.65\,(0.288) & 0.33\,(0.277) \\
H & M & H & L & 3 & 0.33\,(0.338) & 0.01\,(0.075) & 0.01\,(0.075) & 0.65\,(0.353) \\
L & H & H & L & 2 & 0.01\,(0.072) & 0.01\,(0.072) & 0.01\,(0.072) & 0.96\,(0.216) \\
M & H & H & L & 0$^{\dagger}$ & 0.25 & 0.25 & 0.25 & 0.25 \\
H & H & H & L & 1 & 0.03\,(0.104) & 0.03\,(0.104) & 0.03\,(0.104) & 0.92\,(0.311) \\
L & L & L & M & 2 & 0.49\,(0.333) & 0.01\,(0.071) & 0.01\,(0.071) & 0.49\,(0.333) \\
M & L & L & M & 1 & 0.03\,(0.109) & 0.03\,(0.109) & 0.03\,(0.109) & 0.92\,(0.326) \\
H & L & L & M & 1 & 0.03\,(0.083) & 0.92\,(0.250) & 0.03\,(0.083) & 0.03\,(0.083) \\
L & M & L & M & 1 & 0.92\,(0.326) & 0.03\,(0.109) & 0.03\,(0.109) & 0.03\,(0.109) \\
M & M & L & M & 5 & 0.20\,(0.152) & 0.59\,(0.176) & 0.20\,(0.183) & 0.01\,(0.030) \\
H & M & L & M & 4 & 0.25\,(0.168) & 0.74\,(0.184) & 0.01\,(0.039) & 0.01\,(0.039) \\
L & H & L & M & 0$^{\dagger}$ & 0.25 & 0.25 & 0.25 & 0.25 \\
M & H & L & M & 0$^{\dagger}$ & 0.25 & 0.25 & 0.25 & 0.25 \\
H & H & L & M & 1 & 0.03\,(0.108) & 0.92\,(0.325) & 0.03\,(0.108) & 0.03\,(0.108) \\
L & L & M & M & 0$^{\dagger}$ & 0.25 & 0.25 & 0.25 & 0.25 \\
M & L & M & M & 0$^{\dagger}$ & 0.25 & 0.25 & 0.25 & 0.25 \\
H & L & M & M & 3 & 0.65\,(0.281) & 0.01\,(0.042) & 0.33\,(0.273) & 0.01\,(0.042) \\
L & M & M & M & 6 & 0.17\,(0.150) & 0.33\,(0.204) & 0.17\,(0.172) & 0.33\,(0.237) \\
M & M & M & M & 15 & 0.00\,(0.001) & 0.20\,(0.096) & 0.66\,(0.140) & 0.13\,(0.116) \\
H & M & M & M & 49 & 0.27\,(0.131) & 0.37\,(0.096) & 0.20\,(0.076) & 0.16\,(0.082) \\
L & H & M & M & 1 & 0.03\,(0.109) & 0.03\,(0.109) & 0.03\,(0.109) & 0.92\,(0.326) \\
M & H & M & M & 1 & 0.03\,(0.108) & 0.03\,(0.108) & 0.03\,(0.108) & 0.92\,(0.325) \\
H & H & M & M & 2 & 0.01\,(0.111) & 0.01\,(0.111) & 0.01\,(0.111) & 0.96\,(0.332) \\
L & L & H & M & 2 & 0.01\,(0.070) & 0.01\,(0.070) & 0.01\,(0.070) & 0.96\,(0.210) \\
M & L & H & M & 0$^{\dagger}$ & 0.25 & 0.25 & 0.25 & 0.25 \\
H & L & H & M & 1 & 0.03\,(0.094) & 0.03\,(0.094) & 0.03\,(0.094) & 0.92\,(0.281) \\
L & M & H & M & 3 & 0.33\,(0.280) & 0.01\,(0.047) & 0.33\,(0.271) & 0.33\,(0.277) \\
M & M & H & M & 8 & 0.13\,(0.079) & 0.25\,(0.170) & 0.25\,(0.199) & 0.37\,(0.237) \\
H & M & H & M & 8 & 0.25\,(0.151) & 0.50\,(0.241) & 0.00\,(0.012) & 0.25\,(0.230) \\
L & H & H & M & 0$^{\dagger}$ & 0.25 & 0.25 & 0.25 & 0.25 \\
M & H & H & M & 1 & 0.03\,(0.110) & 0.03\,(0.110) & 0.03\,(0.110) & 0.92\,(0.331) \\
H & H & H & M & 2 & 0.01\,(0.075) & 0.49\,(0.329) & 0.01\,(0.075) & 0.49\,(0.329) \\
L & L & L & H & 0$^{\dagger}$ & 0.25 & 0.25 & 0.25 & 0.25 \\
M & L & L & H & 1 & 0.03\,(0.108) & 0.03\,(0.108) & 0.03\,(0.108) & 0.92\,(0.323) \\
H & L & L & H & 0$^{\dagger}$ & 0.25 & 0.25 & 0.25 & 0.25 \\
L & M & L & H & 0$^{\dagger}$ & 0.25 & 0.25 & 0.25 & 0.25 \\
M & M & L & H & 1 & 0.03\,(0.109) & 0.03\,(0.109) & 0.92\,(0.328) & 0.03\,(0.109) \\
H & M & L & H & 0$^{\dagger}$ & 0.25 & 0.25 & 0.25 & 0.25 \\
L & H & L & H & 2 & 0.01\,(0.115) & 0.01\,(0.115) & 0.01\,(0.115) & 0.96\,(0.346) \\
M & H & L & H & 0$^{\dagger}$ & 0.25 & 0.25 & 0.25 & 0.25 \\
H & H & L & H & 0$^{\dagger}$ & 0.25 & 0.25 & 0.25 & 0.25 \\
L & L & M & H & 2 & 0.01\,(0.075) & 0.49\,(0.329) & 0.01\,(0.075) & 0.49\,(0.328) \\
M & L & M & H & 1 & 0.03\,(0.108) & 0.03\,(0.108) & 0.03\,(0.108) & 0.92\,(0.325) \\
H & L & M & H & 0$^{\dagger}$ & 0.25 & 0.25 & 0.25 & 0.25 \\
L & M & M & H & 2 & 0.01\,(0.092) & 0.01\,(0.092) & 0.49\,(0.282) & 0.49\,(0.283) \\
M & M & M & H & 1 & 0.03\,(0.109) & 0.03\,(0.109) & 0.92\,(0.327) & 0.03\,(0.109) \\
H & M & M & H & 3 & 0.65\,(0.346) & 0.01\,(0.072) & 0.33\,(0.327) & 0.01\,(0.072) \\
L & H & M & H & 0$^{\dagger}$ & 0.25 & 0.25 & 0.25 & 0.25 \\
M & H & M & H & 0$^{\dagger}$ & 0.25 & 0.25 & 0.25 & 0.25 \\
H & H & M & H & 2 & 0.01\,(0.072) & 0.01\,(0.072) & 0.01\,(0.072) & 0.96\,(0.215) \\
L & L & H & H & 1 & 0.03\,(0.109) & 0.03\,(0.109) & 0.03\,(0.109) & 0.92\,(0.328) \\
M & L & H & H & 1 & 0.03\,(0.110) & 0.03\,(0.110) & 0.03\,(0.110) & 0.92\,(0.330) \\
H & L & H & H & 0$^{\dagger}$ & 0.25 & 0.25 & 0.25 & 0.25 \\
L & M & H & H & 2 & 0.01\,(0.075) & 0.01\,(0.075) & 0.01\,(0.075) & 0.96\,(0.226) \\
M & M & H & H & 3 & 0.01\,(0.073) & 0.01\,(0.073) & 0.33\,(0.186) & 0.65\,(0.223) \\
H & M & H & H & 0$^{\dagger}$ & 0.25 & 0.25 & 0.25 & 0.25 \\
L & H & H & H & 1 & 0.03\,(0.109) & 0.03\,(0.109) & 0.03\,(0.109) & 0.92\,(0.326) \\
M & H & H & H & 0$^{\dagger}$ & 0.25 & 0.25 & 0.25 & 0.25 \\
H & H & H & H & 1 & 0.03\,(0.109) & 0.03\,(0.109) & 0.92\,(0.326) & 0.03\,(0.109) \\
\end{longtable}

\endgroup

\clearpage

\subsubsection{High Inflation Model (HIM)}\label{supmat:cpts_def2_teo}

\begin{table}[ht]
\centering
\tiny
\begin{tabular}{lrrr}
\hline
 & $\mathit{FD}_{t}$ & & \\
\hline
[-3.59, -0.49] & 0.57\,(0.094) & & \\
(-0.49, -0.06] & 0.23\,(0.063) & & \\
(-0.06, 1.31] & 0.19\,(0.063) & & \\
\hline
\hline
$(M/P)_{t}$ / $\mathit{FD}_{t}$ & [-3.59, -0.49] & (-0.49, -0.06] & (-0.06, 1.31] \\
\hline
[8.22, 8.64] & 0.04\,(0.025) & 0.08\,(0.033) & 0.21\,(0.150) \\
(8.64, 9.06] & 0.51\,(0.107) & 0.06\,(0.049) & 0.09\,(0.084) \\
(9.06, 9.41] & 0.45\,(0.110) & 0.86\,(0.065) & 0.69\,(0.161) \\
\hline
\hline
$\pi^{e}_{t}$ / $\mathit{FD}_{t}$ & [-3.59, -0.49] & (-0.49, -0.06] & (-0.06, 1.31] \\
\hline
[11.73, 26.17] & 0.03\,(0.014) & 0.02\,(0.008) & 0.21\,(0.080) \\
(26.17, 40.46] & 0.57\,(0.123) & 0.82\,(0.068) & 0.58\,(0.146) \\
(40.46, 230.00] & 0.40\,(0.128) & 0.15\,(0.064) & 0.21\,(0.150) \\
\hline
\hline
$\Delta e_{t}$ / $\pi^{e}_{t}$ & [11.73, 26.17] & (26.17, 40.46] & (40.46, 230.00] \\
\hline
[-6.65, 1.39] & 0.84\,(0.110) & 0.68\,(0.073) & 0.18\,(0.077) \\
(1.39, 2.97] & 0.08\,(0.055) & 0.16\,(0.055) & 0.35\,(0.084) \\
(2.97, 81.44] & 0.08\,(0.055) & 0.16\,(0.048) & 0.47\,(0.122) \\
\hline
\hline
$\mathit{CS}_{t}$ / $\Delta e_{t}$ & [-6.65, 1.39] & (1.39, 2.97] & (2.97, 81.44] \\
\hline
[0.04, 0.09] & 0.18\,(0.096) & 0.27\,(0.137) & 0.06\,(0.040) \\
(0.09, 0.12] & 0.21\,(0.086) & 0.06\,(0.029) & 0.06\,(0.030) \\
(0.12, 0.42] & 0.62\,(0.117) & 0.66\,(0.144) & 0.89\,(0.065) \\
\hline
\hline
\multicolumn{4}{c}{$\Delta e_{t} \in [-6.65, 1.39]$} \\
\hline
$\pi_{t}$ / $(M/P)_{t}$ & [8.22, 8.64] & (8.64, 9.06] & (9.06, 9.41] \\
\hline
[-0.39, 0.90] & 0.13\,(0.069) & 0.05\,(0.038) & 0.15\,(0.071) \\
(0.90, 1.57] & 0.13\,(0.069) & 0.05\,(0.043) & 0.30\,(0.059) \\
(1.57, 2.80] & 0.13\,(0.069) & 0.37\,(0.090) & 0.46\,(0.090) \\
(2.80, 25.47] & 0.61\,(0.206) & 0.53\,(0.108) & 0.08\,(0.027) \\
\hline
\multicolumn{4}{c}{$\Delta e_{t} \in (1.39, 2.97]$} \\
\hline
$\pi_{t}$ / $(M/P)_{t}$ & [8.22, 8.64] & (8.64, 9.06] & (9.06, 9.41] \\
\hline
[-0.39, 0.90] & 0.03\,(0.103) & 0.02\,(0.014) & 0.10\,(0.092) \\
(0.90, 1.57] & 0.03\,(0.103) & 0.15\,(0.142) & 0.23\,(0.088) \\
(1.57, 2.80] & 0.13\,(0.099) & 0.28\,(0.158) & 0.57\,(0.155) \\
(2.80, 25.47] & 0.82\,(0.304) & 0.55\,(0.162) & 0.10\,(0.086) \\
\hline
\multicolumn{4}{c}{$\Delta e_{t} \in (2.97, 81.44]$} \\
\hline
$\pi_{t}$ / $(M/P)_{t}$ & [8.22, 8.64] & (8.64, 9.06] & (9.06, 9.41] \\
\hline
[-0.39, 0.90] & 0.05\,(0.078) & 0.01\,(0.009) & 0.07\,(0.069) \\
(0.90, 1.57] & 0.05\,(0.078) & 0.07\,(0.066) & 0.13\,(0.088) \\
(1.57, 2.80] & 0.05\,(0.078) & 0.07\,(0.055) & 0.31\,(0.127) \\
(2.80, 25.47] & 0.86\,(0.235) & 0.85\,(0.086) & 0.48\,(0.140) \\
\hline
\end{tabular}
\caption{Conditional probability tables of the theoretical network for the High Inflation Model (HIM).}
\label{tab:def2_teo_cpt}
\end{table}

\clearpage 
\subsubsection{Fiscal Dominance Model (FDM)}\label{supmat:cpts_def9_teo}

\begin{table}[ht]
\centering
\tiny
\begin{tabular}{lrrr}
\hline
 & $\Delta g_{t}$ & & \\
\hline
[-46.79, -1.30] & 0.50\,(0.018) & & \\
(-1.30, 27.51] & 0.39\,(0.023) & & \\
(27.51, 89.19] & 0.11\,(0.011) & & \\
\hline
\hline
 & $\Delta\tau_{t}$ & & \\
\hline
[-24.05, -6.76] & 0.20\,(0.016) & & \\
(-6.76, 1.02] & 0.39\,(0.030) & & \\
(1.02, 77.90] & 0.41\,(0.021) & & \\
\hline
\hline
\multicolumn{4}{c}{$\Delta\tau_{t} \in [-24.05, -6.76]$} \\
\hline
$\Delta d^{*}_{t}$ / $\Delta g_{t}$ & [-46.79, -1.30] & (-1.30, 27.51] & (27.51, 89.19] \\
\hline
[-18.03, -1.28] & 0.64\,(0.081) & 0.53\,(0.153) & 0.33\,(0.000) \\
(-1.28, 1.32] & 0.17\,(0.059) & 0.23\,(0.127) & 0.33\,(0.000) \\
(1.32, 60.14] & 0.19\,(0.061) & 0.23\,(0.157) & 0.33\,(0.000) \\
\hline
\multicolumn{4}{c}{$\Delta\tau_{t} \in (-6.76, 1.02]$} \\
\hline
$\Delta d^{*}_{t}$ / $\Delta g_{t}$ & [-46.79, -1.30] & (-1.30, 27.51] & (27.51, 89.19] \\
\hline
[-18.03, -1.28] & 0.43\,(0.057) & 0.50\,(0.069) & 0.07\,(0.039) \\
(-1.28, 1.32] & 0.47\,(0.071) & 0.39\,(0.078) & 0.66\,(0.180) \\
(1.32, 60.14] & 0.10\,(0.049) & 0.11\,(0.050) & 0.27\,(0.173) \\
\hline
\multicolumn{4}{c}{$\Delta\tau_{t} \in (1.02, 77.90]$} \\
\hline
$\Delta d^{*}_{t}$ / $\Delta g_{t}$ & [-46.79, -1.30] & (-1.30, 27.51] & (27.51, 89.19] \\
\hline
[-18.03, -1.28] & 0.23\,(0.055) & 0.38\,(0.081) & 0.06\,(0.048) \\
(-1.28, 1.32] & 0.46\,(0.091) & 0.46\,(0.081) & 0.49\,(0.104) \\
(1.32, 60.14] & 0.31\,(0.094) & 0.16\,(0.051) & 0.44\,(0.105) \\
\hline
\hline
\multicolumn{4}{c}{$\Delta\tau_{t} \in [-24.05, -6.76]$} \\
\hline
$\Delta M_{t}$ / $\Delta g_{t}$ & [-46.79, -1.30] & (-1.30, 27.51] & (27.51, 89.19] \\
\hline
[-62.67, 2.09] & 0.74\,(0.079) & 0.73\,(0.122) & 0.33\,(0.000) \\
(2.09, 4.24] & 0.22\,(0.077) & 0.14\,(0.094) & 0.33\,(0.000) \\
(4.24, 37.19] & 0.04\,(0.028) & 0.14\,(0.098) & 0.33\,(0.000) \\
\hline
\multicolumn{4}{c}{$\Delta\tau_{t} \in (-6.76, 1.02]$} \\
\hline
$\Delta M_{t}$ / $\Delta g_{t}$ & [-46.79, -1.30] & (-1.30, 27.51] & (27.51, 89.19] \\
\hline
[-62.67, 2.09] & 0.43\,(0.093) & 0.50\,(0.078) & 0.27\,(0.171) \\
(2.09, 4.24] & 0.43\,(0.088) & 0.33\,(0.070) & 0.46\,(0.197) \\
(4.24, 37.19] & 0.14\,(0.062) & 0.18\,(0.053) & 0.27\,(0.173) \\
\hline
\multicolumn{4}{c}{$\Delta\tau_{t} \in (1.02, 77.90]$} \\
\hline
$\Delta M_{t}$ / $\Delta g_{t}$ & [-46.79, -1.30] & (-1.30, 27.51] & (27.51, 89.19] \\
\hline
[-62.67, 2.09] & 0.68\,(0.070) & 0.41\,(0.090) & 0.06\,(0.048) \\
(2.09, 4.24] & 0.16\,(0.053) & 0.28\,(0.073) & 0.25\,(0.098) \\
(4.24, 37.19] & 0.16\,(0.062) & 0.31\,(0.098) & 0.68\,(0.105) \\
\hline
\hline
\multicolumn{4}{c}{$\Delta M_{t} \in [-62.67, 2.09]$} \\
\hline
$\pi_{t}$ / $\Delta d^{*}_{t}$ & [-18.03, -1.28] & (-1.28, 1.32] & (1.32, 60.14] \\
\hline
[-0.39, 0.90] & 0.18\,(0.074) & 0.27\,(0.112) & 0.17\,(0.132) \\
(0.90, 1.57] & 0.25\,(0.075) & 0.32\,(0.078) & 0.25\,(0.114) \\
(1.57, 2.80] & 0.30\,(0.080) & 0.32\,(0.109) & 0.21\,(0.097) \\
(2.80, 25.47] & 0.28\,(0.086) & 0.10\,(0.060) & 0.37\,(0.157) \\
\hline
\multicolumn{4}{c}{$\Delta M_{t} \in (2.09, 4.24]$} \\
\hline
$\pi_{t}$ / $\Delta d^{*}_{t}$ & [-18.03, -1.28] & (-1.28, 1.32] & (1.32, 60.14] \\
\hline
[-0.39, 0.90] & 0.01\,(0.005) & 0.14\,(0.077) & 0.03\,(0.019) \\
(0.90, 1.57] & 0.14\,(0.080) & 0.24\,(0.095) & 0.14\,(0.128) \\
(1.57, 2.80] & 0.40\,(0.100) & 0.45\,(0.124) & 0.47\,(0.174) \\
(2.80, 25.47] & 0.44\,(0.134) & 0.16\,(0.081) & 0.36\,(0.173) \\
\hline
\multicolumn{4}{c}{$\Delta M_{t} \in (4.24, 37.19]$} \\
\hline
$\pi_{t}$ / $\Delta d^{*}_{t}$ & [-18.03, -1.28] & (-1.28, 1.32] & (1.32, 60.14] \\
\hline
[-0.39, 0.90] & 0.02\,(0.015) & 0.01\,(0.004) & 0.02\,(0.008) \\
(0.90, 1.57] & 0.07\,(0.062) & 0.12\,(0.088) & 0.22\,(0.096) \\
(1.57, 2.80] & 0.24\,(0.136) & 0.33\,(0.119) & 0.15\,(0.088) \\
(2.80, 25.47] & 0.68\,(0.183) & 0.54\,(0.146) & 0.61\,(0.143) \\
\hline
\end{tabular}
\caption{Conditional probability tables of the theoretical network for the Fiscal Dominance Model (FDM).}
\label{tab:def9_teo_cpt}
\end{table}
  


\end{appendices}

\end{document}